\documentclass[11pt]{article}
\usepackage{amstext}
\usepackage{amsmath}
\usepackage[utf8]{inputenc}
\usepackage{epsfig, graphicx}
\usepackage{color}
\usepackage{amsfonts,amssymb,bm}
\usepackage{verbatim}
\usepackage{float}
\usepackage{latexsym}

\newcommand{\ds}{\displaystyle}
\newcommand{\beq}{\begin{eqnarray}}
\newcommand{\eeq}{\end{eqnarray}}
\newcommand{\beqq}{\begin{eqnarray*}}
\newcommand{\eeqq}{\end{eqnarray*}}
\newcommand{\p}{\partial}

\newcommand{\eps}{\varepsilon}

\newcommand{\x}{\mbox{\boldmath$x$}}

\newcommand{\n}{\mbox{\boldmath$n$}}

\newcommand{\y}{\mbox{\boldmath$y$}}

\usepackage{hyperref}

\newcommand{\FF}{\mathcal{F}}

\newif\ifshowrevisions
\showrevisionstrue

\begin{document}
\title{From Shape to Signaling in Cellular Nanodomains: Voltage and Ionic Transport Regulation}
\author{ F. Paquin-Lefebvre$^{1*}$, D. Mozheiko$^{1*}$, Z. Xu$^{1*}$,\\ N. Rouach, J. Reingruber, T. Lagache$^{1}$ and D. Holcman \footnote{$^1$ Ecole Normale Sup\'erieure, 46 rue d'Ulm 75005 Paris, France {Corresponding author email:david.holcman@ens.fr}}}
\date{}
\maketitle
\begin{abstract}
The study of cellular nanodomains has recently emerged at the interface of live cell nanoscale measurements, signal processing, and biophysical modeling. Small cellular protrusions and confined compartments can sense and respond to local variations in ionic and molecular concentrations and electrical potential. Within these nanodomains, the motion of a small number of molecules or ions can initiate signaling within cells and between neighboring cellular compartments. Local voltage dynamics play a central role in a wide range of physiological processes, including synaptic transmission, neuronal spike integration, mitochondrial energy production, and sensory transduction. In these systems, molecular diffusion, ionic transport, and electrical propagation underlie communication between cellular compartments. However, the small dimensions of nanodomains make them difficult to access experimentally, particularly because of the trade-off between spatial and temporal resolution, and signal-to-noise ratio. Additional theoretical and computational challenges arise from the coexistence of multiple ionic species and the nonlinear coupling between ionic concentration dynamics and the electric field under geometric confinement.\\
We review recent progress in local voltage measurements, signal denoising and reconstruction, the analysis of diffusion and electrodiffusion, and biophysical modeling aimed at quantifying ionic transport and voltage regulation in cellular nanodomains. We begin with nanopipette electrophysiology and voltage-sensitive fluorescent indicators, which provide access to local voltage time series with {complementary spatial and temporal resolution}, while highlighting the challenges associated with photon-limited measurements, limited datasets, and biological variability. We then examine computational and analytical approaches based on the Poisson–Nernst–Planck equations, which describe the coupled dynamics of ionic transport and electric potential. These approaches reveal how membrane curvature, geometric confinement, and narrow passages shape ionic concentration and voltage distributions, and how current–voltage relations emerge under different electroneutrality assumptions. We illustrate these principles in dendrites, dendritic spines, astrocytic processes, and sensory nanocompartments, where ionic transport and local geometry contribute to signal amplification, propagation, and integration. Together, these experimental and computational developments {support the emerging concept of voltage and ion nanodomains} in cellular electrophysiology, in which local geometry, ionic dynamics, and electric fields jointly regulate subcellular signaling, with potential consequences for the function of cellular networks.
\end{abstract}
{\bf Keywords:}\\
Voltage nanodomains; electrodiffusion; Poisson--Nernst--Planck equations; nanopipette electrophysiology; voltage imaging; signal deconvolution; time-series analysis; current--voltage relations; ionic transport; multiscale modeling; asymptotic analysis; geometric confinement; dendritic spines; synapses; olfactory cilia; {astrocytic processes; cell signaling.}
\section{Introduction}
\label{sec:introduction}
\begin{figure}[htbp]
\centering
\includegraphics[width=0.95\linewidth]{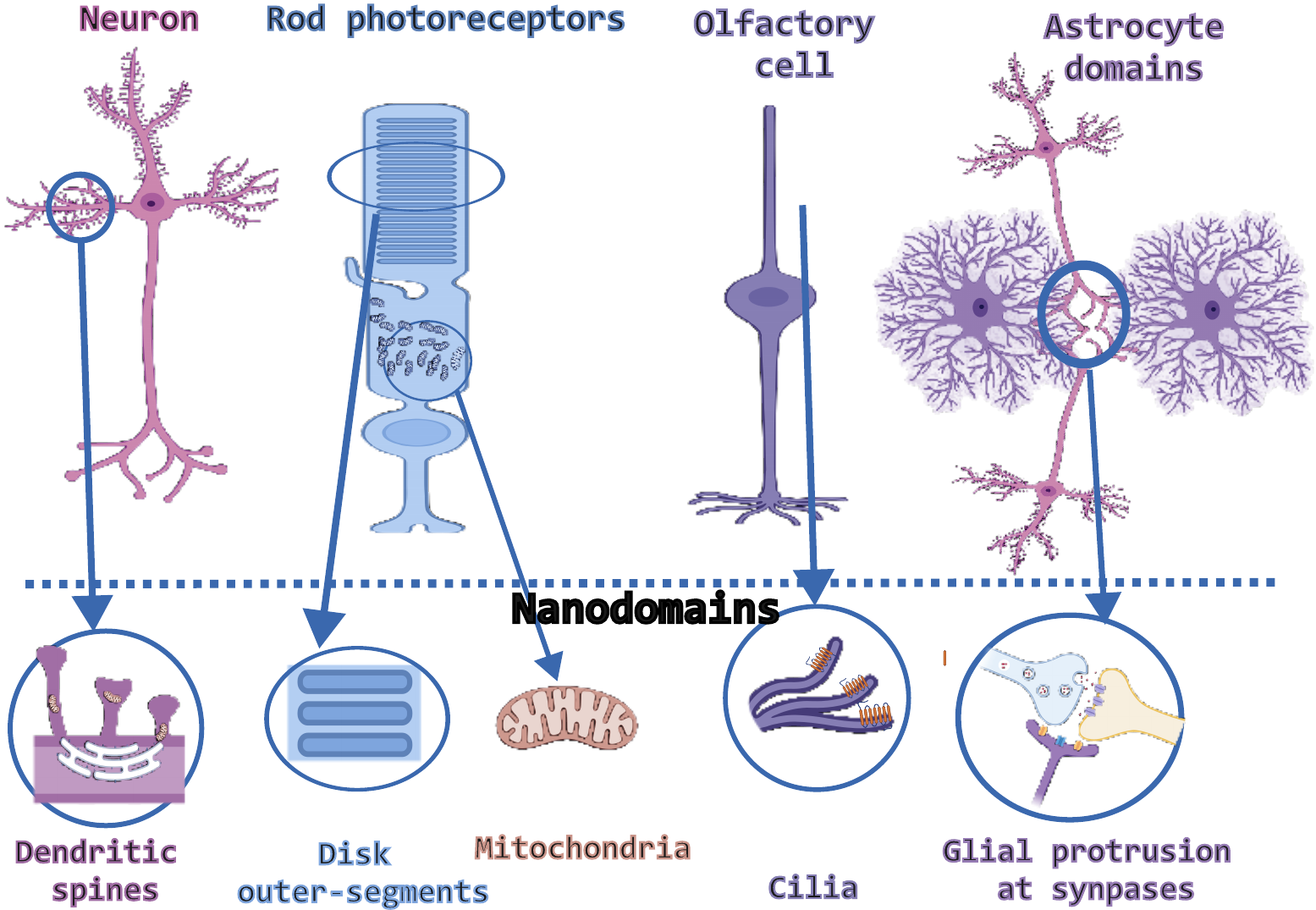}
\caption{
\textbf{Examples of cellular voltage nanodomains in excitable and sensory cells.}
Voltage regulation at the nanoscale occurs in a wide variety of highly confined cellular compartments characterized by large surface-to-volume ratios and restricted ionic diffusion. Examples include dendritic spines in neurons, disk outer-segments in rod photoreceptors, mitochondrial cristae, olfactory cilia, and glial protrusions surrounding synapses. These nanodomains are associated with distinct physiological functions such as synaptic integration, sensory amplification, energy production, and neuron–glia communication. {\bf Upper row:} Cellular systems where voltage nanodomains emerge, while the lower row highlights the corresponding subcellular structures at higher magnification. The restricted geometry of these compartments strongly shapes local electrodiffusion, ionic concentration gradients, and voltage dynamics, often leading to electrical compartmentalization and nonlinear current–voltage relations. }
\label{fig:nanodomain_diversity}
\end{figure}

Many physiological processes in living cells originate from molecular,
ionic and electrical changes within small subcellular compartments (Fig. \ref{fig:nanodomain_diversity}).
These compartments, which we broadly refer to as cellular nanodomains,
can regulate local ionic and molecular concentrations, generate
electrical signals, and initiate biochemical reactions that ultimately
influence the function of the entire cell. But what defines a cellular
nanodomain? What determines its spatial boundaries, its characteristic
timescales, and its functional specificity? In particular, how can
molecular and electrical events occurring within such small volumes
influence physiological processes at cellular and network scales?
These questions constitute the core of this review.\\
The concept of functional compartmentalization has a long history in
cell biology and neuroscience. Calcium signaling is localized and ionic fluxes, molecular buffering, and cellular morphology can generate spatially restricted concentration
domains \cite{Neher1998},\cite{YusteMajewskaHolthoff2000}, \cite{Eggermann2012}.
Nanoscale organization of calcium sources and their molecular targets, as well as the functional
specialization of molecular domains are present in individual synapses
\cite{VallesBarrantes2021,McCarthyKavalali2024}. In addition, electrical compartmentalization has been investigated extensively in dendritic spines, --which are small protrusions on dendrites receiving much of the excitatory synaptic inputs \cite{yuste1995dendritic,yuste2010dendritic}--,  where local membrane voltage contributes to synaptic
integration and neuronal computation {\cite{Yuste2013,Cartailler2017PNP,cartailler2018}}.\\
Synaptic transmission provides a paradigmatic example of the
interplay between molecular, ionic, and electrical compartmentalization.
At presynaptic terminals, local increases in calcium concentration
trigger neurotransmitter release
\cite{Augustine1991,Sudhof2013,Eggermann2012},
whereas postsynaptic calcium dynamics contribute to the induction
and regulation of synaptic plasticity
\cite{Nicoll2017LTP,MalenkaBear2004,BlissCollingridge1993}.
In parallel, voltage changes within dendritic spines and dendrites
regulate the activation of voltage-dependent receptors and ion
channels, thereby influencing the integration of synaptic inputs
and the generation of neuronal action potentials
{\cite{Yuste2013,LondonHausser2005,StuartSpruston2015,jayant2017targeted,cornejo2022voltage}}.
Molecular and electrical events originating within small subcellular
compartments can thus influence neuronal firing and, ultimately,
the dynamics of neuronal networks \cite{MageeGrienberger2020}.\\
Similar principles operate in other cellular systems. In mitochondrial
cristae, local electrochemical gradients across the inner mitochondrial
membrane contribute to the regulation of ATP synthesis and energy
production, while individual cristae can maintain distinct membrane
potentials within the same organelle \cite{Mitchell1961,wolf2019individual}. Sensory nanocompartments provide another example of the interplay between molecular transport, ionic dynamics, and electrical signaling. In rod photoreceptors, the geometry of the outer segment, molecular
diffusion, and the organization of the biochemical amplification
cascade contribute to the sensitivity and reproducibility of the
single-photon response \cite{ReingruberHolcman2009,ReingruberEtAl2013,
ReingruberHolcmanFain2015}. In olfactory cilia, the confined geometry and the coupling between
local ionic concentrations and membrane currents determine the
amplification, robustness, and termination of the sensory response.
In particular, amplification through calcium-activated chloride
currents provides a mechanism for maintaining reliable sensory
responses despite variations in extracellular ionic concentrations
\cite{Hengl2010,ReisertReingruber2019}. In fine astrocytic processes, the regulation of ionic concentrations and membrane voltage participates in potassium homeostasis,
neurotransmitter uptake, and the exchange of ions and molecules
with neighboring neurons and the extracellular environment
\cite{Halnes2013,savchenko2018astrocytes,VerkhratskyNedergaard2018}.
Although these compartments differ considerably in their geometry,
molecular composition, and physiological function, they share a
common physical property: the capacity to generate and regulate
local electrochemical signals whose dynamics can differ from those
of the bulk of the cell. Their functional specialization therefore
emerges, at least in part, from the coupling between local geometry,
molecular transport, ionic concentrations, and membrane voltage.
\paragraph{Definition of a cellular nanodomain.}
The notion of a cellular nanodomain cannot be restricted to a
domain bounded by membranes. Rather, its existence reflects the
interplay between spatial organization, molecular transport,
electrical activity, and physiological function. We propose
to characterize a cellular nanodomain as a spatially restricted {region of a cell, typically extending from tens to hundreds of nanometers and, in some cases, to a few micrometers}, according to the following
four criteria:
\begin{enumerate}
\item \emph{Localized activity.}
The region supports molecular, ionic, or electrical activity
that is distinguishable from that of the surrounding cytoplasm
or membrane. This activity can be characterized by changes in
ionic concentrations, such as Ca$^{2+}$, Na$^+$, K$^+$,
Cl$^-$, or H$^+$, membrane voltage, or the concentration of
signaling molecules (inositol trisphosphate, cyclic
adenosine monophosphate, or adenosine triphosphate).
Depending on the physiological process, this activity may
be recurrent, sustained, or transient.
\item \emph{Local regulation.}
The dynamics of molecular concentrations or voltage within
the nanodomain are substantially influenced by local sources,
sinks, and transport mechanisms, rather than being determined
exclusively by the bulk properties of the cell.
For molecular and ionic concentrations, local regulation
requires that diffusion and exchange with neighboring
compartments do not immediately dissipate the gradients
generated by local fluxes, buffering, pumping, or degradation.
For voltage, electrical compartmentalization can arise from
the interplay between local membrane conductances and the
electrical coupling to the parent compartment
(see Sec.~\ref{sec:neuroglial_reduced})
\cite{HolcmanYuste2015,cartailler2018}.
\item \emph{Function.}
The local signal contributes to an identifiable physiological
process, such as calcium signaling, neurotransmitter release,
synaptic integration, energy production, sensory transduction,
or the induction and expression of cellular plasticity.
A nanodomain recruited specifically during a physiological
response or a plasticity event may therefore remain inactive
under resting conditions.
\item \emph{Structural or dynamical boundaries.}
The spatial boundaries of a nanodomain need not be defined
by a membrane, a narrow neck, or another anatomical barrier.
They may also emerge dynamically from the balance between
local molecular or ionic fluxes and their dissipation through
diffusion, buffering, extrusion, or electrical coupling.
\end{enumerate}
This definition extends the classical notions of calcium
nanodomains and microdomains introduced in synaptic physiology,
where steep calcium concentration gradients develop within
tens to hundreds of nanometers of an open calcium channel
\cite{Neher1998,Eggermann2012,guerrier2018first}.
Here, the emphasis is on the emergence of spatially localized
and functionally relevant activity, irrespective of whether
the underlying signal is molecular, ionic, or electrical
\cite{HolcmanYuste2015}. Finally, the spatial
extension of a nanodomain is not necessarily fixed. It may depend
on the physiological state of the cell, the activity of membrane
channels and transporters, and the characteristic timescales
of molecular transport and electrical propagation.
\paragraph{Experimental access to cellular nanodomains.}
{The development of techniques for measuring local molecular and ionic concentrations has made possible the experimental characterization of cellular nanodomains.
Over the past several decades, fluorescence imaging with calcium-sensitive probes \cite{tsien1980_calcium,Grynkiewicz1985,ZhouBelavekMiller2021}
has made it possible to quantify intracellular calcium concentrations and resolve their spatial and temporal dynamics.}
These advances laid the foundations for modern fluorescent
biosensors targeting a broad range of ions, metabolites, and
signaling molecules
\cite{FreiMehtaZhang2024,zhang2024_molecular_spies,
Cook2025,Laskaratou2026}. Modern genetically encoded fluorescent indicators \cite{chalfie1994_gfp} provide molecular specificity and increasingly high spatial and temporal resolution,
allowing the investigation of calcium dynamics, second messengers,
neurotransmitters, and other signaling molecules in individual
subcellular compartments and across complex neuronal circuits
\cite{zhang2024_molecular_spies,sabatini2025_fluorescent_brain}.
These developments progressively established that intracellular
concentrations are not necessarily homogeneous and that local
concentration changes can be associated with specific physiological
functions. In parallel, advances in electrophysiology and optical
voltage imaging have raised similar questions concerning the
spatial organization of electrical activity within cells.
Together, these experimental developments have renewed interest
in the functional role of cellular nanodomains
\cite{Holcman2015,Rusakov3}. In continuation, genetically encoded voltage indicators and
voltage-sensitive fluorescent dyes have made it possible to investigate the spatial and temporal organization of membrane voltage across multiple subcellular compartments
\cite{bando2019genetic,knopfel2019optical,LiuMiller2020}.\\
In parallel, {nanopipette electrophysiology has emerged in the past decade: quartz glass pipettes with tip diameters of a few tens of nanometers have allowed} measurements in small
cellular compartments that are difficult to access using conventional patch-clamp techniques \cite{jayant2017targeted,jayant2019flexible,hugh2023diversity}.\\
These techniques have revealed a rich phenomenology of local
electrical activity, including large excitatory postsynaptic
potentials in dendritic spines \cite{jayant2017targeted},
repetitive bursting patterns and hyperpolarizing events in
fine dendrites \cite{hugh2023diversity}, heterogeneous voltage
responses among neighboring dendritic spines {\cite{cornejo2022voltage}}, and distinct
membrane potentials maintained by individual mitochondrial
cristae within the same organelle \cite{wolf2019individual}.
Recent reviews of voltage imaging have examined the development
of molecular indicators, optical instrumentation, experimental
strategies, and their applications to neuroscience
\cite{SakamotoYokoyama2025,CohenGong2026}.\\
Despite these developments, measuring voltage dynamics within
cellular nanodomains remains experimentally challenging.
The small dimensions of these compartments impose severe
constraints on the number of detectable photons, while the
rapid timescales of electrical events require high temporal
resolution. Optical measurements are further affected by
the response kinetics of fluorescent indicators, background
fluorescence, motion, and measurement noise. Direct
electrophysiological recordings, although complementary to
optical measurements, remain technically demanding and may
perturb the compartments under investigation.
Consequently, understanding voltage dynamics in cellular
nanodomains requires not only the development of new
experimental techniques but also statistical and computational
methods capable of extracting physiological information
from noisy and indirect measurements.
\paragraph{From voltage measurements to physiological signals.}
The interpretation of optical voltage recordings constitutes
an inverse problem in which the underlying membrane voltage
must be inferred from fluorescence measurements.
The recorded signal depends not only on the voltage itself,
but also on the spatial distribution and response kinetics
of the fluorescent indicator, the optical excitation and
detection volumes, and the statistical properties of photon
emission and detection. {An important distinction arises between the reconstruction of stereotyped electrical events, such as action potentials, and the identification of previously unresolved, heterogeneous voltage fluctuations. Recurrent waveforms provide redundancy for denoising, whereas rare, spatially restricted events may be difficult to distinguish from noise. These two regimes and the preservation of physiological waveform characteristics are discussed in Sec.~\ref{s:deconvolution}.}
\paragraph{From classical electrophysiology to electrodiffusion.}
In parallel to the experimental developments discuss above, we propose to discuss the effort to go beyond the classical framework of cellular electrophysiology,
established by Hodgkin and Huxley and subsequently extended
through cable theory, providing a description of electrical excitability and signal propagation
in neurons and other excitable cells
{\cite{Hille,jack1975electric,koch1998}}.
In its  formulation, ionic concentrations are treated as approximately constant over the timescales of
electrical activity, allowing membrane voltage dynamics to be described without explicitly resolving the spatial redistribution of individual ionic species {\cite{Hille}}.\\
This approximation is appropriate in many physiological
situations, particularly when the volumes involved are
sufficiently large and ionic concentration changes remain
small. However, its validity must be reconsidered when
electrical activity occurs within confined subcellular
compartments, where membrane currents can redistribute a
significant fraction of the locally available ions.
Under these conditions, ionic concentrations can no longer
necessarily be regarded as fixed parameters determining
electrochemical driving forces.  The importance of coupling ions, voltage and local geometry in neuronal subcompartments was emphasized in the emerging framework of nanophysiology
\cite{HolcmanYuste2015}, which proposed extending classical
electrophysiological descriptions to account for the
constraints imposed by neuronal nanostructures on ionic
transport, extended to the broader physiological consequences of
electrodiffusion, including local ionic redistribution,
electric fields, and electro-osmotic phenomena {\cite{Rusakov3}} \cite{Jasielec2021}.
In parallel, computational developments have clarified the relationship between electrical
models and spatially resolved descriptions of ionic transport
\cite{MoriPeskin2009,Halnes2013,Cartailler2017PNP,tricot2021modeling,BreitQueisser2021}.
These studies provide a basis for identifying the conditions
under which conventional electrophysiological descriptions
remain accurate, as well as the regimes in which the
coupling between ionic concentrations and electric potential
must be explicitly resolved.\\
Three physical properties are particularly relevant to
understanding electrical activity in cellular nanodomains.
First, the large surface-to-volume ratio of small cellular
compartments enhances the influence of membrane fluxes
on intracellular ionic concentrations. Depending on the
compartment volume, the magnitude and duration of membrane
currents, and the rate of exchange with neighboring
compartments, the opening of a small number of ion channels
can generate appreciable local concentration changes.
These changes modify electrochemical driving forces and
can thereby influence subsequent electrical responses.\\
Second, the redistribution of ionic charges generates
local electric fields that, in turn, influence ionic
motion. Although electrostatic screening in physiological
electrolytes generally confines substantial charge
imbalances to narrow regions near membranes, the
validity of electroneutrality approximations depends
on the spatial scales, boundary conditions, and transport
processes under consideration
\cite{Holcman2015,Rusakov3,cartailler2017electrostatics,
tricot2021modeling}.
The distinction between local and global electroneutrality
becomes particularly important when describing the spatial
organization of electric potential and ionic concentrations
within confined cellular geometries.\\
Third, cellular geometry plays a central role in regulating
ionic transport and electrical communication between
neighboring compartments. Membrane curvature, geometric
confinement, and narrow connections can influence both
ionic concentration profiles and electric potential
distributions
\cite{cartailler2018pccp,savchenko2018astrocytes,Holcman2015,
miyazaki2015simultaneous,miyazaki2017sodium,
miyazaki2022fast,savtchenko2004}.
For example, the narrow neck connecting a dendritic spine
head to its parent dendrite restricts ionic exchange and
electrical coupling. When local ionic concentrations vary
significantly, the effective electrical resistance of
this connection can become concentration-dependent,
leading to nonlinear electrical responses
\cite{cartailler2018,lagache2019}.\\
These considerations motivate a description in which ionic
transport and electric potential are determined
self-consistently. Such a framework is provided by the
Poisson--Nernst--Planck equations, originally developed
in electrochemistry and subsequently applied to biological
systems, including membrane ion channels
\cite{Eisenberg2,EKS,mamonov2003}.\\
Unlike conventional electrical descriptions with prescribed
ionic concentrations, electrodiffusion models explicitly
account for the coupling between molecular diffusion,
electromigration, and the electric field generated by
ionic charge distributions. Their application to cellular
nanodomains raises fundamental mathematical and physical
questions concerning the influence of geometry, the
emergence of nonlinear current--voltage relations, the
validity of electroneutrality assumptions, and the
conditions under which reduced electrical models can
be derived from spatially resolved ionic transport.
\paragraph{Cellular nanodomains as confined electrochemical systems.}
The biophysical mechanisms underlying cellular nanodomains originates from transport in confined
electrolytes, which have been extensively investigated in nanofluidics {\cite{SchochHanRenaud2008,BocquetCharlaix2010,Orland,KavokineNetzBocquet2021,RobinBocquet2023,Emmerich2024}}. In confined geometries, interactions between ions,
solvent molecules, and charged surfaces can modify transport properties relative to those observed in bulk electrolytes. Surface charge, geometric confinement, electrostatic screening, and molecular-scale interactions can influence ionic selectivity, electrical conductance,
and nonlinear current--voltage relations. These phenomena have been investigated in synthetic nanopores, nanofluidic devices, and systems designed
for single-molecule detection and ionic information processing \cite{lu2025toward}. Cellular nanodomains share several of these physical
properties but introduce additional complexity through active membrane transport, selective ionic conductances, molecular reactions, and physiological regulation. Unlike passive confined electrolytes, they are generally maintained away from ionic equilibrium by gradients, membrane pumps, transporters, and metabolic processes. Their electrical properties may therefore evolve dynamically in response to their own activity.\\
Key question concerns the range of validity of continuum electrodiffusion descriptions. Although the Poisson--Nernst--Planck equations provide
a general framework for describing coupled ionic and electrical dynamics, their applicability must be examined when the relevant spatial scales approach molecular dimensions or when only a small number of ions participate in a physiological event. In these regimes, we need to account for  stochastic fluctuations, discrete channel activity, molecular correlations, and interactions with charged surfaces. Cellular nanodomains thus constitute biological examples of a broader class of active, confined electrochemical systems. Their distinctive feature is that the physical
properties of ionic transport and electrical regulation are directly associated with specific physiological functions. Understanding these systems requires identifying how local geometry, membrane activity, and ionic dynamics jointly determine their response to external and internal stimuli.
\paragraph{Scope and organization of the review.}
The present review builds upon previous studies of molecular
compartmentalization, neuronal nanophysiology, electrodiffusion,
voltage imaging, and confined electrolytes to bring together three
complementary aspects of voltage regulation in cellular nanodomains:
experimental measurements, statistical signal reconstruction, and
biophysical modeling (Fig.~\ref{fig:nanodomain_diversity}).
{Section~\ref{s:experimental} presents recent advances in nanopipette electrophysiology and optical voltage imaging, including their limitations.
Section~\ref{s:deconvolution} examines computational and statistical methods for extracting physiological information from voltage recordings.
Section~\ref{sec:ed_model} introduces the Poisson--Nernst--Planck framework, discusses electroneutrality and dimensional reductions, and applies these tools to channel neighborhoods, dendritic spines and pearled axons.
Section~\ref{sec:olfaction} addresses electrodiffusion in olfactory cilia.
Section~\ref{sec:neuroglial_full} describes the coupling of ionic and voltage dynamics between neurons, the extracellular space and astrocytes.
Finally, Sec.~\ref{sec:perspectives} discusses the physiological implications and open experimental and theoretical questions.}
\section{Subcellular Voltage Dynamics Recorded from Nanopipettes and Voltage Dyes} \label{s:experimental}
Acquiring voltage time series in cellular nanodomains has recently become possible through the convergence of three experimental technologies: nanopipette electrophysiology, genetically encoded voltage indicators (GEVIs), and voltage-sensitive dyes (VSDs). These approaches provide complementary access to electrical activity in neurons, which are spatially extended cells composed of soma, dendrites, and axons, organized into thin arborized structures. While classical intracellular recordings using micrometer-sized pipettes have primarily targeted the soma \cite{kandel2000,Stuart1994}, subsequent developments enabled direct access to dendrites, revealing key mechanisms of action potential (AP) initiation and back-propagation into dendritic trees \cite{Hille,Stuart1994,Schiller1997,Magee2000}.\\
At the nanoscale, however, the situation is fundamentally different: sub-cellular domains such as synaptic junctions, dendritic spines, bouton terminals, or intracellular organelles have dimensions ranging from tens to hundreds of nanometers. In such confined geometries, classical electrophysiological approaches become inadequate, both experimentally and conceptually, and new measurement techniques are required.
\subsection{Nanopipette electrophysiology: direct access to nanoscale voltage}
\begin{figure}[htbp!]
	\center
    \includegraphics[scale=0.55]{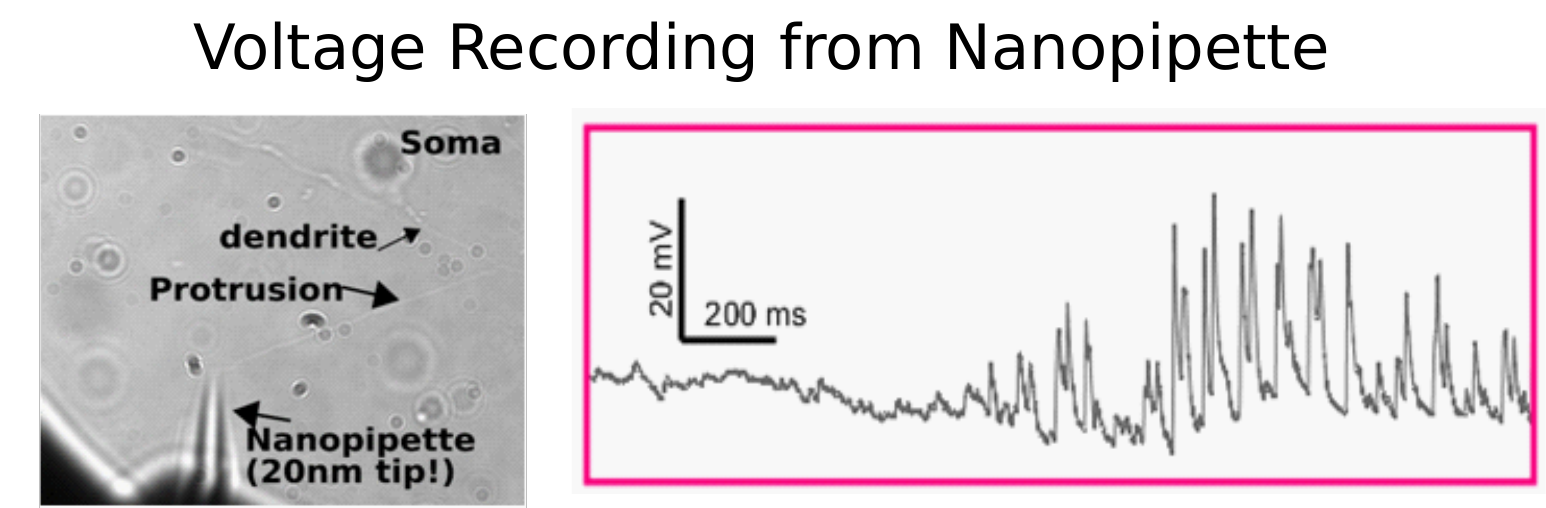}
	\includegraphics[scale=0.85]{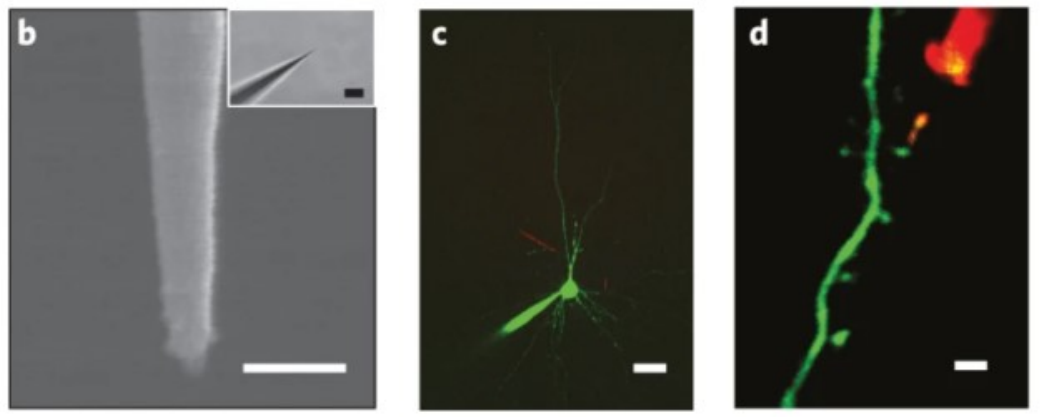}
	\caption{{\bf Nanopipette recording from a dendritic protrusion.}
(a) Nanopipette recording a dendrite with the associated signal. (b) typical quartz nanopipette (scale bar, 100 nm) and respective bright-field image (inset, scale bar, 2 $\mu m$). (c) Simultaneous somato-dendritic recordings from layer-5 pyramidal cells using QD-coated nanopipettes. Scale bar, 20 $\mu m$. (d) Nanopipette probing a spine. Scale bar, {1.5 $\mu$m}.Left: field of view. Right: Large dynamics of the membrane potential.}
\label{fignanopipette}
\end{figure}

\begin{figure}[htbp!]
	\centering
	\includegraphics[scale=0.70]{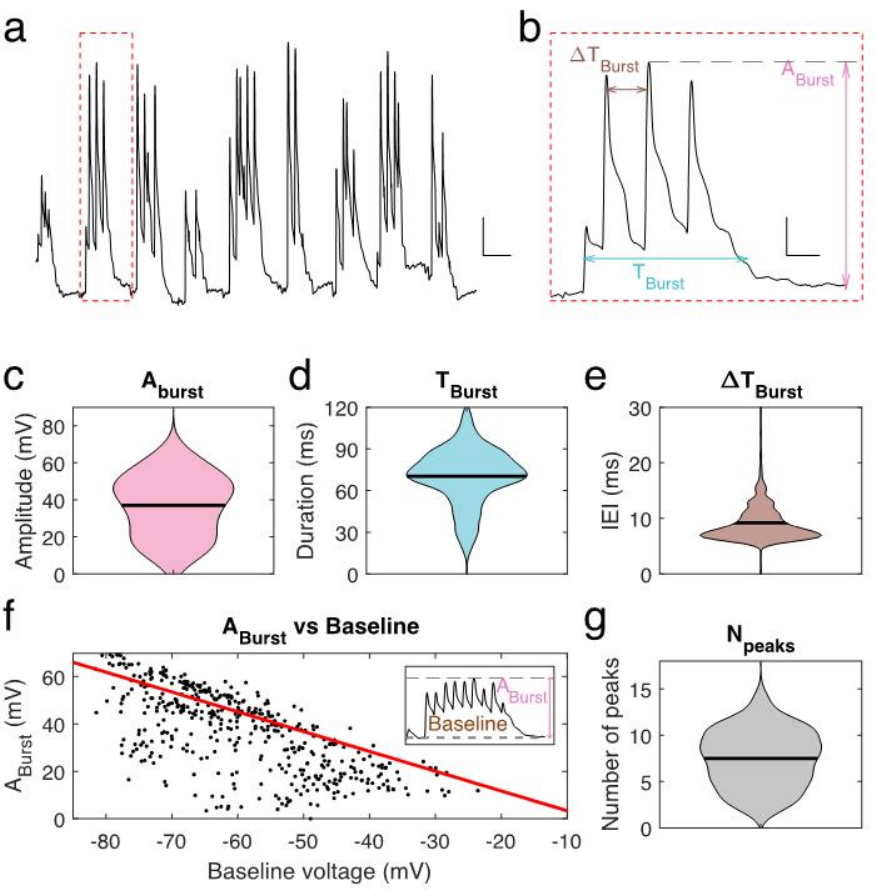}
	\caption{\small {{\bf Fast bursting events recorded by dendritic nanopipettes.}} {\bf A.}Example of repetitive fast oscillating burst recorded from a neuronal dendrite. RMP -74 mV, scale bar: 10 mV, 50 ms. {\bf B.} Single burst from red box (a) characterized by a large bursting amplitude, Aburst, a total bursting duration, Tburst, and an inter-event interval, $\Delta $TBurst, within the burst. Scale bar: 10 mV, 10 ms. {\bf C.} – {\bf E.} Distribution of the three parameters Aburst, Tburst, and $\Delta $TBurst. Mean values of each with standard deviation are: Aburst: 36.9 $\pm$  16.7 mV, Tburst = 70.3$\pm$ 20 ms and $\Delta$TBurst = 9.2 $\pm$ 3.8 ms (n=445). {\bf F.} ABurst, as a function of the baseline voltage for each burst. Inset: example of a bursting event, with baseline and ABurst labelled. {\bf G.} Distribution of the number of peaks per burst: NPeaks $= 7.5 \pm$  3.1.}\label{fignanopipetteResult}
\end{figure}

Electrophysiology based on pipette recordings \cite{Hamill1981,Stuart1993,SakmannNeher1995} remains the gold standard for voltage measurements, offering unmatched temporal resolution (up to $\sim 10$ kHz) and signal-to-noise ratio. However, conventional patch-clamp recordings employ borosilicate pipettes with tip diameters of $1$--$3~\mu$m, preventing access to subcellular nanodomains. The development of quartz nanopipettes with tip diameters of $10$--$30$ nm has therefore constituted a major breakthrough in nanophysiology \cite{jayant2017targeted,jayant2019flexible,hugh2023diversity}. These probes allow intracellular recordings from dendritic spines, thin dendrites, and other nanoscale compartments (Fig.~\ref{fignanopipette}).
These experiments have revealed a phenomenology that departs significantly from classical cable theory: back-propagating action potentials invade dendritic spines with minimal distortion, while excitatory postsynaptic potentials (EPSPs) exhibit large amplitudes locally but are strongly attenuated at the soma \cite{jayant2017targeted}. More strikingly, nanopipette recordings have uncovered a diversity of voltage motifs, including high-frequency bursts, sustained depolarizations, and large hyperpolarization events \cite{hugh2023diversity} (Fig.~\ref{fignanopipetteResult}). These observations suggest that nanodomains are not passive electrical compartments, but may support localized and potentially autonomous electrical dynamics.
\subsection{Experimental constraints and limitations}
{Despite their unique performances, nanopipettes remain technically challenging. Intracellular access can be achieved by impalement or electroporation, each with specific limitations. Impalement allows measurement of the resting membrane potential (RMP), but membrane shunting and a decrease in access resistance over time can limit recording duration \cite{jayant2017targeted}. Stable recordings of up to one hour have been obtained in cultured mouse and rat neurons \cite{hugh2023diversity}. Electroporation can improve recording stability, but the resistive divider formed at the pipette--membrane contact attenuates the RMP and EPSP amplitudes, requiring signal reconstruction \cite{jayant2017targeted}.\\}
As membrane mechanical properties vary not only between different cell types in the central nervous system, but also between subcellular compartments, throughout the development and in disease states \cite{soares2020membrane,pillai2024mechanics,kasuba2024mechanical},  different modes of nanopipette entry into the nanodomain could ensure intracellular access. In addition, the nanopipette technique is low-throughput compared to imaging or optical recordings, and requires intricate skills from the experimenter. Ensuring the positioning of the nanopipette onto the structure of interest indeed requires precision and visualization. Furthermore, targeting nanoscale structures in tissue requires advanced imaging techniques such as two-photon microscopy or microprism-assisted visualization, and may depend on labeling strategies that raise issues of cytotoxicity \cite{nikazar2020revisiting}.
{Nanopipettes have been successfully used to record from neuronal dendrites in slices with two-photon microscopy. In vivo targeting of deeper dendrites can combine two-photon imaging with microprism-assisted visualization \cite{jayant2019flexible}. Resolving the smallest structures deep in tissue remains challenging and may benefit from advances in super-resolution microscopy. Locating the nanopipette in tissue requires bright, photostable labeling, for example quantum-dot coatings \cite{jayant2019flexible,jayant2017targeted}; potential cytotoxicity motivates alternative labeling strategies \cite{nikazar2020revisiting}.\\}
From a physics perspective, these constraints imply that measured voltage signals may be filtered, distorted, or partially coupled to the measurement device itself, necessitating careful interpretation and, in many cases, {signal reconstruction}.
\subsection{Voltage imaging: GEVIs and voltage-sensitive dyes}
Complementary to nanopipettes, optical approaches enable spatially resolved voltage measurements across multiple subcellular compartments. Voltage-sensitive dyes (VSDs) and genetically encoded voltage indicators (GEVIs) convert membrane potential changes into fluorescence signals, providing access to subcellular voltage dynamics with high spatial coverage.\\
VSDs are synthetic fluorophores whose emission properties depend on membrane potential through mechanisms such as photoinduced electron transfer. They cover a wide spectral range and can be targeted to specific membranes, including intracellular organelles \cite{kirk2020monitoring,yan2023near}. For example, organelle-targeted probes such as LUnAR RhoVR (Ligation Unquenched for Activation and Redistribution Rhodamine-based Voltage Reporter) have enabled direct measurements of membrane potentials in the endoplasmic reticulum and Golgi apparatus, revealing constraints such as electroneutrality during calcium release \cite{klier2022bioorthogonal}. Because VSDs do not require genetic manipulation, they are particularly suited for non-genetically tractable systems, although they lack cell specificity and cannot directly measure absolute resting potentials.\\
GEVIs, in contrast, are protein-based sensors that provide cell-type specificity and compatibility with in vivo imaging. Recent generations of GEVIs, including ASAP4e and ASAP5, have significantly improved temporal resolution and sensitivity, allowing detection of subthreshold events and even unitary synaptic responses \cite{evans2023positively,hao2024fast}. These developments have enabled voltage imaging in intact and behaving animals, bridging the gap between cellular and systems-level electrophysiology.
\subsection{Voltage compartmentalization revealed by optical imaging}
\begin{figure}[htbp!]
	\center
	\includegraphics[scale=0.75]{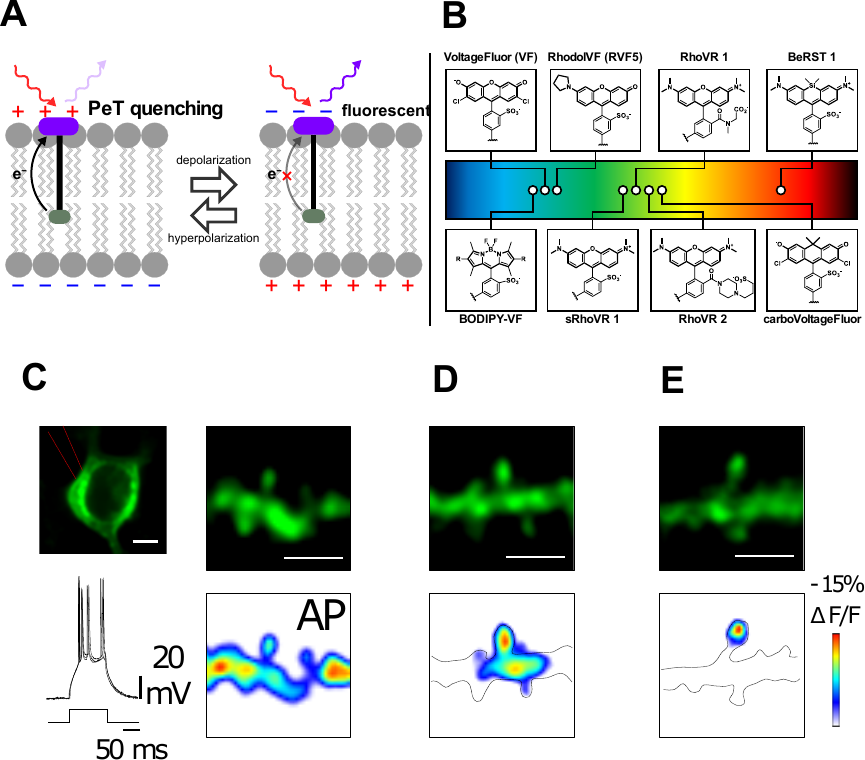}
	\caption{{\bf In vivo voltage dynamics in dendrites and spines revealed with voltage dyes GEVIs}
{\bf (A)} Voltage-sensing mechanism of VoltageFluor dyes. When the membrane hyperpolarizes, the transmembrane potential enhances photoinduced electron transfer (PeT) from an electron-rich aniline group, thereby quenching fluorescence. Depolarization attenuates PeT, which in turn increases fluorescence. {\bf (B)} : Voltage sensitive dyes span a broad spectral range. The position of each marker on the color spectrum indicates the dye’s approximate excitation wavelength. RhoVR: Rhodamine Voltage Reporter; BeRST: Berkeley Red Sensor of Transmembrane potential. sRhoVR is sulfonated RhoVR1 \cite{LiuMiller2020}. {\bf (C)} In vivo 2P imaging of voltage in dendrites and spines using a genetically encoded voltage indicator postASAP, combined with simultaneous somatic whole-cell recording from the same neuron.Neuronal soma expressing postASAP and electrophysiological recording during three 100-ms current pulses (patch pipette outlined in red). Representative fluorescence changes in a dendrite (average three trials; spine located 48 $\mu $m from the soma). {\bf (D, E) } Examples of Dendrite plus Spines (D) and Spines only (E) patterns (average 10 events). Scale bars: 5 $\mu m$. Adapted from {\cite{cornejo2022voltage}}}
\label{figGEDI}
\end{figure}

A major advance provided by GEVIs is the ability to image voltage at individual dendritic spines. Using targeted indicators such as postASAP, in vivo two-photon imaging combined with simultaneous somatic recordings has revealed that dendritic spines can exhibit distinct voltage dynamics from their parent dendrites \cite{cornejo2022voltage}. 
Three classes of activity have been identified: (i) synchronous depolarization with somatic spikes, (ii) local dendrite-spine events, and (iii) isolated spine depolarizations (Fig. \ref{figGEDI}). \\
{In these experiments, trains of APs recorded at the soma by patch clamp were accompanied by synchronous depolarization in both spines and dendrites (spine: $20.0\pm9.5$~mV; dendrite: $21.3\pm9.9$~mV; Fig.~\ref{figGEDI}C). During subthreshold events or when no activity was detected at the soma, depolarizations occurred in isolated dendritic segments and associated spines (spine: $15.9\pm5.8$~mV; dendrite: $15.3\pm5.6$~mV; Fig.~\ref{figGEDI}D), or predominantly in spines (spine: $15.0\pm7.2$~mV; dendrite: $6.97\pm4.2$~mV; Fig.~\ref{figGEDI}E), possibly reflecting individual synaptic events. Whisker stimulation also evoked these three patterns of activity.} {These results support electrical compartmentalization of spines: their local voltage can differ substantially from that of the parent dendrite. They do not, on their own, establish the mechanism of this compartmentalization.}
\subsection{Towards nanometer-resolution voltage imaging}
A fundamental limitation of optical approaches lies in the trade-off between temporal and spatial resolution. Fast acquisition methods such as acousto-optic deflectors (AODs) and high-speed cameras enable sub-millisecond temporal resolution but lack the spatial resolution required to resolve nanoscopic structures \cite{salome2006ultrafast,villette2019ultrafast}. Conversely, super-resolution microscopy provides nanoscale spatial information but are typically too slow to capture rapid voltage dynamics. Recent developments combining acousto-optic scanning with holographic or STED-microscopy suggests that simultaneous high temporal and spatial resolution may become soon achievable \cite{klingmann2024parallel}.
\subsection{Voltage nanodomains in intracellular organelles}
\begin{figure}[H]
	\centering
	\includegraphics[scale=1.5]{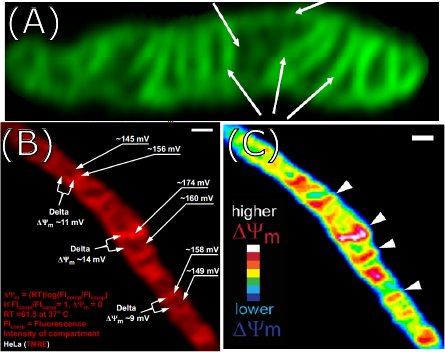}
	\caption{\small {\bf {Electrical compartmentalization of mitochondrial cristae}} {\bf A.} Mitochondrion cropped from HeLa cell shown in (A) (dashed line) and zoomed in to show cristae, inner boundary membrane (IBM), and matrix (arrows). Scale
bar = 100 nm.{\bf B.} calculated based on TMRE FI differences between compartments (FIcomp). Regions of interest from cristae and IBM used for $\Delta \Psi_m$ calculations are labeled with arrows on the right-hand side of the mitochondrion, using the cytosol as the reference compartment. Labeled with forks on the left-hand side of the mitochondrion are the calculations of $\Delta \Psi_m$ between individual cristae and their neighboring IBM. Nernst equation used to calculate different voltages. Scale bar = 500 nm.  {\bf C.} LUT of mitochondrion in HeLa cell shown in (A), color coding of TMRE FIs on scale of white (most intense) to blue (least intense): LUT scale shown in lower left-hand corner. Arrowheads indicate cristae. Scale bar = 500 nm. Note that, most-intense pixels (white) only associate with cristae, adapted from \cite{wolf2019individual}.}
\label{f:cristaeVoltage}
\end{figure}

An emerging frontier concerns voltage measurements within intracellular organelles. Experiments have revealed that individual mitochondrial cristae can maintain distinct membrane potentials within the same mitochondrion \cite{wolf2019individual} (Fig.~\ref{f:cristaeVoltage}). This observation challenges the classical description of mitochondria as electrically homogeneous compartments.\\
Crista junctions may restrict ionic equilibration between individual cristae and the inner boundary membrane, thereby contributing to the formation of localized electrochemical
domains. Electrodiffusion models are used to determine how junction geometry, ionic transport and membrane organization contribute to this electrical compartmentalization.\\
{These observations are particularly relevant to neuronal plasticity, during which mitochondrial dynamics and local energy demand are modified. Induction of Long-term-potentiation (LTP) is associated with a rapid burst of dendritic mitochondrial fission \cite{Divakaruni2018}. Independently, distinct crista membrane potentials have been observed \cite{wolf2019individual}. Whether electrical compartmentalization allows individual cristae to regulate ATP production independently, whether it changes during LTP, and how local voltage transients are coupled to synaptic energy demand remain open questions.}
\subsection{Synthesis: towards quantitative nanophysiology}
{Taken together, nanopipette electrophysiology, voltage imaging, and organelle-targeted probes reveal spatially heterogeneous and temporally complex voltage dynamics. Each technique provides a partial view, with complementary temporal resolution and spatial coverage. Many recorded voltage motifs remain poorly understood: their origin, whether from local membrane channels or network activity, and their physiological significance remain to be established. High variability across cells, limited recording durations and scarce datasets motivate the statistical approaches developed in Sec.~\ref{s:deconvolution}.}
\section{Segmentation, Denoising and Inference of Voltage Signals}
\label{s:deconvolution}
\subsection{Segmentation of nanopipette recordings}
{Compared with fluorescence reporters, nanopipette recordings do not introduce fluorescence-kinetic delays, although access resistance, the electrode circuit and filtering can distort their amplitude and temporal response (Sec.~\ref{s:experimental}). When these effects are adequately controlled, direct segmentation can identify and quantify diverse patterns \cite{hugh2023diversity}, including fast spikes, bursts and sustained hyperpolarizations (Fig.~\ref{fignanopipetteResult}). Individual spikes and burst boundaries can be identified computationally \cite{zonca2024computational}. Burst amplitude, duration and inter-spike interval can then be measured (Fig.~\ref{fignanopipetteResult}B--G). In these recordings, both relatively silent periods and periods of frequent spikes have been observed. The origins of substantial hyperpolarizations remain unresolved; inhibitory synaptic inputs represent one possible contribution.}
\subsection{Deconvolution of slow voltage dyes and mapping voltage in dendritic spines}
\begin{figure}[H]
	\centering
	\includegraphics[scale=0.12]{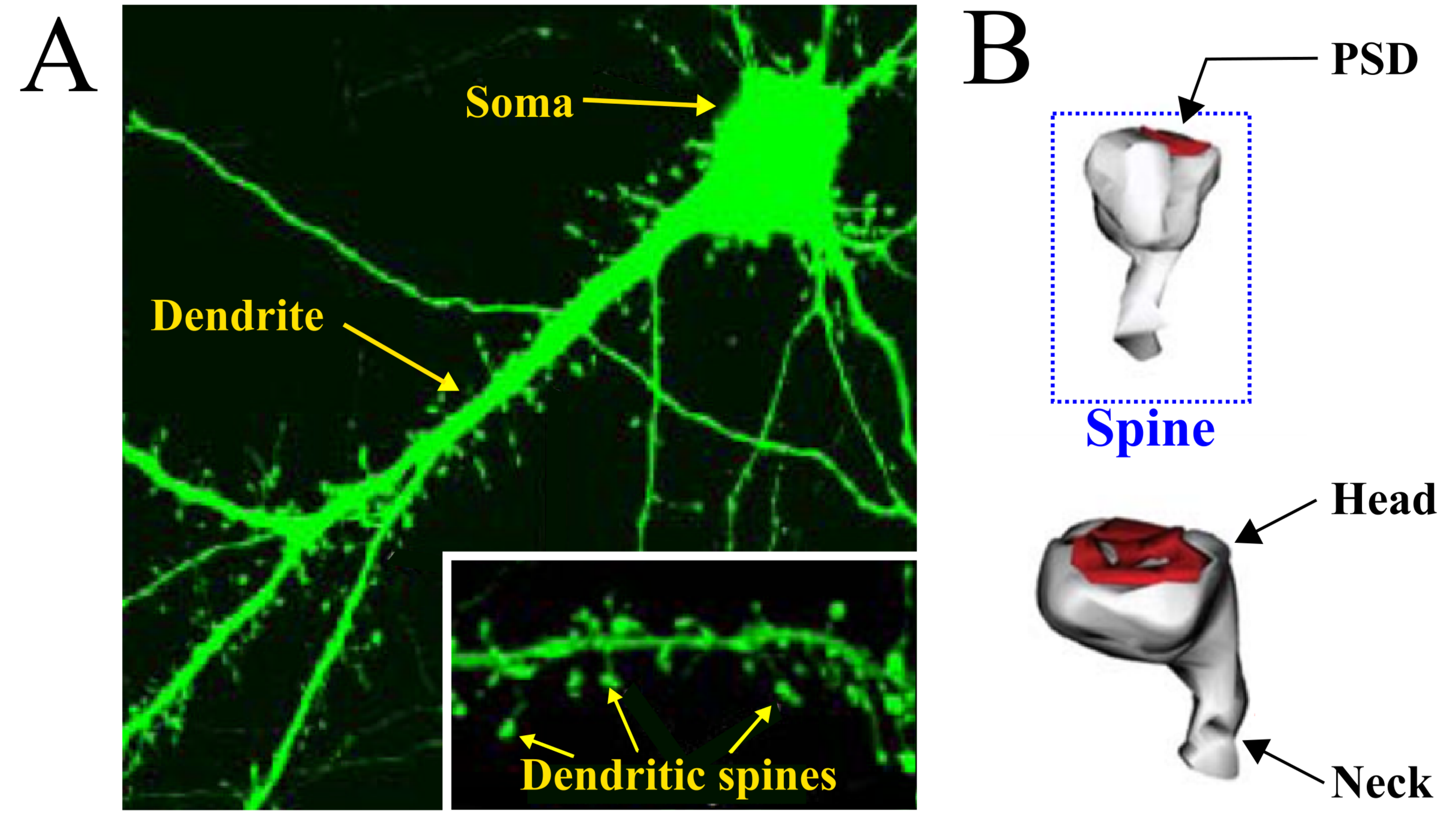}
	\caption{\small {\bf Anatomy of a neuron and dendritic spine } {\bf A.}  Microscopy imaging of a Neuron, adapted from  \cite{Penzes}. {\bf B.} 3D reconstruction from electron microscopy adapted from {\cite{yuste2010dendritic}}.  } \label{f:Soma_dendrite_Penzes}
\end{figure}

{We shall now present a time-dependent deconvolution procedure to reconstruct a voltage signal from a fluorescence signal filtered by the kinetics of a reporter. Such filtering cannot in general be corrected by merely subtracting a time delay.\\
Dendritic spines are small protrusions (Fig.~\ref{f:Soma_dendrite_Penzes}) that receive most excitatory synaptic contacts, although some inhibitory synapses also occur on spines \cite{yuste2010dendritic}. Their geometry is often reminiscent of a mushroom, with a bulbous head connected to the shaft by a thin neck. The head diameter is typically of order $1~\mu$m, the neck length ranges from approximately 0.2 to $1.5~\mu$m, and the neck radius can be below 100~nm \cite{yuste2010dendritic}. Spines can compartmentalize calcium signaling and local electrical responses \cite{segal2005dendritic,Tsay2004,Yuste2013}, with consequences for AMPA receptor-mediated transmission and synaptic plasticity \cite{Nicoll}. Local calcium microdomains also occur in aspiny dendrites \cite{Goldberg}. Electrical isolation by the neck has motivated decades of work \cite{rall1974dendritic,segev,Chang1952,Coss,jack1975electric,Koch1993,Popovic,Svoboda96,cartailler2018}. Neck resistance influences synaptic transmission, but is not by itself a measure of synaptic weight; the models in Sec.~\ref{s:spinehole} examine this distinction.}
\subsubsection{{Deconvolution of ArcLight voltage-sensor fluorescence}}
\begin{figure}[H]
	\center
	\includegraphics[scale=.53]{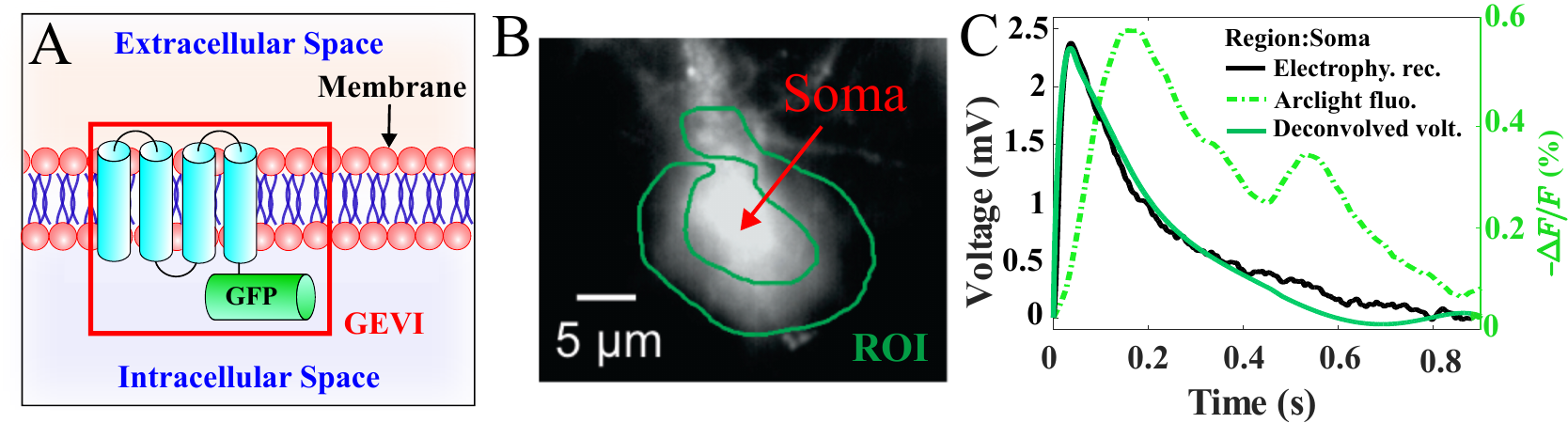}
	\caption{ \small \textbf{Voltage sensitive dye fluorescence}
		\textbf{A.} Schematic representation of the GEVI Arclight (red frame) inside the membrane. The green and the blue cylinders represent the green fluorescent protein (GFP) and the transmembrane S1-S4 segments \cite{Murata}.
		{\bf B.} A region of interest is selected around the soma to estimate the fluorescence during a synaptic stimulation.
		{\bf C.} The deconvolution of the fluorescence signal (dashed green) in the soma uses the electrophysiological recording (continuous black) to obtain the deconvolved voltage (continuous green). }
	\label{f:Soma_deconvolution_Intro}
\end{figure}

\begin{figure}[htbp!]
	\centering
	\includegraphics[scale=0.56]{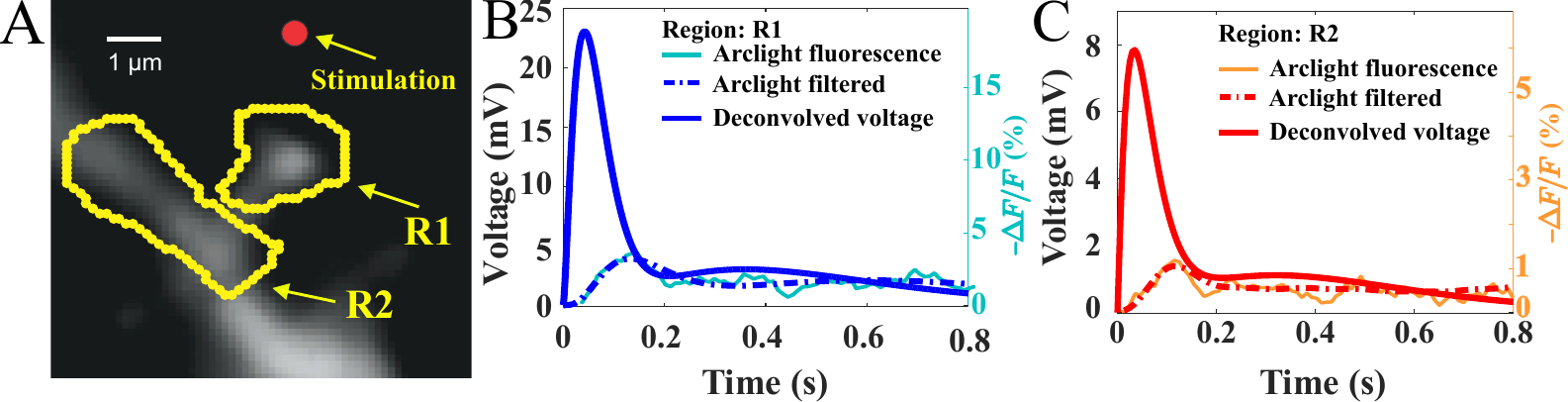}
	\caption{\small {\bf Fluorescence deconvolution in dendritic spine and the dendrite}\newline
		{\bf A.} Regions of interest (ROIs) $R1$ and $R2$ representing the spine and the dendrite respectively. The red dot shows the location where glutamate is uncaged.
		{\bf B-C.} Deconvolution of the fluorescence signal in the dendritic spine $R1$ and the dendrite $R2$ using the kernel $K(t)$ found in the soma deconvolution in (see Fig. \ref{f:Soma_deconvolution_Intro}). \label{f:Signal_Deconvolution_R1_R2}}
\end{figure}

 Contrary to the neuron soma, axons or dendrites, the small size of nanodomains such as dendritic spines prevents direct accurate voltage measurement with an accurate spatial resolution. An approach to measure voltage is to use engineered molecules that can emit light when voltage changes, such as genetically engineered voltage indicators (GEVI) or sensor Arclight \cite{Han2,Jin,Kwon} (section \ref{s:experimental} above). These indicators can be targeted to cell membrane (Fig. \ref{f:Soma_deconvolution_Intro}A) where they report voltage changes.
These indicators often present a delay in the responses (delay in activation and/or deactivation compared to the fast voltage changes). To recover the original voltage from these indicators, a model of Arclight fluorescence response $A_{rc}(t)$ consists in a classical deconvolution procedure of the voltage $V(t)$, characterized by the convolution equation \cite{Schuss2011}
\beq
A_{rc}(t) = (V\ast K)(t)=\int_0^t K(t-s)V(s)ds,
\eeq
where $K(t)$ {is called the kernel} that accounts for the time delay of the fluorescence activation compared to the voltage dynamics. {The choice of $K(t)$ is key}, especially when it depends on parameters that should be calibrated to data. {The calibration step uses} the experimental recording of voltage and fluorescence in the same region such as the soma where they are both available (Fig. \ref{f:Soma_deconvolution_Intro}A). A classical choice is
\beq \label{kernel}
K(t)&=&\frac{A}{\tau^2}\,te^{-\frac{t}{\tau}},
\eeq
where the two parameters $A$ and $\tau$ can be optimized by comparing the Arclight response (green) with the electrophysiological recordings in the soma (black)( Fig. \ref{f:Soma_deconvolution_Intro}C). Once the parameters are identified, the function $K(t)$ is known and can be used to deconvolve the fluorescent responses in much smaller regions of interest (ROIs) such as spine head and the adjacent portions of the dendritic shaft (Fig. \ref{f:Signal_Deconvolution_R1_R2}A) that are not accessible by other methods. The second step of the deconvolution consists in providing a model (analytical function) for the fluorescence response, to avoid instability of the deconvolution procedure (which has the tendency to increase fluctuation). Fluorescence responses can be fitted by
\beq\label{Fit_function_Intro}
f_{\gamma_1,\gamma_2,\alpha,\beta_1,\beta_2}(t)&=&t^{\alpha}\left( \beta_1\exp(-\gamma_1t)+\beta_2\exp(-\gamma_2t)\right),
\eeq
{with five parameters. Inverting the kernel in Eq.~\eqref{kernel}, the associated voltage excursion \cite{cartailler2018} is
\begin{equation}\label{Solution_deconvolution}
V(t)=\frac{1}{A}\left[f(t)+2\tau f'(t)+\tau^2 f''(t)\right],
\qquad t>0.
\end{equation}
Here $f=f_{\gamma_1,\gamma_2,\alpha,\beta_1,\beta_2}$ and the causal convolution is taken for baseline-subtracted signals with compatible initial conditions ($f(0)=f'(0)=0$ for a regular voltage input). This compact form is equivalent to differentiating the fitted function in Eq.~\eqref{Fit_function_Intro}. Figure~\ref{f:Signal_Deconvolution_R1_R2}B--C displays the fluorescence (thin line), the fitted fluorescence (dashed) and the deconvolved signal (solid). Comparing reconstructed voltages in different ROIs can help infer electrical properties, subject to the validity of calibration.}
\subsection{Denoising and event inference in optical voltage recordings}
\label{sec:voltage_denoising}
Optical measurements of membrane potential are associated with high noise and small signal and the number of detected photons during each sampling interval is small.
Voltage-dependent fluorescence changes must therefore be recovered from a background dominated by photon-counting fluctuations, detector noise,
photobleaching, motion, and, depending on the preparation, fluorescence from neighbouring structures. In particular increasing temporal resolution necessarily
reduces the number of photons collected per sample. Denoising here must {reduce} the stochastic fluctuations while preserving the
amplitude, duration, polarity and timing of voltage transients.  A procedure optimized only to minimize the mean-squared reconstruction error may suppress the
high-frequency components as shown in Fig.~\ref{fig:denoising_voltage}A, where denoising substantially improves the visibility of individual spikes, but the reliability of the reconstruction depends critically on preservation of their waveform, as we shall describe below. The problem is more severe for astrocytes (Fig.~\ref{fig:denoising_voltage}B), where candidate voltage events are smaller, slower, heterogeneous in shape, and cannot in general be identified using a stereotyped action-potential template.
A quantitative framework for this problem was developed in \cite{Dora2022Thesis}, based on separating 1-measurement noise 2-reconstruction of
the underlying fluorescence signal, 3-identifying physiological events.
\subsection{Measurement model and photon-limited statistics}
\label{sec:measurement_noise_voltage}
We first present a statistical model of fluorescence measurements and explain how the parameters characterizing the measurement noise
can be estimated directly from experimental recordings. The fluorescence $Y(t)$ measured from a sampling region can be
decomposed into a slowly varying baseline, an electrically modulated component, and measurement noise,
\begin{equation}
    Y(t)=B(t)+S(t)+\varepsilon(t),
    \label{eq:voltage_observation}
\end{equation}
where $B(t)$ accounts for baseline fluorescence, photobleaching,
background fluorescence and slow motion-related variations,
$S(t)$ is the fluorescence modulation carrying membrane-voltage
information, and $\varepsilon(t)$ is the measurement noise.
The component $S(t)$ can be positive or negative relative to the baseline, depending on the polarity of the voltage event and the
response of the fluorescent indicator.
\paragraph{Poisson--Gaussian measurement model.}
In fluorescence microscopy, photons are detected during finite
acquisition intervals. The expected number $\lambda(t)$ of detected photons during one such interval is independent
of the photon arrivals and thus the number of detected photons $N(t)$ follows a
Poisson distribution, $ N(t)\mid\lambda(t)  \sim\operatorname{Poisson}(\lambda(t))$. The mean and variance of the photon count are equal,
$ \mathbb{E}[N(t)\mid\lambda(t)]  = \operatorname{Var}[N(t)\mid\lambda(t)]    =    \lambda(t).$ The detection process introduces a signal-independent
electronic noise, suggesting a final Poisson--Gaussian measurement model  \cite{Foi2008,Dora2022Thesis}:
\begin{equation}
    Y(t)=gN(t)+o+\eta_{\mathrm G}(t),
    \label{eq:poisson_gaussian_voltage}
\end{equation}
where $g$ is the effective detector gain, $o$ is the electronic
offset, and $\eta_{\mathrm G}(t)$ is a centered Gaussian random
variable with variance $\sigma_{\mathrm G}^{2}$, assumed
independent of the photon-counting process. The expected measured fluorescence is
$   \mu(t)   =    \mathbb{E}[Y(t)\mid\lambda(t)]    = g\lambda(t)+o    =    B(t)+S(t).$
Consequently, the measurement noise in
Eq.~\eqref{eq:voltage_observation} can be written as$    \varepsilon(t)    = g\big(N(t)-\lambda(t)\big)     +\eta_{\mathrm G}(t)$.
{Using the equality of the conditional photon-count mean and variance and the independence of the two noise contributions, we obtain
$\operatorname{Var}[Y(t)\mid\lambda(t)]=g^2\lambda(t)+\sigma_{\mathrm G}^{2}.$
Eliminating $\lambda(t)$ using $\mu(t)=g\lambda(t)+o$ yields the affine}
mean--variance relation
\begin{equation}
    {
    \operatorname{Var}[Y(t)\mid\mu(t)]
    =
    a\mu(t)+b,
    }
    \label{eq:heteroskedastic_variance}
\end{equation}
where $a=g$ and $b=\sigma_{\mathrm G}^{2}-go$.
After correction for the electronic offset, $b$ corresponds
to the variance of the signal-independent detector noise. Equation~\eqref{eq:heteroskedastic_variance} follows directly
from the Poisson--Gaussian measurement model and does not
require a large number of detected photons. When the expected
photon count is sufficiently large, the Poisson distribution
can additionally be approximated by a Gaussian distribution,
leading to the conditional measurement model
\begin{equation}
    Y(t)\mid\mu(t)
    \simeq
    \mathcal{N}\big(\mu(t),a\mu(t)+b\big).
    \label{eq:gaussian_approximation_voltage}
\end{equation}
For the resulting noise, its variance
depends on the underlying fluorescence intensity (called \emph{heteroskedastic}).
A fluorescence excursion therefore changes not only the
expected value of the measurement but also its variance.
Importantly, photon noise depends on the total detected
fluorescence, including background fluorescence, rather
than exclusively on its voltage-dependent component.
\paragraph{Estimation of the noise parameters (a,b).}
The coefficients $a$ and $b$ can be estimated from experimental recordings by exploiting the relation
between the local mean and variance of the fluorescence
\cite{Foi2008,Dora2022Thesis}. To illustrate the estimation principle, consider $K$ short
temporal windows $W_j$, each containing $n_j$ measurements,
over which the underlying fluorescence can be approximated
as constant. For each window, we compute the empirical mean
$   \widehat{\mu}_j    =
    \frac{1}{n_j}
    \sum_{i\in W_j}Y(t_i),
   $
and the variance
$
    \widehat{v}_j
    =
    \frac{1}{n_j-1}
    \sum_{i\in W_j}
    \left(Y(t_i)-\widehat{\mu}_j\right)^2.
 $
The collection of mean--variance pairs
$\{(\widehat{\mu}_j,\widehat{v}_j)\}_{j=1}^{K}$
provides an empirical characterization of the noise statistics
at different fluorescence intensities. The simplest approach consists in fitting the affine relation
\begin{equation}
    \widehat{v}_j
    \simeq
    a\widehat{\mu}_j+b
    \label{eq:empirical_noise_model}
\end{equation}
by least-squares regression.
\paragraph{Local signal-to-noise ratio and event detectability.}
Once the parameters $a$ and $b$ have been estimated, the
noise variance can be evaluated at different locations and
times in the recording. For a local voltage-dependent fluorescence excursion of magnitude
$\Delta S(t)$, the instantaneous signal-to-noise ratio
relative to the baseline fluctuations is
\begin{equation}
    \mathrm{SNR}(t)
    \simeq
    \frac{|\Delta S(t)|}
    {\sqrt{a\mu_0(t)+b}},
    \label{eq:local_snr_voltage}
\end{equation}
where the expected fluorescence $\mu_0(t)$ in the absence of a voltage event (including
baseline and background fluorescence). To conclude, fluorescence fluctuations should be interpreted
relative to their local noise statistics. This observation
motivates the variance-stabilizing transformations introduced
below, which convert the intensity-dependent measurement
noise into an approximately constant-variance noise before
signal reconstruction and event detection.
\subsection{Multichannel structure of high-speed voltage recordings}
\label{sec:multichannel_voltage}
 The Poisson--Gaussian model describes in the previous subsection shows how the noise in each
fluorescence trace depends on its local intensity. It also gives a local
SNR for evaluating how well a voltage-dependent excursion can be resolved in
that trace. We review here how to combine additional measurements at several locations, sampling the same voltage trajectory
while accounting for differences in fluorescence gain and noise.\\
High-speed recordings such as ultrafast local volume excitation (ULOVE)
can sample fluorescence at several locations along the same neuronal
membrane {\cite{villette2019ultrafast}}. When the sampled locations share a voltage
trajectory and their relative fluorescence gains are stable over the
analysis window, the baseline-corrected recording can be approximated by
\begin{equation}
    \mathbf{X} = \mathbf{k}\mathbf{y}^{T} + \mathbf{Z},
    \label{eq:rank_one_matrix_model}
\end{equation}
where rows of \(\mathbf{X}\) are sampling locations, \(\mathbf{y}\) is the shared fluorescence time course, \(\mathbf{k}\) contains the spatial gains,
and \(\mathbf{Z}\) is the residual. Under independent Gaussian noise with common variance, the leading singular component of \(\mathbf{X}\) gives
the maximum-likelihood rank-one reconstruction. Pooling can improve SNR when the signal is shared across channels. Across electrically distinct
nanodomains, the same procedure can attenuate local events \cite{Dora2022Thesis}.\\
The spatial gains describe how strongly each location reports the shared
trajectory. Equal-weight averaging can add noise from channels that
contain little membrane fluorescence. With independent noise of common
variance and known gains, projection onto the gain vector gives
\begin{equation}
    \widehat y(t) =
    \frac{\sum_m k_m x_m(t)}{\sum_m k_m^2},
    \label{eq:projection_estimator}
\end{equation}
where \(x_m(t)\) is the baseline-corrected signal from location \(m\).
When the noise level varies across channels or over time, the appropriate
weights also depend on the noise variance.  The rank-one singular value decomposition (SVD) therefore provides
a reference estimator against which more sophisticated denoising
and signal reconstruction methods can be evaluated. This approximation
relies on the assumption that fluorescence time series recorded at
different spatial locations share a common temporal waveform, up to
a location-dependent amplitude and additive noise. Before pooling
these signals, it is essential to establish whether this assumption
remains valid over the characteristic duration of the voltage events
of interest. This can be assessed by computing local temporal
correlations, examining the stability of the dominant singular
vectors across successive time windows, and quantifying the fraction
of variance explained by the first singular mode. However, a dominant
singular mode does not necessarily reflect a common underlying
electrical activity: residual motion, photobleaching, and correlated
background fluorescence can also generate strong spatial coherence.
Distinguishing these contributions is therefore a prerequisite for
interpreting the reconstructed waveform as a physiological voltage
signal.
\subsection{Variance stabilization}
\label{sec:variance_stabilization_voltage}
In photon-limited recordings, the noise variance depends on fluorescence
intensity [Eq.~\eqref{eq:heteroskedastic_variance}]. After fitting the
Poisson--Gaussian noise model \cite{Foi2008}, a generalized Anscombe
transform can make the variance approximately constant before
reconstruction. An inverse that accounts for transformation bias is
especially important at low photon counts, where errors in fluorescence
amplitude can affect the interpretation of small voltage transients
\cite{MakitaloFoi2013}.

The transform rescales fluctuations according to the fitted mean--variance
relation. A fluctuation of a given size in a bright region can then be
judged relative to the larger shot noise expected there. The transform
alone leaves the observed fluctuations in place. Noise suppression occurs
during reconstruction, and the result should be converted back to the
fluorescence scale before estimating \(\Delta F/F\).
\subsection{Denoising by recurrence}
\label{sec:bm3d_voltage}
Repeated voltage waveforms provide temporal redundancy that can be
exploited to distinguish reproducible physiological signals from
random fluctuations. Unlike conventional filtering methods, which
primarily rely on the spectral properties of the signal and noise,
recurrence-based methods exploit similarities between spatial or
temporal patterns, even when they are widely separated in space
or time.\\
A representative approach is the block-matching and three-dimensional
filtering (BM3D) algorithm, originally developed for image denoising
\cite{Dabov2007}. The method consists of four successive operations:
(i) identifying image patches similar to a reference patch using a
distance criterion, typically the Euclidean distance;
(ii) stacking these patches into a three-dimensional array
$\mathbf{G}$;
(iii) jointly filtering the grouped patches in a sparse transform
domain; and
(iv) reconstructing the image by weighted averaging of overlapping
denoised patches. The collaborative filtering step is expressed as
\begin{equation}
    \widehat{\mathbf{G}} =
    \mathcal{T}^{-1}
    \left[
    \mathcal{H}_{\lambda}
    \left(\mathcal{T}(\mathbf{G})\right)
    \right],
    \label{eq:BM3D}
\end{equation}
where $\mathcal{T}$ denotes a three-dimensional transform and
$\mathcal{H}_{\lambda}$ is a hard-thresholding operator that suppresses
coefficients with absolute values below a threshold $\lambda$.
A second filtering stage uses empirical Wiener filtering based on
the initial denoised estimate. The third dimension in
the original BM3D algorithm corresponds to the stacking of similar
spatial patches rather than to time.\\
In the adaptation of BM3D to optical voltage recordings
\cite{Dabov2007,Dora2022Thesis}, spatial patches are replaced by
short temporal windows extracted from fluorescence time series.
For a signal $Y(t)$, the segments are
\begin{equation}
    \mathbf{y}_i =
    \left(Y(t_i+k\Delta t)\right)_{k=0}^{m-1},
\end{equation}
where $\Delta t$ is the sampling interval and $m$ is the number
of samples per window. Similar segments can be identified using
a distance that accounts for temporal misalignment,
\begin{equation}
    d_{ij}^{2} =
    \min_{|\ell|\leq \ell_{\max}}
    \frac{1}{m}
    \sum_{k=0}^{m-1}
    \left[
    Y(t_i+k\Delta t) -
    Y(t_j+(k+\ell)\Delta t)
    \right]^2,
    \label{eq:BM3D_distance}
\end{equation}
where $\ell_{\max}$ defines the maximal admissible temporal shift.
The matched segments are aligned and grouped into a matrix.
A temporal wavelet transform represents sharp transients at
multiple scales, while a complementary transform along the
grouping dimension exploits their recurrence. Collaborative
filtering, analogous to Eq.~\eqref{eq:BM3D}, suppresses
noise-dominated coefficients, and overlapping windows are
subsequently aggregated to reconstruct the voltage-related
fluorescence time series.\\
The efficiency of this procedure depends on the recurrence
and variability of the underlying voltage waveforms. Accurate
alignment is particularly important because small temporal
offsets can broaden narrow spikes and reduce their peak
amplitudes. Similarly, grouping events with different amplitudes
or durations may suppress physiologically relevant variability.
Moreover, classical BM3D assumes additive Gaussian noise,
whereas optical recordings are often contaminated by
signal-dependent Poisson--Gaussian noise, which may require
a preliminary variance-stabilizing transformation.\\
More generally, penalized matrix decomposition exploits
redundancy across multiple spatial and temporal components,
whereas learning-based methods such as DeepInterpolation
exploit the predictability of a signal from neighboring samples
\cite{Witten2009,Buchanan2018,Lecoq2021}. Although these approaches
can substantially reduce noise, their performance depends on
the statistical structure of the recordings. Strong regularization,
insufficient recurrence, or inappropriate training data can
suppress rare, spatially restricted, or unusually fast voltage
events. Consequently, denoising performance should be assessed
not only in terms of noise reduction but also in terms of the
preservation of physiological observables, including event
amplitudes, durations, inter-event intervals, and the relative
occurrence of depolarization and hyperpolarization events.
\subsection{Waveform fidelity and event detection}
\label{sec:denoising_validation}
\begin{figure}[htbp]
\centering
\includegraphics[width=0.95\linewidth]{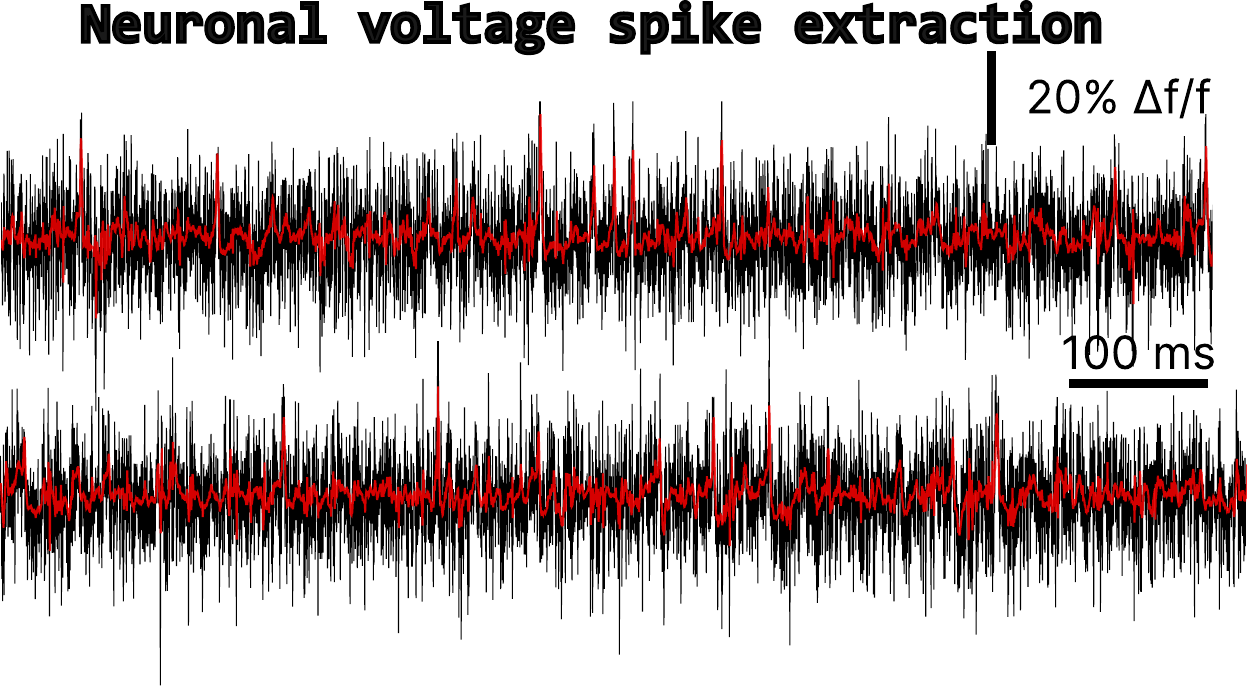}
\caption{\textbf{Waveform fidelity in  voltage recordings.}
 Voltage recording from a neuron expressing JEDI. Raw fluorescence signal (black) exhibits high-frequency photon shot noise that obscures individual spike events (adapted from \cite{Dora2022Thesis}). The denoised signal (red), obtained via rank-$r$ singular value decomposition ($r = 3$--$5$ components), reveals clear spike trains with preserved temporal structure and amplitude. Denoising enhances signal-to-noise ratio by factor $\sim 3$--$4$ without introducing significant temporal distortion ($\Delta t < 1$ ms timing accuracy). The success of spatial denoising reflects strong correlation across multiple scanning volumes within the neuronal soma ($\rho > 0.6$), enabling effective separation of signal (low-rank) from noise (full-rank).}
\label{fig:denoising_voltage}
\end{figure}

Noise reduction and physiological signal reconstruction are not
necessarily equivalent: a smoother fluorescence trace
can exhibit a lower mean-squared error while underestimating spike
amplitudes, broadening narrow transients, or distorting their timing.
This distinction is particularly relevant to the recurrence-based
methods discussed in Sec.~\ref{sec:bm3d_voltage}, where grouping
similar waveforms can reduce noise at the expense of genuine
event-to-event variability. The validation of a denoising procedure
should therefore address two distinct questions: how accurately
the underlying waveform is reconstructed, and how reliably
individual physiological events can be detected.
\paragraph{Validation of waveform reconstruction.}
Waveform fidelity can be assessed against a reference optical
trace with a higher signal-to-noise ratio (SNR), or against
simultaneous electrophysiological measurements when available
(Fig.~\ref{fig:denoising_voltage}). One experimental approach
consists of recording fluorescence signals from several excitation
volumes sampling the same neuron. The trace from one volume is
denoised, while the remaining traces are aligned, normalized,
and combined to construct a reference signal with improved
photon statistics.\\
Denoting the reconstructed signal by $\widehat{S}(t)$ and the
reference signal by $S_{\mathrm{ref}}(t)$, a conventional measure
of reconstruction accuracy is the mean-squared error (MSE),
\begin{equation}
    \mathrm{MSE}
    =
    \frac{1}{T}
    \int_0^T
    \left[
        \widehat{S}(t)-S_{\mathrm{ref}}(t)
    \right]^2\,dt.
    \label{eq:denoising_mse}
\end{equation}
However, this global measure can be dominated by the long
intervals separating individual voltage events, particularly
when the events occupy only a small fraction of the recording.
Consequently, a small mean-squared error does not necessarily
imply an accurate reconstruction of the amplitude, duration,
or rising phase of an action potential.\\
In the comparison reported by Dora, spatial denoising achieved
a lower global mean-squared error, whereas denoising the
one-dimensional temporal trace better preserved spike peaks
and the rising phase of action potentials
\cite{Dora2022Thesis}. This observation illustrates the importance
of complementing global reconstruction metrics with local
measures of waveform fidelity, including peak amplitude,
rise time, duration, and temporal displacement relative to
the reference waveform.\\
A pooled optical reference is informative only when the
different excitation volumes sample the same underlying
electrical activity. Local differences in membrane voltage,
indicator expression, optical sensitivity, or motion can
otherwise introduce systematic discrepancies between the
individual traces and the pooled reference. Furthermore,
the pooled optical trace remains a noisy estimate of the
underlying fluorescence signal rather than a direct measurement
of membrane voltage. Simultaneous electrophysiological
measurements, where feasible, provide an independent means
of validating the timing and amplitude of voltage fluctuations,
taking into account the response kinetics and voltage sensitivity
of the fluorescent indicator.
\paragraph{Detection of individual voltage events.}
Event detection constitutes a separate statistical problem
from waveform reconstruction. While reconstruction aims to
estimate the underlying continuous signal, event detection
aims to identify the occurrence of individual physiological
transients and to characterize their statistical properties.

When the expected waveform is approximately known, as in
the case of stereotyped action potentials, a matched filter
can exploit this prior information to improve detection.
For a baseline-corrected fluorescence trace $Y(t)$ and a
reference waveform $h(t)$, the matched-filter response in
the additive white Gaussian noise approximation is
proportional to
\begin{equation}
    C(\tau)
    =
    \int Y(t)h(t-\tau)\,dt.
    \label{eq:matched_filter_voltage}
\end{equation}
Local maxima of $C(\tau)$ exceeding a suitable threshold
identify candidate occurrences of the reference waveform.
In the presence of temporally correlated noise, the matched
filter should additionally account for the noise covariance.
In a discrete representation, the corresponding normalized
detection statistic can be written as
\begin{equation}
    C(\tau)
    =
    \frac{
        \mathbf{h}_{\tau}^{\mathsf{T}}
        \boldsymbol{\Sigma}^{-1}\mathbf{y}
    }{
        \sqrt{
        \mathbf{h}_{\tau}^{\mathsf{T}}
        \boldsymbol{\Sigma}^{-1}\mathbf{h}_{\tau}
        }
    },
    \label{eq:matched_filter_correlated_noise}
\end{equation}
where $\boldsymbol{\Sigma}$ denotes the noise covariance
matrix, $\mathbf{y}$ the observed signal, and
$\mathbf{h}_{\tau}$ the temporally shifted reference waveform.
This formulation accounts for the fact that different
temporal components of the noise need not contribute equally
to the uncertainty in event detection.\\
The situation is considerably more difficult when the
physiological waveform is not known in advance, as may be
the case for small voltage fluctuations in astrocytic
processes and other subcellular compartments. In contrast
to stereotyped neuronal action potentials, these fluctuations
may exhibit a broad distribution of amplitudes, durations,
and temporal profiles, with insufficient recurrence to
justify template-based detection. Imposing a predefined
waveform can therefore introduce a systematic selection
bias, favoring the detection of events that resemble the
assumed template while suppressing other potentially
relevant fluctuations.\\
An alternative approach consists of characterizing candidate
events by their local prominence, amplitude, duration, and
temporal separation, without prescribing their waveform.
Positive and negative fluorescence transients should be
analyzed separately, with their interpretation as depolarizing
or hyperpolarizing events depending on the calibrated response
of the voltage indicator. The fundamental difficulty is then
to determine whether the statistical properties of these
candidate events differ significantly from those expected
for extreme fluctuations of the measurement noise.\\
Detection thresholds should be calibrated against local
noise statistics because both background fluorescence
intensity and the reconstruction procedure can modify
the distribution of apparent peaks. In particular,
denoising can introduce temporal and spatial correlations,
thereby generating apparently coherent fluctuations even
in the absence of an underlying physiological event.
The detection of a transient in a reconstructed signal
is therefore not, by itself, sufficient evidence for its
physiological origin.

A statistical validation procedure consists of generating
surrogate recordings under a null hypothesis $\mathcal{H}_0$
that excludes the voltage events of interest. These surrogate
recordings should reproduce, as closely as possible, the
intensity-dependent variance, temporal correlations, and,
where relevant, spatial correlations of the experimental
noise. Slow variations in fluorescence intensity, such as
those induced by photobleaching, should also be incorporated
when they affect the local noise statistics. The complete
reconstruction and event-detection procedure is then applied
to each surrogate recording.

For an observed event characterized by a detection statistic
$P_{\mathrm{obs}}$, such as its local prominence, the
statistical significance can be estimated from
\begin{equation}
    p
    =
    \mathbb{P}_{\mathcal{H}_0}
    \left(
        P \geq P_{\mathrm{obs}}
    \right),
    \label{eq:voltage_event_significance}
\end{equation}
where $P$ denotes the corresponding statistic obtained
under the null hypothesis. Importantly, the selection of
candidate events must itself be reproduced in the surrogate
analysis to account for the statistical bias introduced
by searching for local extrema.

For example, when testing whether the largest observed
event within a temporal window exceeds the fluctuations
expected from noise alone, the relevant statistic is
the maximum prominence,
\begin{equation}
    M_T = \max_{i:\,t_i\in[0,T]} P_i,
    \label{eq:maximum_event_prominence}
\end{equation}
where $P_i$ denotes the prominence of the candidate event
occurring at time $t_i$. The observed maximum can then be
compared with the distribution of maxima obtained from
surrogate recordings of identical duration. This procedure
connects the detection of rare voltage events to the
statistics of extreme fluctuations in correlated stochastic
processes.

When events are detected across many temporal windows or
spatial locations, statistical significance must also
account for multiple hypothesis testing. Controlling the
false discovery rate, together with estimating detection
sensitivity using independently validated or simulated
voltage events, helps distinguish a method that genuinely
recovers weak physiological fluctuations from one that
simply reduces the number of detected candidates.

Beyond the detection of individual events, the comparison
between experimental and surrogate recordings can be
extended to the joint distributions of event amplitude,
duration, and inter-event intervals. Such an analysis may
reveal statistical signatures of physiological activity
even when the origin of individual fluorescence transients
cannot be established with sufficient confidence.
\paragraph{Photon statistics and resolution limits.}
Ultimately, the accuracy of voltage reconstruction is
constrained by the number of detected photons. In the
shot-noise limit, assuming a well-estimated baseline
fluorescence, the signal-to-noise ratio associated with
a fractional fluorescence change $\Delta F/F$ scales as
\begin{equation}
    \mathrm{SNR}
    \simeq
    \left|\frac{\Delta F}{F}\right|
    \sqrt{N_{\gamma}},
    \label{eq:voltage_photon_snr}
\end{equation}
where $N_{\gamma}$ is the expected number of photons
detected during the measurement interval.

Doubling the signal-to-noise ratio at fixed fractional
fluorescence response therefore requires approximately
four times as many detected photons. Longer integration
times and spatial pooling can improve photon statistics,
but generally at the expense of temporal or spatial
resolution. Temporal integration can attenuate fast voltage
transients, whereas spatial pooling can average out voltage
differences between neighboring membrane compartments.

These limitations become particularly severe when the
spatial extent of the physiological event is comparable
to or smaller than the optical excitation volume. In this
regime, increasing the number of pooled pixels does not
necessarily improve the detectability of the event, since
the additional photons may originate predominantly from
regions that do not participate in the voltage fluctuation.
The reduction in noise variance must then be balanced
against the dilution of the physiological signal.

For measurements in cellular nanodomains, the relevant
criterion is therefore not simply the reduction of noise
variance, but whether the reconstructed signal preserves
the local amplitude, polarity, duration, and timing
required for physiological interpretation.
\subsection{Perspective}
\label{sec:denoising_perspective}
The central problem in optical voltage reconstruction is one of
statistical identifiability: under which conditions can membrane
voltage dynamics be distinguished from measurement noise and
background fluctuations? Each denoising method introduces assumptions
about the underlying signal, such as spatial coherence, transform
sparsity, waveform recurrence, or statistical regularities learned
from data. The analysis developed by Dora illustrates how the
physical origin of measurement noise can guide the choice of a
reconstruction algorithm, combining photon statistics, variance
stabilization, and waveform recurrence \cite{Dora2022Thesis}.

An important distinction remains between the reconstruction of
stereotyped neuronal action potentials and the identification of
weak, heterogeneous voltage fluctuations in cellular nanodomains.
While recurrent waveforms provide statistical redundancy that can
partially compensate for limited photon statistics, rare and
spatially restricted events may not benefit from such redundancy.
This limitation is particularly relevant to dendritic spines and
fine astrocytic processes, where imposing strong assumptions on
the expected waveform may suppress precisely those voltage
fluctuations that the experiment seeks to resolve.

A promising direction is to combine statistical reconstruction
with biophysical models of membrane voltage dynamics. In a
Bayesian formulation, the reconstructed voltage is characterized
by the posterior distribution
\begin{equation}
    p(V\mid Y,\boldsymbol{\theta},\boldsymbol{\phi})
    \propto
    p(Y\mid V,\boldsymbol{\theta})
    p(V\mid\boldsymbol{\phi}),
    \label{eq:voltage_bayesian_reconstruction}
\end{equation}
where $Y$ denotes the recorded fluorescence, $V$ the underlying
spatiotemporal membrane voltage, $\boldsymbol{\theta}$ the optical
measurement parameters, and $\boldsymbol{\phi}$ the biophysical
parameters. The likelihood accounts for photon statistics,
indicator response kinetics, and optical resolution, whereas
the prior can incorporate physical constraints derived from
stochastic cable equations or electrodiffusion models.

Such a formulation provides a framework for quantifying uncertainty
and distinguishing the information contained in the measurements
from that introduced by the reconstruction model. Ultimately,
computational denoising does not replace measurement physics;
its purpose is to establish which voltage dynamics are supported
by the recorded photons and which remain experimentally unresolved.
\section{{Modeling nanodomain dynamics with electrodiffusion}}\label{sec:ed_model}
The experimental observations reviewed above raise the
question of how local ionic fluxes, electric fields and
geometry interact to generate voltage nanodomains.
To address this question, we introduce the
Poisson--Nernst--Planck framework and examine how spatially
resolved electrodiffusion models can be reduced to
analytically tractable descriptions of subcellular
electrical properties.
Computational models have been used to relate recorded voltages to the underlying micro-geometry of neuronal compartments. Thin dendrites, axonal boutons, and especially dendritic spines impose severe geometric constraints on ionic movement. These constraints can generate heterogeneous ion concentrations, local electric fields, and nonlinear filtering effects that strongly shape the recorded signal. To quantify how such structures influence voltage dynamics and explore how local ion accumulation or depletion affects excitability, we review in this section voltage modeling, leading to electrical filtering properties of subcellular domains such as dendritic spines.\\
For decades, neuronal modeling has relied on cable theory {\cite{Koch2004Biophysics}}, which provides a description of membrane voltage propagation in branched structures. Cable theory is based on two key assumptions: \textbf{1-} ionic concentrations remain effectively constant in time and space, and \textbf{2} axial current flow is purely Ohmic, governed by a resistive cytoplasm and capacitive membrane. These assumptions are well justified in large neuronal processes. However, in compartments such as nanodomains, dendritic spines or presynaptic terminals, where volumes are on the order of femtoliters and ionic fluxes are intense—local changes in ion concentrations, diffusion, and electrodiffusion coupling can become significant and the two assumptions break down at the nanoscale . Under these conditions, cable theory cannot capture the emergence of strong local gradients of electric potential, nor can it describe how transient ion accumulation alters driving forces and membrane currents. {We first present the PNP equations and then derive reduced descriptions of local potential differences.}
\subsection{The Poisson--Nernst--Planck equations}
Electrodiffusion theory has been successfully applied to
the study of ionic channels
{\cite{baricloneisenberg,barcilon,GHH1943,nadlerschuss,Singer,Taflia}}, often relying on cylindrical
geometries that provide a fundamental simplification,
as well as to transport in homogeneous electrolytes.
Electrodiffusion in electrolytes is the process by which
the motion of ions in solution is driven by two physical
mechanisms: diffusion and electrical drift.
The Nernst and Planck equations
\cite{Nernst,Nernst2,Planck} form the basis of the
physical description of electrodiffusion.\\
The resulting Nernst--Planck (NP) equation describes
the evolution of the number density $\rho_i(\x,t)$
of a charged ionic species $i$ in the presence of
an electrical field $\mathbf{E}(\x,t)$.
Conservation of ionic particles yields
\beq\label{Nernst_Planck_intro}
\frac{1}{D_i}\frac{\p \rho_i(\x,t)}{\p t}
&=&
\nabla\cdot\left(
\nabla\rho_i(\x,t)
-z_i\gamma\rho_i(\x,t)\mathbf{E}(\x,t)
\right),
\eeq
where $D_i$ is the diffusion coefficient,
$z_i$ is the ionic valence, $e$ is the elementary
charge, $k_BT$ is the thermal energy, and
$\gamma=e/(k_BT)$ is the inverse thermal voltage.
For uncharged particles ($z_i=0$), this equation
reduces to the classical diffusion equation
\cite{Schuss:Book}.

The electrical field is given by
$\mathbf{E}(\x,t)=-\nabla\Phi(\x,t)$, where
$\Phi(\x,t)$ is the electrical potential.
For a spatially uniform electrical permittivity,
the potential generated by the charge distribution
satisfies the classical Poisson equation:
\beq\label{Gauss}
\Delta\Phi(\x,t)
&=&
-\frac{e}{\varepsilon}
\sum_{i=1}^{n}z_i\rho_i(\x,t),
\eeq
where $\Delta$ is the Laplacian operator and
$\varepsilon=\varepsilon_r\varepsilon_0$ is the
electrical permittivity, with $\varepsilon_r$
the relative permittivity and $\varepsilon_0$
the vacuum permittivity.
Fixed charges can also be incorporated into
Eq.~\eqref{Gauss} {\cite{nadlerschuss,Zheng_2011}}.
Equations~\eqref{Nernst_Planck_intro} and
\eqref{Gauss} together form the
Poisson--Nernst--Planck (PNP) equations.\\
For a 1:1 electrolyte confined within a bounded
domain $\Omega$, we denote the molar concentrations
of positive and negative ions by $c_+(\x,t)$ and
$c_-(\x,t)$, respectively.
The molar concentration and ionic number density
are related by $\rho_i=N_Ac_i$, where $N_A$ is
Avogadro's constant.
The electrical potential $\Phi(\x,t)$ then satisfies
\beq
\Delta\Phi(\x,t)
=
\frac{F}{\varepsilon}
\left(c_-(\x,t)-c_+(\x,t)\right),
\qquad \x\in\Omega,
\label{Poisson}
\eeq
where $F=N_Ae$ is the Faraday constant and
$\varepsilon$ is the electrical permittivity
of the nanocompartment.

The transport of positive and negative ions is
described by
\beq
\frac{\p c_i(\x,t)}{\p t}
=
D_i\nabla\cdot
\left(
\nabla c_i+z_i\gamma c_i\nabla\Phi
\right)(\x,t),
\qquad \x\in\Omega,
\label{Nernst-Planck}
\eeq
where $i\in\{+,-\}$ denotes the positive and
negative ionic species, with diffusion coefficients
$D_+$ and $D_-$ and valences $z_+=1$ and $z_-=-1$,
respectively.
An important question is whether local
electroneutrality can be assumed throughout the
domain at all times. A common approximation to the PNP equations
consists in replacing the Poisson equation
\eqref{Gauss} with a local electroneutrality
condition \cite{Bard1,Rubinstein}: in terms of molar concentrations,
\beq
\sum_{i=1}^{n}z_i c_i(\x,t)
&=&0,
\qquad \x\in\Omega.
\eeq
In other words, the total positive and negative
charge densities balance locally, ensuring
macroscopic electrical neutrality.\\
This approximation is routinely used in
electrochemistry when the characteristic size
$L_c$ of the domain is much larger than the
Debye length \cite{Rubinstein}, defined by
\beq
\lambda_D
&=&
\sqrt{
\frac{\varepsilon k_BT}
{eF\displaystyle\sum_{i=1}^{n}z_i^2c_i^0}
},
\eeq
where $c_i^0$ is the bulk molar concentration
of ionic species $i$ \cite{Debye}.
However, imposing strict local electroneutrality
does not resolve the charge separation occurring
within thin boundary layers near membranes.
In geometries characterized by multiple spatial
scales, ranging from tens of nanometers to a few
micrometers, the validity of the electroneutrality
approximation requires particular attention.
Indeed, local charge separation can generate
large electrical fields and spatial heterogeneities
in the charge distribution
{\cite{Holcman2015,cartailler2017electrostatics,STINCHCOMBE}.}
This issue is particularly relevant in the vicinity
of ionic channels that regulate ion transport
across cellular membranes.
Channels such as AMPA and NMDA receptors
{\cite{Hille,Koch2004Biophysics,yuste2010dendritic,kandel2000}} are selective for cations and, upon activation, mediate ionic currents involving $\mathrm{Na}^+$,
$\mathrm{K}^+$ and, depending on the channel type, $\mathrm{Ca}^{2+}$.
The resulting net charge influx can generate local charge imbalances.
Yet, how the geometry of small cellular
compartments influences the spatial distribution of the electrical potential $\Phi$ in the presence of an excess of positive charges
remains an important question.
\subsection{Voltage dynamics between neighboring channels}
\begin{figure}[H]
    \centering
    \includegraphics[width=\textwidth]{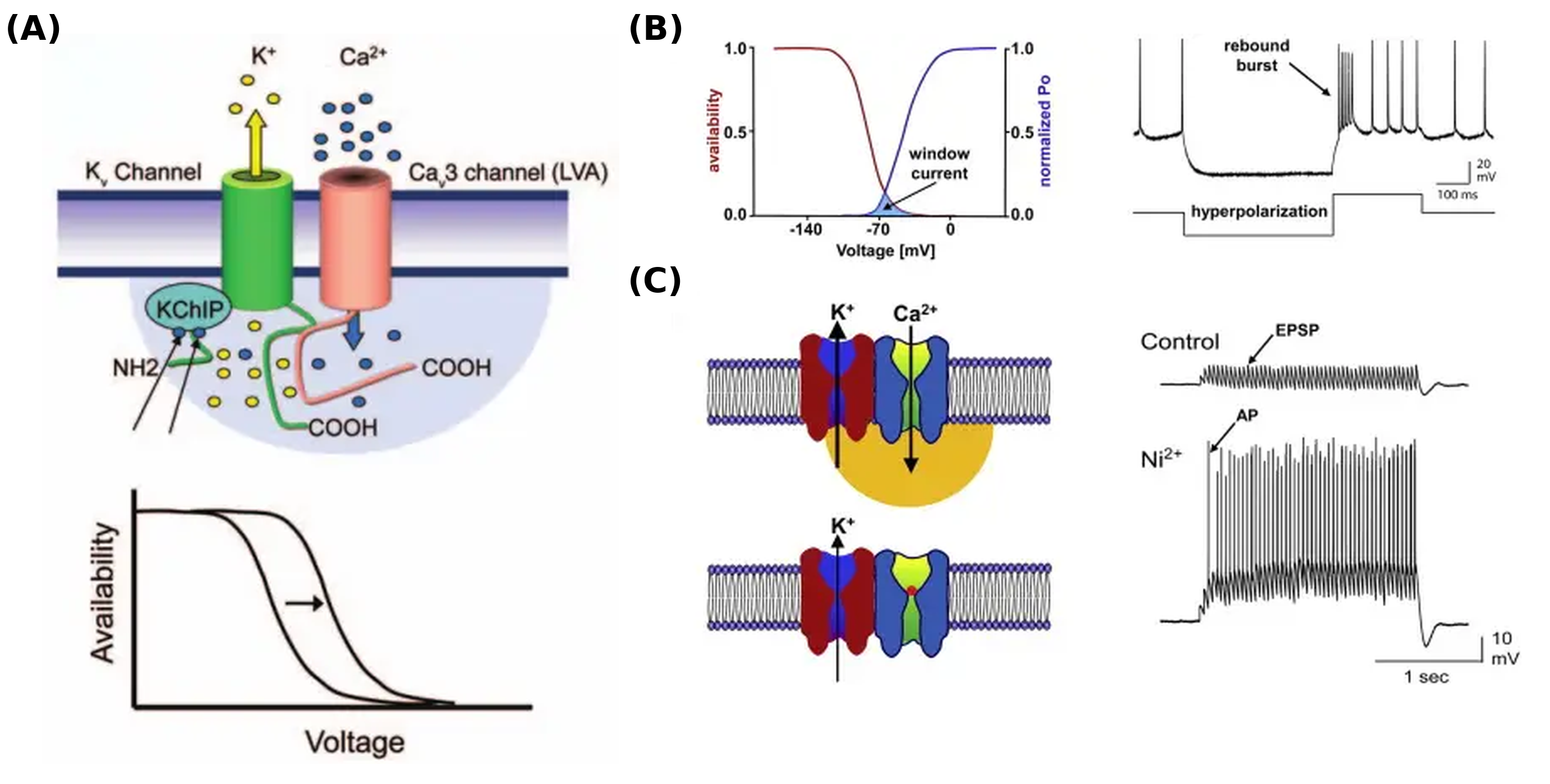}
    \caption{\textbf{Functional coupling between voltage-gated
    potassium and low-voltage-activated calcium channels.}
    \textbf{(A)} Molecular and functional coupling between
    $K_{\mathrm{v}}$ and $\mathrm{Ca}_{\mathrm{v}}3$ channels
    mediated by the calcium-sensitive auxiliary protein KChIP.
    Calcium entry induces a depolarizing shift in the
    steady-state availability of the potassium channels.
    \textbf{(B)} Voltage-dependent activation and inactivation
    of T-type calcium channels, defining a window current.
    Hyperpolarization removes channel inactivation, allowing
    a rebound burst upon subsequent depolarization.
    \textbf{(C)} Schematic representation of calcium-dependent
    modulation of potassium currents and its consequences
    for neuronal excitability. Pharmacological inhibition
    of calcium entry by $\mathrm{Ni}^{2+}$ promotes the
    generation of action potentials in response to
    excitatory synaptic stimulation. {Adapted from} \cite{zamponi2011}.}
    \label{fig:Kv_Cav3_coupling}
\end{figure}

{We focus here on defining the nanoregion surrounding voltage-sensitive channels whose activation depends critically on local variations of the membrane potential. Active neighboring channels can modify the local potential landscape and thereby modulate the open probability of voltage-gated channels. In addition, Ca$^{2+}$ entry can regulate nearby K$^+$ channels via calcium-sensitive auxiliary proteins (Fig.~\ref{fig:Kv_Cav3_coupling}) \cite{zamponi2011}. The latter illustrates calcium-mediated functional coupling; it is not direct evidence of voltage-mediated channel--channel coupling. The electrodiffusion model below investigates the latter as a distinct possible mechanism.\\}
To model the emergence of these domain, it is possible to use the PNP eqs. \ref{Nernst_Planck_intro}-\ref{Gauss} with the boundary conditions imposed on the PNP system: we model an ensemble of two channels (Fig. \ref{fig:ball}) as two small disk-shaped patches, $\partial\Omega_{A_1}$ and $\partial\Omega_{A_2}$, of radii $A_1$ and $A_2$ and centered at positions $\x_1$ and $\x_2$ on a membrane. {These patches represent an influx site and an exit reservoir embedded in an otherwise impermeable membrane. They are idealized analogues of channel neighborhoods, not a quantitative model of a Ca$_v$--K$_v$ pair: the derivation below uses a 1:1 monovalent electrolyte, and the exit reservoir is not ion-selective.} This idealized geometry allows us to encode the essential features of channel-specific boundary conditions while capturing the local electrodiffusion interactions between neighboring voltage-gated channels.\\
To model an inward current of positive ions through
$\partial\Omega_{A_1}$, we impose a Neumann-type boundary
condition prescribing a constant inward electrical current
$I$, carried exclusively by positive ions, while negative
ions cannot cross this patch.
At the exit patch $\partial\Omega_{A_2}$, we impose
Dirichlet boundary conditions fixing the ionic concentrations
at a constant value $c_0$, representing an ionic reservoir
at equilibrium.
The remainder of the membrane, $\partial\Omega_r$,
is reflecting to both ionic species.
Using the Nernst--Planck flux densities of positive and
negative ions,
\[
\mathbf{j}_i(\x,t)
=
-D_i\left(
\nabla c_i+z_i\gamma c_i\nabla\Phi
\right)(\x,t),
\qquad i\in\{+,-\},
\]
where $z_+=1$, $z_-=-1$, and $\mathbf{n}$ denotes the
outward unit normal to the boundary, we obtain the
following boundary conditions:
\begin{subequations}\label{pnp_BC}
\begin{align}
\n \cdot \mathbf{j}_+(\x,t) +\frac{I}{F\pi A_1^2} =0, \quad \n \cdot \mathbf{j}_-(\x,t) &=0,
\quad \x \in \partial\Omega_{A_1}, \label{influx}
\\
c_+(\x,t)=c_-(\x,t) &=c_0, \quad
\x \in \partial\Omega_{A_2},\label{cte}
\\
\n \cdot \mathbf{j}_+(\x,t) =\n \cdot \mathbf{j}_-(\x,t) &= 0, \quad \x \in \partial\Omega_r.
\end{align}
Here, $A_1$ denotes the radius of the circular influx
patch, $\pi A_1^2$ its surface area, and $F$ is the
Faraday constant. Boundary conditions are also required for the electricalpotential $\Phi$. Neglecting membrane capacitance and
surface charge, we impose a vanishing normal component
of the electrical field everywhere except on the exit
patch, where the potential is set to zero:
\begin{align}
\n \cdot \nabla\Phi(\x,t)
&=0,
\qquad
\x\in\partial\Omega\setminus\partial\Omega_{A_2},
\\
\Phi(\x,t)
&=0,
\qquad
\x\in\partial\Omega_{A_2}.
\end{align}
\end{subequations}
These boundary conditions capture the essential
biophysical constraints of the system: a localized
source of positive charge, an ionic reservoir that
fixes both the concentrations and the reference
electrical potential, and an otherwise insulating
membrane.
Together, they determine how ions entering through
a single channel redistribute within the domain
and how this redistribution shapes the local
electrical potential experienced by nearby channels.
\subsubsection*{Voltage dynamics in channel nanodomains} 
\begin{figure}[H]
\centering
\includegraphics[width=\linewidth]{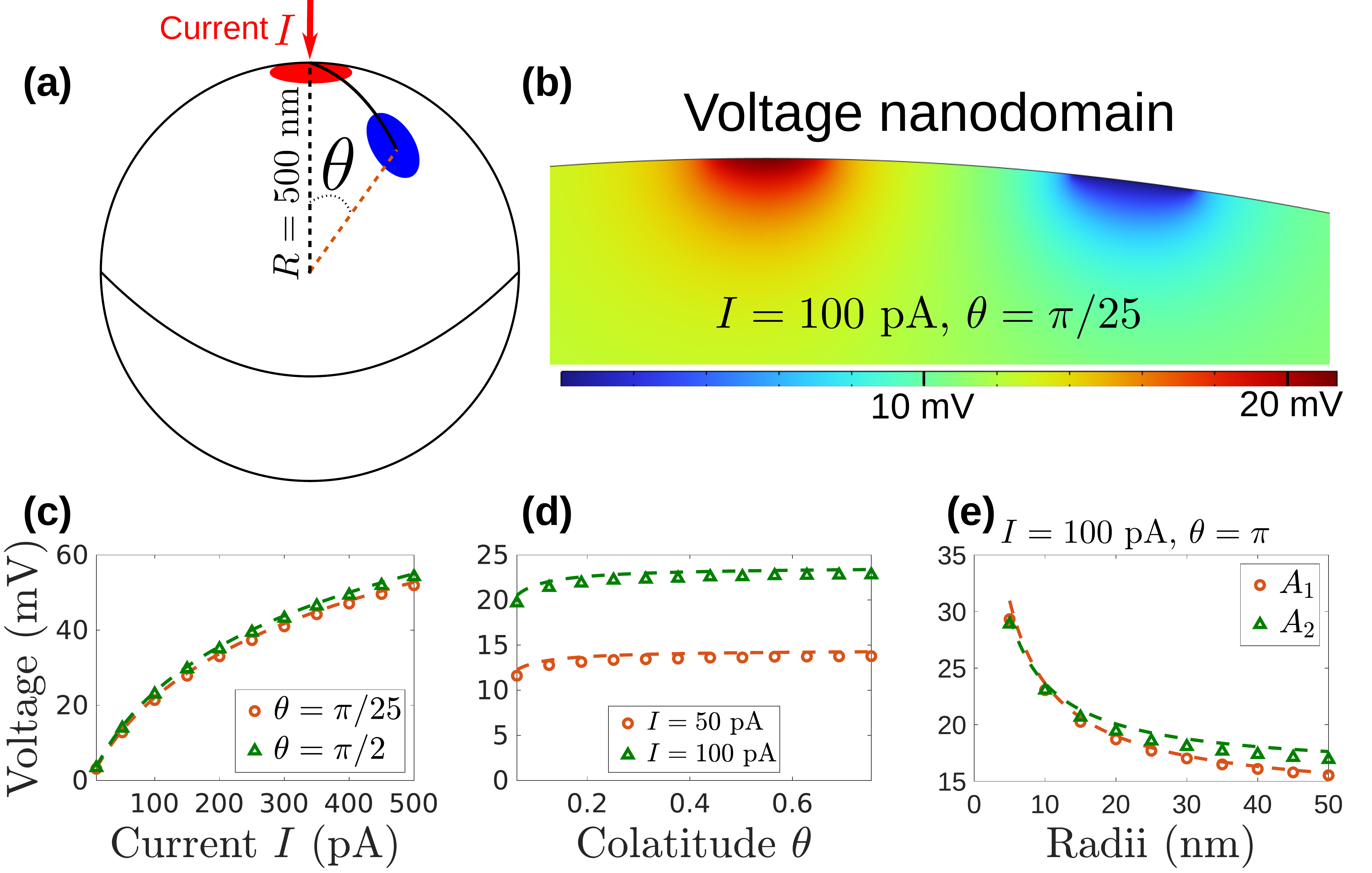}
  \caption{\textbf{Current-voltage ($I$-$\Phi$) relations, spherical domain.} (\textbf{a}) A ball of radius $R = 500$ nm, with influx $\p\Omega_{A_1}$ at the North Pole and colatitude $\theta$ fixing the position of the exit channel. (\textbf{b}) A voltage nano-domain, $I = 100$ pA. (\textbf{c}) Current-voltage ($I$-$\Phi$) relations. (\textbf{d}) Voltage vs colatitude $\theta$. (\textbf{e}) Voltage vs radii $A_1$ (in orange, with $A_2 = 10$ nm) and $A_2$ (in green, with $A_1 = 10$ nm). Dashed curves in \textbf{c}-\textbf{e} correspond to formula eq.~\eqref{vdiff} with function $F(A_1,A_2)$ as defined in eq.~\eqref{F_sph}. Circle and triangle symbols show COMSOL simulation results. Parameters are $A_1 = A_2 = 10$ nm, with others taken from Table~\ref{table:param}.}
\label{fig:ball}
\end{figure}

We shall now summarize the principle for computing the voltage from the PNP model, eqs.~\eqref{Poisson}--\eqref{Nernst-Planck}, with  boundary conditions \eqref{pnp_BC} using the electroneutrality condition {\cite{paquin2024voltage}}. These computations provide explicit estimates for the voltage drop generated between two narrow membrane channels in the limit $|\partial\Omega_{A_j}| \ll |\partial\Omega|$ for $j=1,2$ {\cite{paquin2024voltage}}. \\
The computational method to solve for the steady-state distribution, with $c_+ \equiv c_+(\x)$, $c_- \equiv c_-(\x)$ and $\Phi \equiv \Phi(\x)$, follows the steps below. The Debye length ${\lambda_D = \sqrt{\frac{\varepsilon}{2\gamma F c_0}}}$ is of the order of $1$~nm—much smaller than the domain size when $c_0$ is in the hundreds of millimolars, thus we consider that the medium has reached electroneutrality. We shall use the following concentration sum
\beq \label{SSSSS}
\mathcal{S}(\x) = c_+(\x) + c_-(\x) - 2c_0, \quad \text{with} \quad c_+(\x) = c_-(\x)\,,
\eeq
which satisfies the equation
\begin{subequations}\label{eq:laplace}
\beq
{\Delta \mathcal{S}(\x) = 0, \quad \x \in \Omega}
\eeq
with boundary conditions:
\beq
\begin{cases}
& \n\cdot \nabla \mathcal{S}(\x) = \frac{I}{F D_+ \pi A_1^2}, \quad \x \in \p\Omega_{A_1} \\
& \mathcal{S}(\x) = 0, \quad \x \in \p\Omega_{A_2} \\
& \n \cdot \nabla \mathcal{S}(\x) = 0, \quad \x \in \p\Omega_r
\end{cases}\,.
\eeq
\end{subequations}
Such formulation is a classical partial differential equation (mixed Neumann-Dirichlet boundary value problem) {with a given influx on a tangent disk} $\p\Omega_{A_1}$ of radius $A_1$ centered in $\x_1$, and absorption condition in $\p\Omega_{A_2}$ of radius $A_2$ centered in $\x_2$. We shall now briefly explain the derivation of the solution based on the Neumann Green's function $G_s(\x;\y)$ \cite{holcman2018asymptotics} with singularity $\y$ on the boundary $\p\Omega$. It is solution of
\beq\label{eq:gf}
\Delta G_s(\x;\y) = \frac{R}{|\Omega|}\,, \, \x \in \Omega\,, \y \in \p\Omega\,, \quad \n \cdot \nabla G_s(\x;\y) = R\delta(\x-\y)\,, \, \x,\y \in \p\Omega\,,
\eeq
with $\int_\Omega G_s(\x;\y)d\x = 0$, while $R$ is the characteristic length scale of the domain. For convex geometries, $R$ is defined as the radius of the largest inscribed ball,
\beq
R = \max_{r}\{\, r \mid B(\x,r)\subset \Omega \,\}. \label{def_R}
\eeq
The behavior of $G_s(\x;\y)$ near the singular diagonal $\x = \y$ is given explicitly by {\cite{Holcman2015}}
\beq\label{eq:sing_behavior}
G_s(\x;\y) \approx \frac{R}{2\pi\|\x-\y\|} - \frac{RH(\y)}{4\pi}\log\left(\frac{\|\x-\y\|}{R} \right) + O(1)\,,
\eeq
where $H(\y)$ is the mean surface curvature in $\y$ on the boundary. Green's identity given by
\begin{equation}\label{eq:greenid}
\int_{\Omega}\left( G_s(\x;\y)\Delta \mathcal{S}(\x) - \mathcal{S}(\x) \Delta G_s(\x;\y) \right) d\x = \int_{\p \Omega} \left( G_s(\x;\y)\frac{\p \mathcal{S}(\x)}{\p \n} - \mathcal{S}(\x) \frac{\p G_s(\x;\y)}{\p \n} \right)d\x\,,
\end{equation}
is used for the substitution of \eqref{eq:laplace} and \eqref{eq:gf} yielding
\beq\label{eq:Sy}
\mathcal{S}(\y) = \overline{S} + \frac{I}{F D_+ \pi A_1^2 R}\int_{\p\Omega_{A_1}}G_s(\x;\y)d\x + \frac{1}{R}\int_{\p\Omega_{A_2}}G_s(\x;\y)\frac{\p \mathcal{S}(\x)}{\p \n}  d\x\,,
\eeq
with domain average $\overline{\mathcal{S}} = \frac{1}{|\Omega|}\int_{\Omega} \mathcal{S}(\x) d\x$ (or far-field condition outside of boundary layers near the narrow targets). The classical Weber's solution \cite{crank1975} approximates the outward flux at the exit site,
\beq\label{eq:weber}
\n \cdot \nabla \mathcal{S}(\x) = \frac{K}{\sqrt{A_2^2 - \|\x-\x_2\|^2}}\,, \quad \text{for} \quad \|\x-\x_2\| < A_2 \,,
\eeq
where the constant $K$ controls the strength of the exit flux through the target $\p\Omega_{A_2}$. Its value is obtained from  eq.~\eqref{eq:laplace}, yielding \cite{holcman2018asymptotics}
\beq
K = - \frac{I}{FD_+ 2\pi A_2}\,.
\eeq
We then evaluate eq.~\eqref{eq:Sy} in $\y = \x_1$ and $\y = \x_2$ to obtain a system of linear equations for $\mathcal{S}(\x_1)$ and the average $\overline{S}$,
\begin{subequations}\label{eq:sysSy}
\beq
\mathcal{S}(\x_1) &=& \overline{S} + \frac{I}{\pi F D_+ R} \left(\frac{1}{A_1^2}\int_{\p\Omega_{A_1}}G_s(\x;\x_1)d\x - \frac{1}{2 A_2}\int_{\p\Omega_{A_2}} \frac{G_s(\x;\x_1)}{\sqrt{A_2^2 - \|\x-\x_2\|^2}} d\x \right) \,, \\
0 &=& \overline{S} + \frac{I}{\pi F D_+ R} \left(\frac{1}{A_1^2}\int_{\p\Omega_{A_1}}G_s(\x;\x_2)d\x - \frac{1}{2 A_2}\int_{\p\Omega_{A_2}} \frac{G_s(\x;\x_2)}{\sqrt{A_2^2 - \|\x-\x_2\|^2}} d\x \right) \,.
\eeq
\end{subequations}
By substracting the two equations in \eqref{eq:sysSy} and neglecting higher-order contributions in $A_1 \ll R$ and $A_2 \ll R$ coming from mixed integral terms (where the Green's function is nonsingular), we obtain
\beq\label{eq:Sx1}
\mathcal{S}(\x_1) &\approx& \frac{I}{\pi F D_+ R} \left(\frac{1}{A_1^2}\int_{\p\Omega_{A_1}}G_s(\x;\x_1)d\x + \frac{1}{2 A_2}\int_{\p\Omega_{A_2}} \frac{G_s(\x;\x_2)}{\sqrt{A_2^2 - \|\x-\x_2\|^2}} d\x \right)\,,
\eeq
and following \cite{paquin2021modelling}, we compute the singular boundary integrals in Eq.~\eqref{eq:Sx1} in the narrow channel limit,
\beq\label{eq:int1}
\frac{I}{\pi A_1^2 F D_+ R}\int_{\p\Omega_{A_1}}G_s(\x;\x_1)d\x \approx \frac{I}{\pi A_1 F D_+} \left(1 - {\frac{A_1H(\x_1)}{4}\log\left(\frac{A_1}{R}\right)} + O\left(\frac{A_1}{R}\right)\right)\,,
\eeq
and
{\begin{equation}\label{eq:int2}
\begin{split}
\frac{I}{2\pi A_2 FD_+ R}\int_{\partial\Omega_{A_2}}
 \frac{G_s(\x;\x_2)}{\sqrt{A_2^2-\|\x-\x_2\|^2}}\,dS_{\x}
 &\approx \frac{I}{\pi A_2 FD_+}\\
&\quad \times\left(\frac{\pi}{4}-\frac{H(\x_2)A_2}{4}\log\left(\frac{A_2}{R}\right)
 +O\left(\frac{A_2}{R}\right)\right).
\end{split}
\end{equation}
}
where $H(\x_j)$ denotes the mean surface curvature at the center of each channel. Upon combining the terms in eq.~\eqref{eq:int1} and eq.~\eqref{eq:int2} we get
\beq\label{eq:Sx1_channels}
\mathcal{S}(\x_1) = \frac{I}{F D_+}\,\FF(A_1,A_2)\,,
\eeq
with
\beq
\FF(A_1,A_2) = \frac{1}{\pi A_1} + \frac{1}{4A_2}
- \frac{H(\x_1)}{4\pi} \log\!\left(\frac{A_1}{R}\right)
- \frac{H(\x_2)}{4\pi}\log\!\left(\frac{A_2}{R}\right)
+ O\!\left(\frac{1}{R}\right)\,. \label{F_gen}
\eeq
For a spherical domain of radius $R$, the mean curvature is $H(\x)=1/R$ while the exact solution for the Neumann Green's function $G_s(\x;\y)$ is given by 
\begin{equation}\label{eq:gf_sphere}
\begin{split}
G_s(\x;\y) = \frac{R}{2\pi\|\x-\y\|} &- \frac{1}{4\pi}\log\left(\frac{\|\x-\y\|^2}{2R^2}+\frac{\|\x-\y\|}{R}\right) \\
& + \frac{1}{4\pi}\left(\log(2) - \frac{9}{5}\right), \quad \text{with} \quad \|\x\| = \|\y\| = R, \quad \x \neq \y\,,
\end{split}
\end{equation}
and we can compute an additional term in the expansion provided in eq.~\eqref{F_gen} (\cite{paquin2024voltage})
\begin{equation}\label{F_sph}
\begin{split}
\FF(A_1,A_2)
=&\; \frac{1}{\pi A_1} + \frac{1}{4A_2}
- \frac{1}{4\pi R}\log\!\left(\frac{A_1A_2}{R^2}\right) \\
&\; + \frac{1}{\pi R}\!\left(\frac{3}{8} - \frac{\log(2)}{4} - \frac{R}{L} + \frac{1}{2}\log\!\left( \frac{L^2}{2R^2} + \frac{L}{R}\right)\right) + O\!\left(\frac{A_1}{R^2}\right)
+ O\!\left(\frac{A_2}{R^2}\right)\,.
\end{split}
\end{equation}
This additional term reveals the influence of the Euclidean
distance $L=\|\x_1-\x_2\|$ between the influx and exit
channels on the spatial distribution of ionic concentrations. Because the anion flux vanishes, the anion concentration $c_-(\x)$ follows the Boltzmann distribution
\beq\label{eq:boltzmann}
c_-(\x)=c_0 e^{\gamma\Phi(\x)}\,.
\eeq
Using electroneutrality gives $c_-(\x)=c_0+\mathcal{S}(\x)/2$, so inverting eq.~\eqref{eq:boltzmann} yields the electrical potential
\beq\label{eq:log_pot}
\Phi(\x)
=
\frac{1}{\gamma}
\log\left(1+\frac{\mathcal{S}(\x)}{2c_0}\right)\,.
\eeq
Substituting eq.~\eqref{eq:Sx1_channels} into eq.~\eqref{eq:log_pot}, we obtain the voltage
at the center $\x_1\in\partial\Omega_{A_1}$ of the influx channel:
\beq\label{vdiff}
\Phi(\x_1)
=
\frac{1}{\gamma}
\log\left(
1+\frac{I}{2c_0 F D_+}\,
\mathcal{F}(A_1,A_2)
\right)\,.
\eeq
These asymptotic results provide explicit estimates of
the potential difference generated between two narrow
membrane channels in the limit
$|\partial\Omega_{A_j}|\ll|\partial\Omega|$,
for $j=1,2$, revealing how their geometrical configuration
modulates the local electrical potential.
Fixing the influx patch at the North Pole of a sphere
of radius $R=500$~nm (Fig.~\ref{fig:ball}(\textbf{a})),
numerical simulations of the electrodiffusion equations
\eqref{Poisson}--\eqref{pnp_BC} using COMSOL \cite{comsol}
confirm a non-Ohmic current--voltage relationship at
large currents ($I>100$~pA), as shown in
Fig.~\ref{fig:ball}(\textbf{c--e}).
The relative position of the two channels significantly
modulates the local electrical potential only when
their separation is small, consistent with the constant
mean curvature of the spherical geometry
(Fig.~\ref{fig:ball}(\textbf{d})).
\subsubsection*{{How does local membrane curvature shape the voltage landscape?}}
\begin{figure}[H]
\centering
\includegraphics[width=\linewidth]{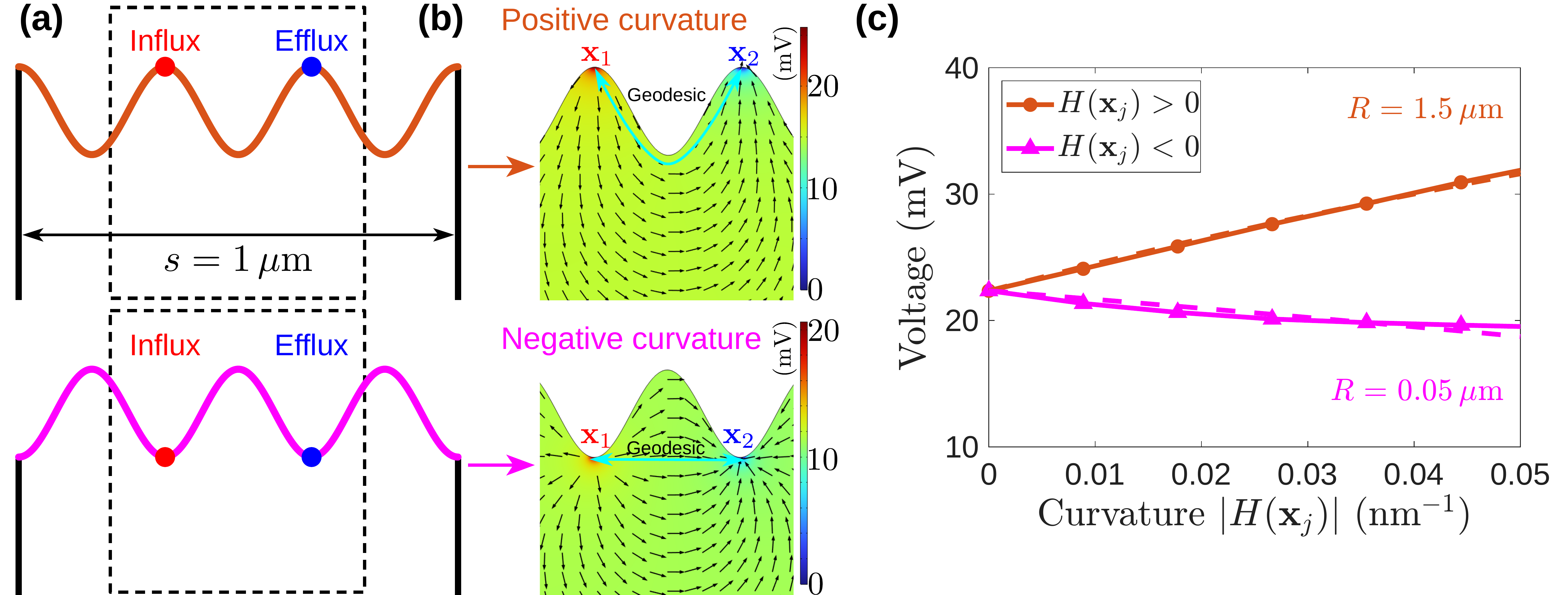}
\caption{\textbf{Membrane curvature modulates voltage.} (\textbf{a}) Lateral view of the hexahedral domain $\Omega$ with edges of length $s$, zoomed on the oscillating upper boundary, for channels located at points of positive (top, orange) and negative (bottom, magenta) mean curvature. Dashed boxes indicate the regions shown in (\textbf{b}). (\textbf{b}) Voltage nano-regions near the influx ($\x_1$) and efflux ($\x_2$) channels for $|H(\x_j)| = 0.018\,{\rm nm}^{-1}$, corresponding to the third data points in (\textbf{c}), counting from $H=0$. Black arrows show the scaled electric field, and cyan arrows the geodesic between the channels. (\textbf{c}) Voltage at $\x_1$ relative to $\x_2$ vs magnitude of the mean curvature, obtained from numerical simulations (solid curves with markers) and from eq.~\eqref{eq:Phi_curv} (dashed curves). The constant $\beta$ is calibrated at $H=0$, and a single effective length scale $R$ is fitted to all the data points of each curve. Parameters are $s=1\,\mu$m, $I = 100$ pA, and $A_1 = A_2 = 10$ nm, with others taken from Table~\ref{table:param}.}
\label{fig:curv}
\end{figure}

Membrane geometry can also affect the voltage landscape that governs channel–channel coupling \cite{cartailler2017electrostatics,paquin2024modeling,Rubinstein}.  Changes in membrane curvature can amplify or attenuate the local voltage generated by one channel, thereby affecting the activation of a neighboring voltage-gated channel such as a Ca$_v$ or K$_v$ channel (Fig.~\ref{fig:curv}). We illustrate this effect with a hexahedral domain $\Omega$ of edge length $s$ whose upper boundary is modulated by a cosine profile:
\beq
{\bf S}(x,y) = \left(x,y,s+k\cos\!\left(\frac{2\pi x}{p}\right)\right),
\qquad 0 \leq x,y \leq s,
\label{osc_surf}
\eeq
where $p=s/3$ is the spatial period and $k$ the signed deformation amplitude, with $k>0$ ($k<0$) giving positive (negative) mean curvature at the channels. This geometry allows us to tune curvature in a controlled manner while keeping all other parameters unchanged. We position the influx and exit channels one period apart, at locations where the curvature induced by the cosine deformation is maximal in magnitude:
\beq\label{eq:H_curv}
H(\x_1) = H(\x_2) = \frac{2\pi^2 k}{p^2}, \qquad
\x_1={\bf S}(s/3,s/2), \quad \x_2={\bf S}(2s/3,s/2).
\eeq
By varying the parameter $k$, we probe how the membrane curvature affects the voltage drop produced by ionic influx—precisely the type of local voltage that controls the opening probability of nearby voltage-gated channels.\\
The geometric modulation of the local voltage can be explored by numerical simulations: regions of positive mean curvature enhance the voltage produced by the influx channel (Fig.~\ref{fig:curv}(\textbf{b})-(\textbf{c}), orange), strengthening the electrical influence it exerts on neighboring channels. Conversely, negative curvature reduces the voltage (Fig.~\ref{fig:curv}(\textbf{b})-(\textbf{c}), magenta), consistent with the membrane shape facilitating ionic dispersion and thereby weakening channel--channel coupling. These effects align with expression \eqref{vdiff} for the voltage at the influx channel relative to the efflux channel. Inserting the expansion $F(A_1,A_2)$ of eq.~\eqref{F_gen} and the mean curvature of eq.~\eqref{eq:H_curv}, we obtain
\beq\label{eq:Phi_curv}
\Phi(\x_1) =
\frac{1}{\gamma}
\log\left(
1+\frac{I}{2c_0 F D_+}\,
\left(
\frac{1}{\pi A_1} + \frac{1}{4A_2} - \frac{\pi k}{2p^2} \log\!\left(\frac{A_1A_2}{R^2}\right) + \beta
\right)
\right)\,.
\eeq
Here the constant $\beta$ and the effective length scale $R$ approximate the corrections neglected in the two-term expansion. These include the regular part of the Neumann Green's function, which is not known explicitly for this geometry. Calibrating eq.~\eqref{eq:Phi_curv} on the simulation with a flat membrane ($H=0$), we obtain $\beta \approx -3.3\times 10^{-3}\,{\rm nm}^{-1}$, about $10\%$ of the leading term $1/(\pi A_1)$ in magnitude. The remaining correction, assumed proportional to $H$, is accounted for by $R$. Fitting $R$ to the simulated voltage over $0<|H(\x_j)|\leq 0.05\,{\rm nm}^{-1}$ yields the effective, geometry-dependent values $R=1.5\,\,\mu{\rm m}$ for positive and $R=0.05\,\,\mu{\rm m}$ for negative curvature (Fig.~\ref{fig:curv}(\textbf{c}), dashed curves).
\begin{center}
\begin{table}[H]
\centering
\caption{\label{table:param} \textbf{Model parameters and physical constants.}}
\begin{tabular}{|l|c|l|}
\hline
\textbf{Parameter} & \textbf{Symbol} & \textbf{Value} \\
\hline
Domain length-scale & $R$ & $500$ nm \\
Number of channels & $N$ & $\geq 2$ \\
Channel radii & $A_1,\ldots,A_{N-1}$ & $10$ nm \\
Distance & $L = \|\x_1-\x_2\|$ & $[0.025,\,1]$ $\mu$m \\
Neck radius & $A_N$ & $100$ nm \\
Neck length & $L_N$ & $1\,\mu$m \\
Diffusion coefficients & $D_+, D_-$ & $200\,\mu$m$^2$s$^{-1}$ \\
Concentration & $c_0$ & $100$ mM \\
Current amplitude & $I$ & $[10,\,500]$ pA \\
Electron charge & $e$ & $1.60 \times 10^{-19}$ C \\
Avogadro constant & $N_A$ & $6.02 \times 10^{23}$ mol$^{-1}$ \\
Boltzmann constant & $k_B$ & $1.38 \times 10^{-23}$ J K$^{-1}$ \\
Temperature & $T$ & $298$ K \\
Relative permittivity & $\eps_r$ & $78.4$ \\
Vacuum permittivity & $\eps_0$ & $8.85\times 10^{-12}$ C V$^{-1}$m$^{-1}$ \\
Faraday constant & $F$ & $96\,485.33$ C mol$^{-1}$ \\
\hline
\end{tabular}
\end{table}
\end{center}
\subsection{Voltage dynamics in dendritic spines}\label{s:spinehole}
\begin{figure}[H]
\centering
\includegraphics[width=\linewidth]{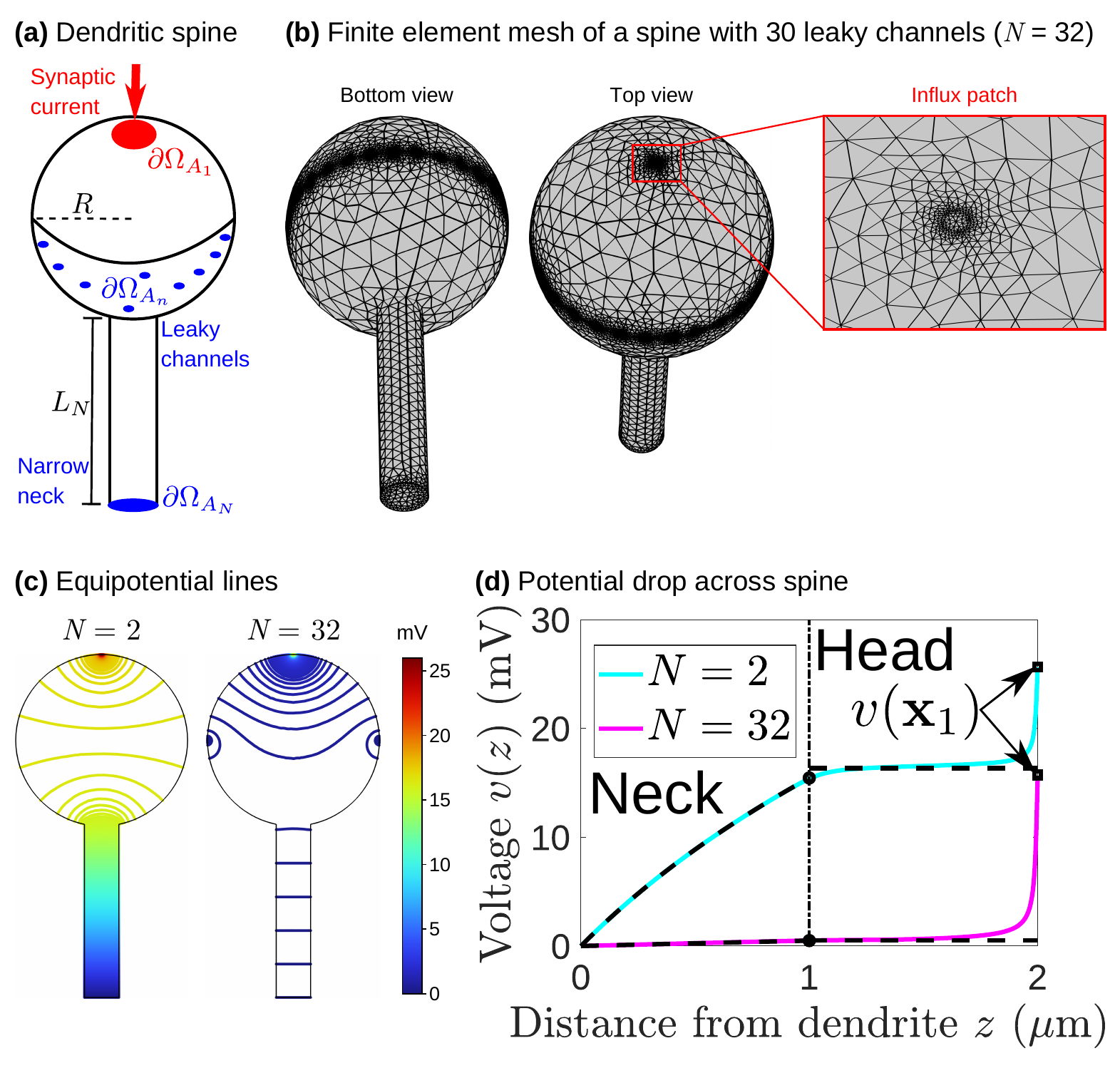}
\caption{\textbf{Effect of leaky channels on potential drop in a dendritic spine.} (\textbf{a}) Schematic of spine modeled as a ball connected to a narrow cylindrical neck, with additional $(N-2)$ exit channels facilitating ionic flow. (\textbf{b}) Finite element mesh of spine with 30 leaky channels located along the Equator. (\textbf{c}) Equipotential lines are spaced every 0.1 mV; where they are too dense to distinguish, they appear as a continuous color. (\textbf{d}) Voltage vs distance from dendrite. Color curves correspond to simulation results while the black dashed neck solutions are evaluated using eq.~\eqref{vdiff_head}-\eqref{vdiff_neck}. Parameters: $R = 0.5\,\mu\text{m}$, $L_N = 1\,\mu\text{m}$, $A_n=0.01\,\mu\text{m}$ $(n\neq N)$, and $A_N = 0.1\,\mu\text{m}$, with others from Table~\ref{table:param}.}
\label{fig:spine} 
\end{figure}

We shall present now computations leading to the voltage distribution in dendritic spines and to the current-voltage relation.  For this modeling, the spine geometry is made of a composite domain that consists of a large spherical ball, of typical radius $R = 500$ nm, connected to a narrow cylindrical neck of radius $A_N = 100$ nm and length $L_N=1\,\mu$m (Fig.~\ref{fig:spine}(\textbf{a})). The synaptic current is injected from the top of the spine through the area $\p\Omega_{A_1}$, which is centered at the North Pole with superimposed influx boundary condition \eqref{influx}, while ionic efflux can occur through a collection of narrow circular patches $\p\Omega_{A_n}$, with $n=2,\ldots,N$, of radius $A_n$ and centered in $\x_n$ on the boundary, with the last exit site $\p\Omega_{A_N}$ corresponding to the narrow neck bottom section. On each of these exit channels, we impose Dirichlet
boundary conditions fixing the ionic concentrations
at $c_0$ and the electrical potential at zero,
as in eq.~\eqref{cte}:
\beq
c_+(\x)=c_0,\quad
c_-(\x)=c_0,\quad
\Phi(\x)=0,\qquad
\x\in\partial\Omega_{A_n},\quad n=2,\ldots,N\,.
\eeq
To calculate the voltage we enforce electroneutrality and decompose the solution between the spherical head $\Omega_{\rm head}$ and cylindrical neck $\Omega_{\rm neck}$ compartments. At steady-state, the sum $\mathcal{S}(\x) = c_+(\x) + c_-(\x) - 2c_0$ solves the mixed boundary value problem:
\begin{subequations}\label{eq:laplaceSpine}
\beq
\Delta \mathcal{S}(\x) &=& 0, \quad \x \in \Omega\,, \\
\n\cdot \nabla \mathcal{S}(\x) &=& \frac{I}{F D_+ \pi A_1^2}, \quad \x \in \p\Omega_{A_1}\,, \\
\mathcal{S}(\x) &=& 0, \quad \x \in \p\Omega_{A_n}, \quad n = 2, \ldots, N\,, \\
\n \cdot \nabla \mathcal{S}(\x) &=& 0, \quad \x \in \p\Omega_r\,.
\eeq 
\end{subequations}
{Away from the junction boundary layers, the solution in the neck can be approximated by its cross-sectional average:} denoting $z$ as the distance from the dendrite, we compute
\beq
\mathcal{S}_{\rm neck}(z) = \mathcal{S}_{\rm neck}(L_N) \frac{z}{L_N}, \quad 0 \leq z \leq L_N\,,
\eeq
while for $\y \in \p\Omega_{\rm head}$ we proceed as for eq.~\eqref{eq:Sy}, which now becomes
\beq\label{eq:Sy_spine}
\begin{split}
\mathcal{S}_{\rm head}(\y) \,\, \approx& \,\, \overline{\mathcal{S}_{\rm head}} + \frac{I}{F D_+ \pi A_1^2 R}\int_{\p\Omega_{A_1}}G_s(\x;\y)d\x + \sum_{n=2}^{N-1} \frac{K_n}{R}\int_{\p\Omega_{A_n}}\frac{G_s(\x;\y)}{\sqrt{A_n^2 - \|\x-\x_n\|^2}}  d\x \\
&+ \frac{K_N}{R}\int_{\p\Omega_{\rm head} \cap \p\Omega_{\rm neck}}\frac{G_s(\x;\y)}{\sqrt{A_N^2 - \|\x-\x_N\|^2}}  d\x\,,
\end{split}
\eeq
with $\x_n$ indicating the center and $K_n$ controlling the flux of each target $\p\Omega_{A_n}$ ($\x_N$ is the center of the head-neck junction $\p\Omega_{\rm head} \cap \p\Omega_{\rm neck}$). By matching the fluxes at the head-neck junction we get a first constraint:
\beq\label{eq:KN}
K_N = - \frac{A_N}{2L_N} S_{\rm neck}(L_N)\,,
\eeq
while another constraint is obtained from the compatibility condition of eq.~\eqref{eq:laplaceSpine},
\beq\label{eq:comp}
\frac{I}{F D_+} + 2\pi {\sum_{n=2}^N A_n K_n} = 0\,.
\eeq
Upon evaluating eq.~\eqref{eq:Sy_spine} in each $\x_n$ on the boundary $\p\Omega_{\rm head}$ and keeping leading-order contributions, we get the following system:
\begin{subequations}\label{eq:Sxn}
\beq
\mathcal{S}_{\rm head}(\x_1) &=& \overline{\mathcal{S}_{\rm head}} + \frac{I}{\pi A_1 F D_+} + O\left(\log\left(\frac{A_1}{R}\right)\right)\,, \\
0 &=& \overline{\mathcal{S}_{\rm head}} + \frac{\pi}{2} K_n + O\left(\log\left(\frac{A_n}{R}\right)\right), \quad \text{for} \quad n = 2, \ldots, N-1\,, \\
S_{\rm neck}(L_N) &=& \overline{\mathcal{S}_{\rm head}} + \frac{\pi}{2} K_N + O\left(\log\left(\frac{A_N}{R}\right)\right)\,,
\eeq
\end{subequations}
where $\overline{\mathcal{S}_{\rm head}}$ corresponds to the outer solution outside of boundary layers near the targets. Further rearranging equations \eqref{eq:KN}--\eqref{eq:Sxn} give a closed system of three equations for the unknowns $\mathcal{S}(\x_1)$, $\overline{\mathcal{S}_{\rm head}}$ and $S_{\rm neck}(L_N)$
\begin{subequations}
\beq
\mathcal{S}_{\rm head}(\x_1) - \overline{\mathcal{S}_{\rm head}} &=& \frac{I}{\pi A_1 FD_+}\,, \\
\overline{\mathcal{S}_{\rm head}} \sum_{n=2}^{N-1}A_n + {\frac{\pi A_N^2}{4L_N} \mathcal{S}_{\rm neck}(L_N)} &=& \frac{I}{4FD_+}\,, \\
\left( 1 + \frac{\pi A_N}{4L_N} \right) \mathcal{S}_{\rm neck}(L_N) - \overline{\mathcal{S}_{\rm head}}&=& 0\,,
\eeq
\end{subequations}
whose solution is given by
\beq
\mathcal{S}_{\rm head}(\x_1) &=& \frac{I}{F {D_+}} \left( \frac{1}{\pi A_1} + \left(\frac{L_N}{\pi A_N^2} + \frac{1}{4A_N} \right) P_N \right)\,, \label{eq:Sx1_spine} \\
\overline{S_{\rm head}} &=& \frac{I}{F {D_+}} \left(\frac{L_N}{\pi A_N^2} + \frac{1}{4A_N} \right) P_N\,, \label{eq:Shead} \\
\mathcal{S}_{\rm neck}({L_N}) &=& \frac{I}{F {D_+}}\left( \frac{L_N}{\pi A_N^2} \right) P_N\,, \label{eq:Sneck}
\eeq
where $P_N$ is the neck splitting probability,
\beq\label{P_N}
P_N = \frac{A_N}{A_N+\left(1+\frac{4}{\pi}\frac{L_N}{A_N}\right)\sum_{n=2}^{N-1} A_n}\,.
\eeq
Note that for $L_N=0$ we recover the usual splitting probability for a single circular target \cite{Holcman2015},
\beq\label{eq:PN_no_neck}
P_N\Big|_{L_N=0} = \frac{A_N}{\sum_{n=2}^N A_n}\,,
\eeq
{while in the presence of additional exit patches, increasing their total radii or the neck length can make $P_N$ small. For $N=2$, ions can escape only via the neck and $P_N=1$ independently of its length.} 
{Substituting Eq.~\eqref{eq:Sx1_spine} into the logarithmic relation} eq.~\eqref{eq:log_pot}, we obtain the electrical potential at the center $\x_1$ of the synaptic patch $\partial\Omega_{A_1}$, which corresponds to the total potential drop across the spine:
\beq
\Phi(\x_1)
=
\frac{1}{\gamma}
\log\left(
1+\frac{I}{2c_0 F D_+}
\left(
\frac{1}{\pi A_1}
+
\left(
\frac{L_N}{\pi A_N^2}+\frac{1}{4A_N}
\right)P_N
\right)
\right)\,,
\label{vdiff_ds}
\eeq
The spine head is approximately equipotential
(Fig.~\ref{fig:spine}(\textbf{c})-(\textbf{d})), with a far-field
electrical potential, away from the boundary layers
near the channels, given by
\beq
\overline{\Phi}_{\mathrm{head}}
=
\frac{1}{\gamma}
\log\left(
1+\frac{I}{2c_0 F D_+}
\left(
\frac{L_N}{\pi A_N^2}+\frac{1}{4A_N}
\right)P_N
\right)\,.
\label{vdiff_head}
\eeq
The narrow cylindrical neck acts as an electrical
resistance. Let $z$ denote the longitudinal coordinate
along the neck, measured from the parent dendrite
($z=0$) toward the spine head ($z=L_N$).
The electrical potential along the neck is given by
\beq
\Phi_{\mathrm{neck}}(z)
=
\frac{1}{\gamma}
\log\left(
1+\frac{I}{2c_0 F D_+}
\frac{z}{\pi A_N^2}P_N
\right),
\qquad 0\leq z\leq L_N\,.
\label{vdiff_neck}
\eeq
Thus, the electrical potential decreases toward the
parent dendrite. In the limit of small injected currents,
the logarithmic expression reduces to a linear
potential profile, recovering the classical Ohmic
description of the spine neck.

We now examine how the total potential drop across
the spine depends on the splitting probability $P_N$,
which characterizes the fraction of the injected ionic
flux escaping through the neck.

First, in the absence of a neck ($L_N=0$), using
the splitting probability given by
eq.~\eqref{eq:PN_no_neck}, we recover the case of
a cation current escaping through a cluster of
$N-1$ channels:
\beq
\Phi(\x_1)
=
\frac{1}{\gamma}
\log\left(
1+\frac{I}{2c_0 F D_+}
\left(
\frac{1}{\pi A_1}
+\frac{1}{4\sum_{n=2}^{N}A_n}
\right)
\right),
\quad \text{for}\quad
P_N\Big|_{L_N=0}
=
\frac{A_N}{\sum_{n=2}^{N}A_n}\,.
\eeq

As the number of leaky channels increases
(Fig.~\ref{fig:spine}(\textbf{d})), the fraction
of the injected ionic flux escaping through the
neck decreases. In the limiting regime where the
neck contribution becomes negligible, we obtain
\beq
\Phi(\x_1)
=
\frac{1}{\gamma}
\log\left(
1+\frac{I}{2c_0 F D_+}
\frac{1}{\pi A_1}
\right),
\quad \text{for}\quad P_N=0\,.
\eeq
In this regime, the local electrical potential
is dominated by the radius of the influx channel
and becomes independent of the neck geometry.

Finally, in the absence of leaky channels, all
the injected ionic flux escapes through the neck
($P_N=1$), and we recover the expression for
the total potential drop across a dendritic spine:
\beq
\Phi(\x_1)
=
\frac{1}{\gamma}
\log\left(
1+\frac{I}{2c_0 F D_+}
\left(
\frac{1}{\pi A_1}
+\frac{L_N}{\pi A_N^2}
+\frac{1}{4A_N}
\right)
\right),
\quad \text{for}\quad P_N=1\,.
\eeq
\subsubsection{Numerical simulations of electrodiffusion
in dendritic spines}
\begin{figure}[htbp!]
	\center
	\includegraphics[scale=0.62]{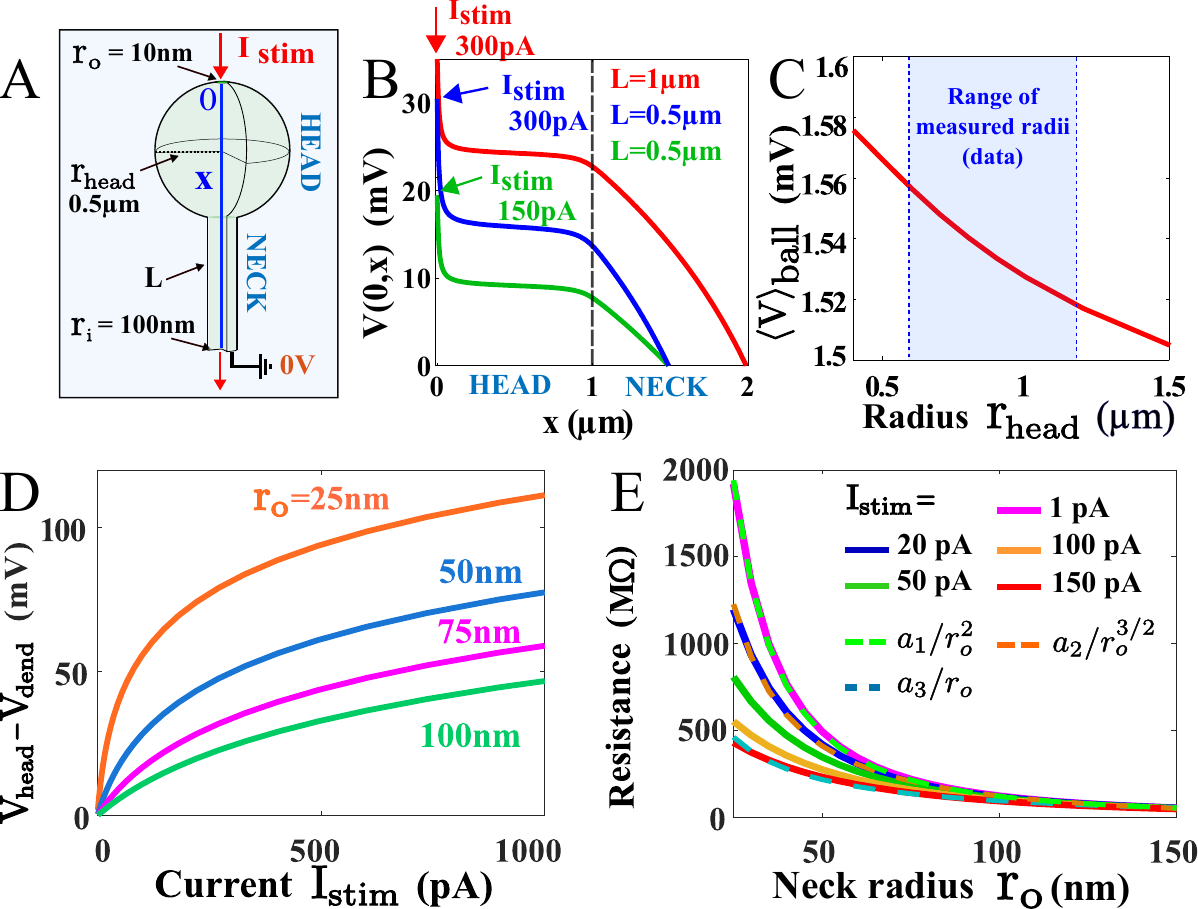}
	\caption{\small {\bf Simulation of PNP equations for electro-diffusion in a dendritic spine.}
	{\bf A.} Representation of a 3D-spine geometry composed by a spherical head of radius $r_{head}=0.5\mu m$ and a neck of length $L=1\mu m$. The head has two narrow openings, one of radius $10nm$ where the steady current $I_{stim}$ is injected (north) and a second one (south) of $100nm$ at the junction with the neck. {\bf B.} Potential drop along the x-axis computed from the top of the head to the bottom of the spine. I compare the voltage drop between a spine where $L=1\mu m$ and $I_{stim}=300pA$ (red) with $L=0.5\mu m$ and $I_{stim}=150pA$ (blue).
	{\bf C.} Averaged voltage computed in a spine head using PNP for various head radius, the voltage is almost constant ( ${\langle \Phi\rangle_{\mathrm{head}}}\in [1.52\,,\, 1.56]$mV ). The blue areas correspond to the radii of different spines.
	{\bf D.} Predicted I-V relation in a dendritic spine for different spine neck radius.
	{\bf E.} The spine neck resistance is defined by the ratio $R_{neck}={\langle \Phi\rangle_{\mathrm{head}}}/I_{stim}$. The neck length is $L=1\mu m$ and the radius $r_{head}=0.5\mu m$. The different injected current are $I_{stim}=20; 50; 100; 150pA$. The averaged voltage in the head ${\langle \Phi \rangle_{\mathrm{head}}}$ is computed from PNP equations \eqref{3D_EQ_PNP}. The computed resistance $R_{neck}$ is fitted to power laws $a_1/r_o^{2}$ (dashed green) and $a_2/r_o^{3/2}$ (dashed orange) and $a_3/r_o$ (dashed blue) where $a1=1.23\cdot10^6$, $a2=1.57\cdot10^5$ and $a_3=1.22\cdot10^4$.
	\label{Whole_spine_Intro} }
\end{figure}

Early numerical simulations of the steady-state electrical
potential in dendritic spines relied on the PNP equations
for the concentrations of positive and negative ions,
$c_+(\x)$ and $c_-(\x)$, coupled to the electrical
potential $\Phi(\x)$.
The spine geometry consists of a three-dimensional
spherical head connected to a cylindrical neck
(Fig.~\ref{Whole_spine_Intro}A):
{\small
\beq\label{3D_EQ_PNP}
\Delta\Phi(\x)
&=&
-\frac{F}{\varepsilon}
\left(c_+(\x)-c_-(\x)\right),
\\
0
&=&
D_i\nabla\cdot\left(
\nabla c_i(\x)
+z_i\gamma c_i(\x)\nabla\Phi(\x)
\right),
\quad i\in\{+,-\}.
\nonumber
\eeq
}
Here, $\varepsilon=\varepsilon_r\varepsilon_0$ is
the electrical permittivity, $F$ is the Faraday
constant, $\gamma=e/(k_BT)$ is the inverse thermal
voltage, and $z_+=1$ and $z_-=-1$ are the ionic
valences.
The boundary of the domain is decomposed into three
subdomains: the influx patch $\partial\Omega_i$,
through which the stimulating current is injected;
the exit patch $\partial\Omega_o$, through which
ions can escape into the parent dendrite; and the
impermeable membrane $\partial\Omega_r$.
The corresponding boundary conditions are
{\small
\beq
\frac{\p\Phi}{\p n}(\x)
&=&
0,
\quad \x\in\partial\Omega_r\cup\partial\Omega_i,
\\
\frac{\p c_+}{\p n}(\x)
=
\frac{\p c_-}{\p n}(\x)
&=&
0,
\quad \x\in\partial\Omega_r,
\nonumber\\
\frac{\p c_+}{\p n}(\x)
+\gamma c_+(\x)\frac{\p\Phi}{\p n}(\x)
&=&
\frac{I_{\mathrm{stim}}}{\pi r_i^2 F D_+},
\quad \x\in\partial\Omega_i,
\nonumber\\
\frac{\p c_-}{\p n}(\x)
-\gamma c_-(\x)\frac{\p\Phi}{\p n}(\x)
&=&
0,
\quad \x\in\partial\Omega_i,
\nonumber\\
\Phi(\x)
&=&
0,
\quad \x\in\partial\Omega_o,
\nonumber\\
c_i(\x)
&=&
c_i^0,
\quad \x\in\partial\Omega_o,
\quad i\in\{+,-\}.
\nonumber
\eeq
}
Here, $I_{\mathrm{stim}}$ is the injected electrical
current, $r_i$ is the radius of the circular influx
patch, $\mathbf{n}$ is the outward unit normal,
and $c_i^0$ denotes the reservoir concentration
of ionic species $i$.
In this model, only positive ions can enter the
spine through the influx patch.
Numerical simulations of electrodiffusion in this
spine-like geometry (Fig.~\ref{Whole_spine_Intro}A)
reveal that most of the potential drop occurs along
the spine neck (Fig.~\ref{Whole_spine_Intro}B).
The electrical resistance of the spine head is
therefore negligible compared with that of the neck,
such that
\[
R_{\mathrm{spine}}\approx R_{\mathrm{neck}}.
\]
Interestingly, variations in the spine head radius
have little effect on the spatially averaged electrical
potential within the head,
$\langle\Phi\rangle_{\mathrm{head}}
\in[1.52,1.56]~\mathrm{mV}$
(Fig.~\ref{Whole_spine_Intro}C).
Furthermore, the current--voltage ($I$--$\Phi$)
relations obtained for different neck radii exhibit
a tendency toward saturation at large injected
currents (Fig.~\ref{Whole_spine_Intro}D).
The PNP simulations also reveal a nonlinear dependence
of the effective neck resistance on the neck radius
$r_0$ for steady-state injected currents
$I_{\mathrm{stim}}=20,50,100$, and $150~\mathrm{pA}$
(Fig.~\ref{Whole_spine_Intro}E).
In particular, the numerical results can be fitted
by the power laws
\[
R_{\mathrm{neck}}\propto
\begin{cases}
r_0^{-3/2},
& I_{\mathrm{stim}}=20~\mathrm{pA},\\[1mm]
r_0^{-1},
& I_{\mathrm{stim}}=150~\mathrm{pA},
\end{cases}
\]
corresponding to the dotted blue and red curves,
respectively. These results reveal a clear deviation from the classical Ohmic description of a cylindrical neck with constant electrical conductivity, for which
the resistance scales as $r_0^{-2}$. They also highlight the limitations of a purely diffusive description \cite{Svoboda}. Together, these numerical results identify the neck radius as one of the most critical geometrical parameters governing the conversion of synaptic currents into local electrical potentials in
dendritic spines. To conclude, both voltage analysis and simulation reveal the very small drop of voltage inside the head, compared to the neck.

{For the time-dependent simulations, we use Eqs.~\eqref{Poisson}--\eqref{Nernst-Planck} with the same geometry and the boundary conditions described above, replacing $I_{\mathrm{stim}}$ by the prescribed time-dependent current. The parameter values are given in Table~\ref{table2}. The binary electrolyte can be generalized to the monovalent cations Na$^+$ and K$^+$ and a monovalent anion A$^-$.
}
\begin{figure}[htbp!]
	\center
	\includegraphics[scale=0.2]{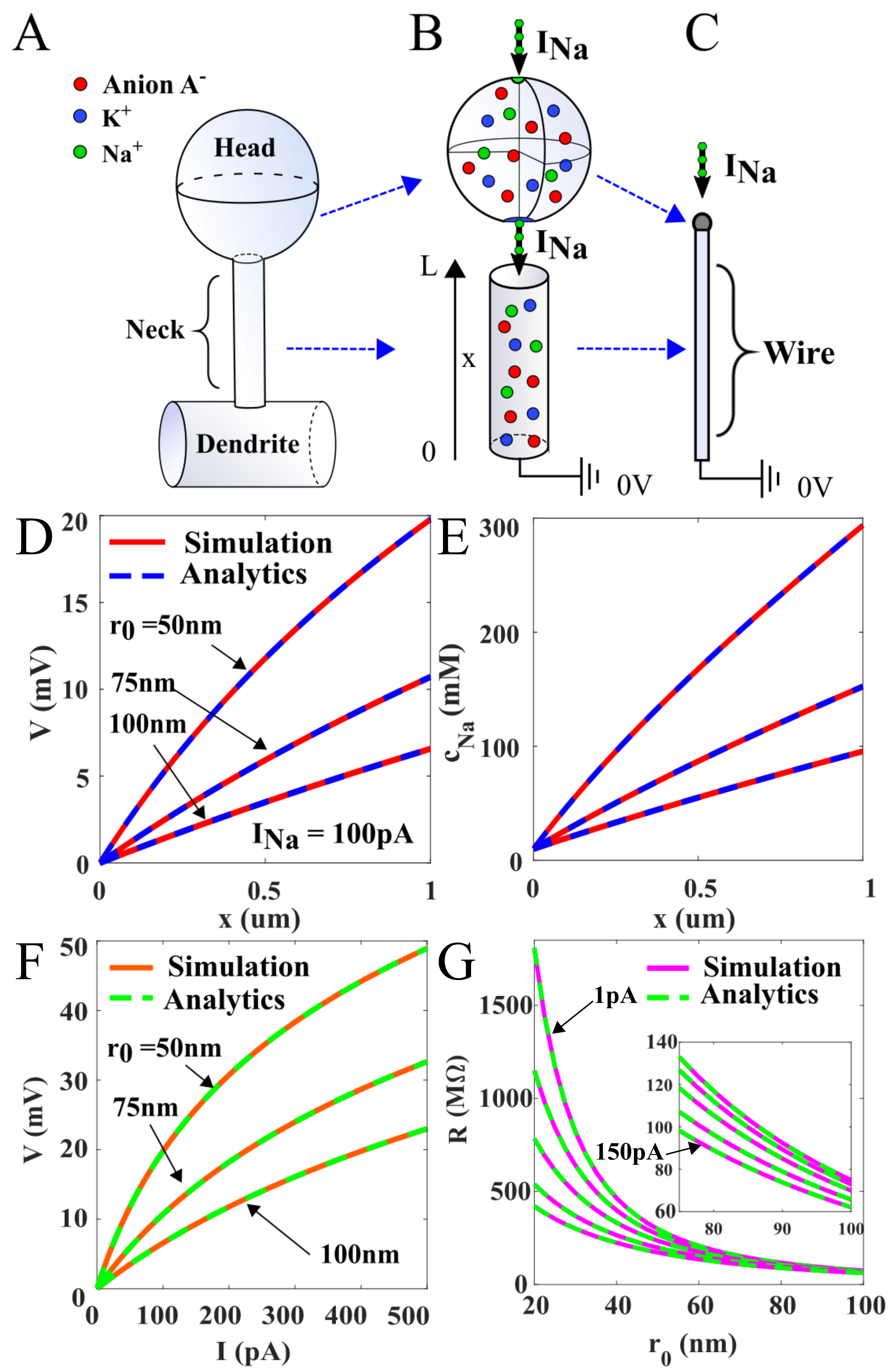}
	\caption{{\small {\bf Steady-state voltage and charge distribution in a three ionic species cylindrical electrolyte}
			{\bf A.} Spine geometry containing an electrolyte composed of Na$^+$, K$^+$ and a monovalent anions A$^-$ in a cylinder of length $L$ and radius $r_0$. The injected current $I$ at the top of the cylinder is composed exclusively of Na$^+$ ions. {\bf C-D.} Voltage and concentration distributions, computed numerically (red) and analytically from eq. \eqref{Voltage_Sym2} (dashed blue) along the $x-$axis for $I_{Na}=\{100 \}pA$ and $r_0=50/75/100nm$ ({\bf B}).
			{\bf E-F.} I-V relation and resistance properties computed numerically (red) \eqref{3D_EQ_PNP} and analytically (green) from \eqref{Resistance2}.
			{
				{\bf G.} Electrical resistance of the cylindrical domain for  $I\!=\!\{1,20,50,100,150\}pA$ obtained numerically (magenta) from \eqref{3D_EQ_PNP} and analytically from eq. \eqref{Resistance2} (dashed green).
			}
			\label{fig1}}}
\end{figure}
\subsubsection{{Current--voltage relation in a one-dimensional spine-neck model with two ionic species}}

To derive the current--voltage ($I$--$\Phi$) relation
for a steady-state injected current $I$ carried by
positive ions, we present an alternative to the approach
developed in subsection~\ref{s:spinehole}.
Here, the spine head is reduced to a single point
{\cite{cartailler2018}}
(Fig.~\ref{fig1}A--B), since the electrical potential
is approximately uniform within the head, except in
a boundary layer near the current injection site.
The narrow cylindrical neck is approximated by a
one-dimensional segment of length $L$, radius $r_0$,
and constant cross-sectional area $S=\pi r_0^2$. {To derive the current--voltage relation, we reduce the steady-state PNP equations~\eqref{3D_EQ_PNP} to a one-dimensional system with two monovalent species.}
The steady-state Nernst--Planck equations are
{\small
\beq\label{PNP_1D_STD}
\frac{d^2 c_+(x)}{dx^2}
&=&
-\frac{d}{dx}\left(
c_+(x)\frac{d\phi(x)}{dx}
\right),
\\
\frac{d^2 c_-(x)}{dx^2}
&=&
\frac{d}{dx}\left(
c_-(x)\frac{d\phi(x)}{dx}
\right).
\nonumber
\eeq
}
Here, $\phi(x)=\gamma\Phi(x)$ is the dimensionless
electrical potential, with $\gamma=e/(k_BT)$ denoting
the inverse thermal voltage.
The longitudinal coordinate $x$ is measured from the
parent dendrite ($x=0$) toward the spine head ($x=L$).
The boundary conditions are
{\small
\beq\label{BVP}
\left.
\left(
\frac{dc_+(x)}{dx}
+c_+(x)\frac{d\phi(x)}{dx}
\right)
\right|_{x=L}
&=&
\frac{I}{S D_+ F},
\\
\left.
\left(
\frac{dc_-(x)}{dx}
-c_-(x)\frac{d\phi(x)}{dx}
\right)
\right|_{x=L}
&=&
0,
\nonumber\\
c_+(0)=c_-(0)
&=&
c_0,
\nonumber\\
\phi(0)
&=&
0.
\nonumber
\eeq
}
The first boundary condition describes the inward
current injected into the spine head, whereas the
second imposes a vanishing anion flux.
The parent dendrite is treated as an ionic reservoir
with fixed concentrations $c_0$ and zero reference
electrical potential.

Direct integration of Eqs.~\eqref{PNP_1D_STD},
using the boundary conditions~\eqref{BVP}, yields
the Boltzmann distribution for negative ions along
the neck:
\[
c_-(x)=c_0 e^{\phi(x)}
=c_0 e^{\gamma\Phi(x)}.
\]
At this stage, we adopt the local electroneutrality
approximation throughout the one-dimensional neck:
{\small
\beq\label{Electro_neutral}
c_+(x)&=&c_-(x).
\eeq
}
Combining Eq.~\eqref{Electro_neutral} with
Eqs.~\eqref{PNP_1D_STD} and the boundary
conditions~\eqref{BVP}, we obtain the linear
concentration profile
\[
c_+(x)=c_-(x)
=c_0+\frac{Ix}{2 S D_+ F}.
\]
The corresponding dimensional electrical potential
is obtained from the Boltzmann relation:
{\small
\beq\label{Voltage_Sym}
\Phi(x)
&=&
\frac{1}{\gamma}
\ln\left(
1+\frac{Ix}{2c_0 S D_+ F}
\right).
\eeq
}
The effective electrical resistance of the spine
neck is therefore
{\small
\beq\label{Resistance1}
R_{\mathrm{neck}}(I)
&=&
\frac{|\Phi(L)-\Phi(0)|}{I}
\nonumber\\
&=&
\frac{1}{\gamma I}
\ln\left(
1+\frac{IL}{2c_0 S D_+ F}
\right),
\qquad I>0.
\eeq
}
In contrast to the classical Ohmic description,
the effective neck resistance depends explicitly
on the injected current.

In the limit of small injected currents,
\[
\frac{IL}{2c_0 S D_+ F}\ll1,
\]
the leading-order expansion of
Eq.~\eqref{Resistance1} recovers Ohm's law:
{\small
\beq\label{Ohm_law}
R_{\mathrm{neck}}(I)
&=&
\frac{L}{2\gamma F S c_0 D_+}
\left[
1+
O\left(
\frac{IL}{2c_0 S D_+ F}
\right)
\right].
\eeq
}
Using $S=\pi r_0^2$ and $\gamma=e/(k_BT)$,
the limiting Ohmic resistance is
\[
R_{\mathrm{neck}}(0)
=
\frac{k_BT}{eF}
\frac{L}{2\pi r_0^2 c_0 D_+}.
\]
To conclude, the validity of Ohm's law in this
electrodiffusion model is controlled by the
dimensionless parameter
\[
\eta=\frac{IL}{2c_0 S D_+ F},
\]
which compares the current-induced concentration
increase at the spine head with the reservoir
concentration $c_0$.
The Ohmic approximation is valid when $\eta\ll1$,
corresponding to small injected currents, short
necks, or large neck cross-sectional areas.
However, in narrow cellular compartments,
$\eta$ can become of order unity.
In this regime, the linear approximation
\eqref{Ohm_law} is no longer appropriate and
must be replaced by the nonlinear
current--voltage relation~\eqref{Resistance1}.
\subsubsection{\texorpdfstring{{Voltage distribution with Na$^+$, K$^+$ and A$^-$}}{Voltage distribution with Na+, K+ and A-}}
We present here the effect of accounting for two positively  charged ionic species instead of one. We start with a  one-dimensional model based on equations \eqref{PNP_1D_STD}  for the three species K$^+$, Na$^+$ and anions A$^-$,  when a steady current carried exclusively by sodium ions  is injected at one end of a cylindrical segment of length  $L$ and radius $r_0$, leading to
{\small
\beq\label{NP_c1}
c_{Na}''(x) &=& -\left[c_{Na}(x)u'(x)\right]_x\\
c_K''(x) &=& -\left[c_K(x)u'(x)\right]_x \nonumber\\
c_A''(x) &=& \left[c_A(x)u'(x)\right]_x, \nonumber
\eeq
}
where $u=e\Phi/(k_BT)$ is the normalized electric potential, 
with the boundary conditions:
{\small
\beq\label{3ions_bvp}
\left.\frac{dc_{Na}(x)}{dx}
+c_{Na}(x)\frac{du(x)}{dx}\right|_{x=L}
&=&\ds\frac{I_{Na}}{\pi r_0^2D_{Na}F}\\
\left.\frac{dc_K(x)}{dx}
+c_K(x)\frac{du(x)}{dx}\right|_{x=L}
&=&0 \nonumber\\
\left.\frac{dc_A(x)}{dx}
-c_A(x)\frac{du(x)}{dx}\right|_{x=L}
&=&0 \nonumber\\
c_{Na}(0)=C_{Na}\mbox{,}\quad c_K(0)
&=&C_K\mbox{,}\quad c_A(0)=C_A,\nonumber
\eeq
}
with $C_A=C_{Na}+C_K$. The no-flux boundary conditions 
in \eqref{3ions_bvp} imply that the concentrations $c_K$ 
and $c_A$ follow Boltzmann distributions,
\[
c_K(x)=C_Ke^{-u(x)},\qquad c_A(x)=C_Ae^{u(x)},
\]
where the potential is defined relative to the reservoir, 
such that $u(0)=0$. With  local electroneutrality throughout the segment, $c_{Na}(x)+c_K(x)=c_A(x)$, we have
{\small
\beq\label{positive_sum}
c_{Na}(x)&=&C_Ae^{u(x)}-C_Ke^{-u(x)}.
\eeq
}
Using \eqref{positive_sum}, we obtain an expression for 
the normalized electric potential
{\small
\beq\label{non_dim_volt_2}
u(x)&=&\ln\left(
\frac{c_{Na}(x)+\sqrt{c_{Na}^2(x)+4C_KC_A}}
{2C_A}\right),
\eeq
}
and the flux boundary condition in \eqref{3ions_bvp} 
leads to the expression for the Na$^+$ concentration:
{\small
\beq\label{Na_conc}
c_{Na}(x)\!&=&\!C_A
+\frac{Ix}{2\pi r_0^2D_{Na}F}
-\frac{2C_KC_A}
{2C_A+\frac{Ix}{\pi r_0^2D_{Na}F}},
\eeq
}
where $I=I_{Na}$ denotes the injected sodium current.
The last term in \eqref{Na_conc}, whose magnitude decreases 
with increasing $x$ for a positive injected current, 
expresses the coupling between the potassium and anionic 
concentrations when the injected current $I$ is carried 
exclusively by sodium ions. Indeed, the accumulation of 
Na$^+$ ions generates an electric field that drives 
K$^+$ ions away from the injection site, while the anionic 
concentration increases to maintain local electroneutrality. 
This redistribution occurs despite the absence of a net 
steady-state flux of K$^+$ and A$^-$ ions.
Surprisingly, the electric potential is not explicitly 
affected by this coupling between the two cationic species. 
Indeed, introducing the total cationic concentration 
$\tilde{c}(x)=c_{Na}(x)+c_K(x)$, we reduce the steady-state 
system associated with \eqref{3ions_bvp} to an effective 
two-species system. Using \eqref{Voltage_Sym}, we obtain
{\small
\beq\label{Voltage_Sym2}
\Phi(x)&=&\frac{k_BT}{e}\ln\left(
1+\frac{Ix}{2C_A\pi r_0^2D_{Na}F}\right),
\eeq
}
and the effective electrical resistance is given by
{\small
\beq\label{Resistance2}
R(I)&=&\frac{k_BT}{Ie}\ln\left(
1+\frac{IL}{2C_A\pi r_0^2D_{Na}F}\right).
\eeq
}
We explore numerically the range of validity of the 
asymptotic expressions \eqref{Na_conc}--\eqref{Resistance2} 
using three-dimensional numerical simulations of the 
Poisson--Nernst--Planck equations \eqref{3D_EQ_PNP},  {with the analogous three-species boundary conditions (Na$^+$ influx and zero K$^+$ and A$^-$ flux), using the finite} 
element solver COMSOL Multiphysics 
(Fig.~\ref{fig1}D--G). \\
To conclude, equations \eqref{Voltage_Sym2} and 
\eqref{Resistance2} show that the presence of several 
monovalent cationic species affects neither the electric 
potential nor the effective electrical resistance of 
the electrolyte, provided that the total cationic 
concentration at the reservoir remains fixed and that 
the current is carried by a single ionic species. 
However, the ionic composition of the injected current 
influences the electric potential distribution through 
the diffusion coefficient of the injected species 
(here $D_{Na}$). \\
When a steady-state current is injected, we find that 
the nonlinear coupling between ionic concentrations 
and the electric potential can lead to large deviations 
from classical Ohm's law. These results show that a 
single, current-independent spine neck resistance is 
insufficient to characterize the electrical properties 
of a dendritic spine. Although the classical Ohmic 
regime is recovered in the limit of small injected 
currents, the electrodiffusion description reveals 
how the redistribution of ionic species generates 
a nonlinear voltage response and a current-dependent 
electrical resistance.
\begin{figure}[H]
	\center
	\includegraphics[scale=0.37]{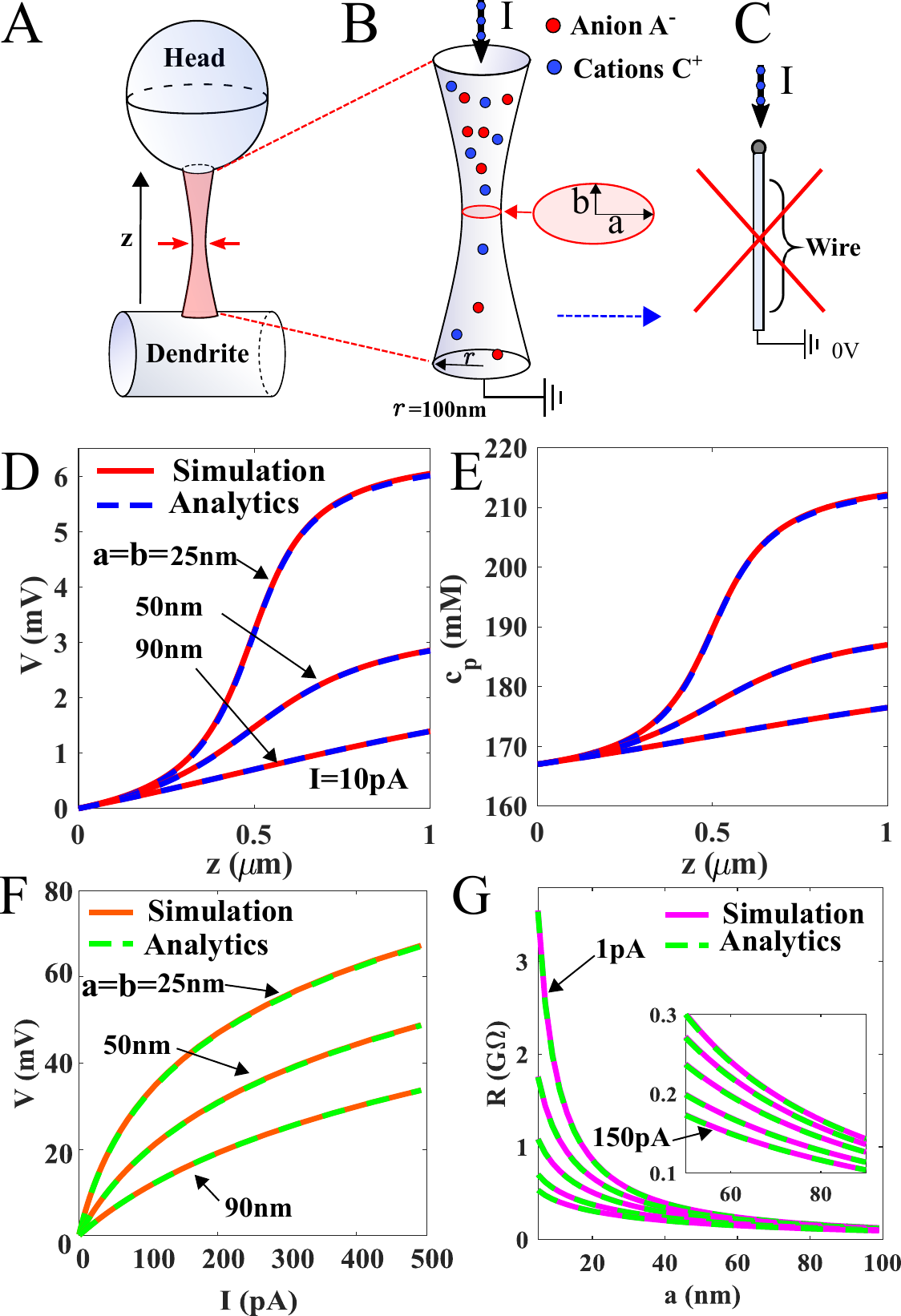}
	\caption{{\small {\bf Voltage and concentration distribution in a domain with a constricted section}
			{\bf A-B-C.} Constricted domain formed by a hyperboloid \eqref{hyperboloide}, { where $a$ and $b$ are the major and minor axes respectively}, of the elliptical constriction. {The constricted geometry cannot be represented by a homogeneous one-dimensional wire; a variable-area reduction is used below.}
			{{\bf D,E.} Voltage and positive-ion concentration profiles along the symmetry axis, computed numerically (red) and from Eqs.~\eqref{Volt_hyper} and \eqref{concentration_hyper} (dashed blue), for $a=b=25,50,90$~nm, $r_0=100$~nm and $L=0.5~\mu$m. The injected current is $I=10$~pA; the plotted axial coordinate is shifted by $L$ (from 0 to $2L$).}
			{{\bf F.} Current--voltage relation obtained numerically (red) and from Eq.~\eqref{Volt_hyper} (green).} Parameters are similar to {\bf D,E}. { {\bf G.} Electrical resistance of a constricted domain simulated for various injected currents $I\!=\!\{1,20,50,100,150\}pA$, where we compare numerical (magenta, eq. \eqref{3D_EQ_PNP}) and analytical (dashed green, eq. \eqref{Res_hyper}) profile (adapted from \cite{cartailler2018pccp}). }
\label{fig2}}}
\end{figure}
\subsubsection{I-V relation for constricted spine neck}
{To account for a nonuniform spine neck, for instance in the presence of the endoplasmic reticulum or spine apparatus \cite{basnayake2019fastplos,korkotian2011synaptopodin}, a constricted geometry was modeled by a hyperboloid \cite{cartailler2018pccp}. We show how the current--voltage relation depends on the cross-section of the narrowest passage \cite{Holcman2013Control}.

\noindent\textbf{Steady-state PNP solutions in a constricted neck.}
We model a constricted electrolyte domain of total length $2L$ with an elliptic cross-section:
\begin{equation}\label{hyperboloide}
\frac{y^2}{a^2}+\frac{x^2}{b^2}\leq 1+\frac{z^2}{\delta^2},
\qquad -L\leq z\leq L.
\end{equation}
The cross-sectional area is $S(z)=\pi ab(1+z^2/\delta^2)$ and its minimum is $\pi ab$ (Fig.~\ref{fig2}A--C). We use a quasi-one-dimensional approximation in which each cross-section is approximately equilibrated. The dimensional potential is $\Phi(z)$ and $u(z)=\gamma\Phi(z)$. Conservation of the positive ionic current $I$ and the vanishing negative-ion flux give
\begin{align}\label{BVP2}
S(z)\left(c_p'(z)+c_p(z)u'(z)\right)&=\frac{I}{D_p F},\\
c_m'(z)-c_m(z)u'(z)&=0,\nonumber\\
c_p(-L)=c_m(-L)&=C_p,\qquad u(-L)=0.\nonumber
\end{align}
Under local electroneutrality, $c_p=c_m$, we obtain
\begin{equation}\label{diff_hyper0}
\frac{dc_p}{dz}=\frac{I}{2D_p F S(z)}.
\end{equation}
Integration yields
\begin{equation}\label{concentration_hyper}
c_p(z)=C_p+\frac{I\delta}{2\pi D_p F ab}
\left(\arctan\frac{L}{\delta}+\arctan\frac{z}{\delta}\right).
\end{equation}
The electrical potential follows from the Boltzmann distribution for the anions:
\begin{equation}\label{Volt_hyper}
\Phi(z)=\frac{k_BT}{e}\ln\left[1+\frac{I\delta}{2C_p\pi D_p F ab}
\left(\arctan\frac{L}{\delta}+\arctan\frac{z}{\delta}\right)\right].
\end{equation}
The effective current-dependent resistance for $I>0$ is
\begin{equation}\label{Res_hyper}
R_h(I)=\frac{k_BT}{Ie}\ln\left(1+\frac{I\delta}{C_p\pi D_p F ab}\arctan\frac{L}{\delta}\right).
\end{equation}
Comparison with three-dimensional simulations (Fig.~\ref{fig2}D--G) explores the accuracy of this approximation. A local constriction can substantially increase the effective neck resistance. The approximation assumes sufficiently rapid transverse equilibration; the full three-dimensional PNP system is needed when this assumption fails.}
\subsection{Transient current in dendritic spine}
\begin{figure}[H]
	\center
	\includegraphics[scale=0.73]{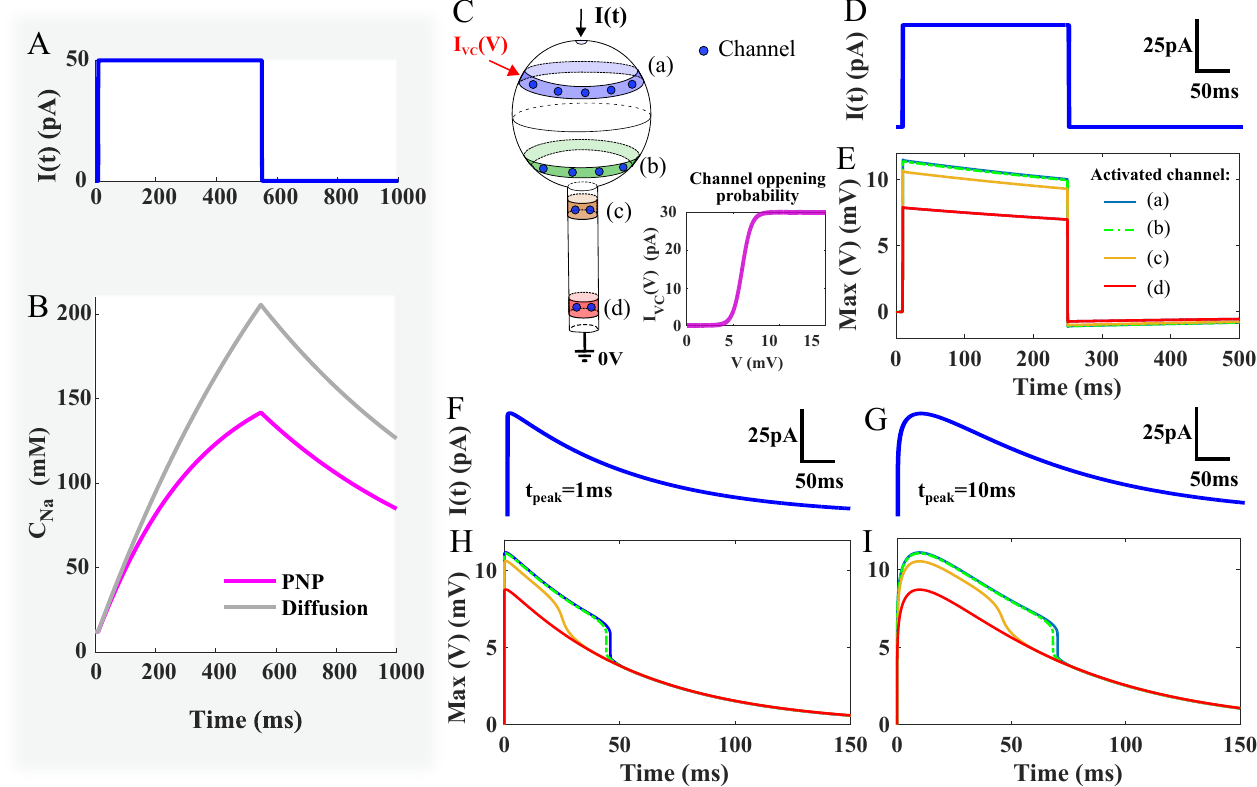}
	\caption{{\small {\bf Voltage response to a transient injected current $I(t)$ in a spine shaped domain, containing voltage-gated channels on the surface}
				 {
				{\bf A.} Transient injected current with maximal value of $50pA$.
				{\bf B.} {Average sodium concentration in the spine head computed numerically with Eqs.~\eqref{Poisson}--\eqref{Nernst-Planck} (magenta) and assuming diffusion alone ($\nabla\Phi(\x,t)=0$) (gray).}
			}
	{\bf C.} The injected current $I(t)$ is at the top of the spine, while the voltage is grounded ($0V$) at the base. {The voltage-gated channels are positioned in narrow (colored) bands}, leading to a transient current $I_{VC}(V)$, where $V$ is the potential averaged in the symmetrical band. Inset :$I_{VC}(V)$ current activation curve.
	{\bf D-E.} Injected current $I(t)$ is a step-function, starting at $10ms$. Voltage difference {$\Delta\Phi(t)=\max_{\x\in\Omega}\Phi(\x,t)$} computed when a current $I_{VC}(V)$ is injected at the head top (blue) and bottom (green), the top (orange) and the bottom (red) of the neck. {\bf F-G/H-I} Transient injected current $I(t)=I_0 \,t^\alpha \exp{\left(-\frac{\alpha t}{t_{peak}}\right)}$ where $\alpha = 1$, $t_{peak}=10ms$ and $I_0$ is calibrated such as  $I(t_{peak})=50pA$.
}}
\label{fig3}
\end{figure}

{While the steady-state current--voltage relation characterizes the electrical response to a constant input, the response to a transient current also depends on the kinetics and location of voltage-gated channels.
Following the spine morphology described above, a transient current $I(t)$ is injected through a small circular patch of radius $10$~nm (Fig.~\ref{fig3}A). For a current with amplitude up to 50~pA, we monitor the sodium concentration averaged over the spine head. In the numerical examples the accumulation is slower with electrodiffusion than with diffusion alone \cite{cartailler2018pccp} (Fig.~\ref{fig3}B).
To explore the role of voltage-gated channels, we place them in narrow rings at different locations and solve the time-dependent PNP equations~\eqref{Poisson}--\eqref{Nernst-Planck}. The membrane is insulating except at the active channel patches; the spine--dendrite interface is maintained at fixed concentrations and potential zero. The COMSOL finite-element calculations \cite{comsol} use a time step of 0.025~ms and an absolute tolerance of 0.001. The numerical example produces a transient voltage of about 6~mV. With the chosen activation curve (Fig.~\ref{fig3}C, inset), channels in the head are recruited, those near the neck entrance respond with a delay, and those near the neck base are not activated (Fig.~\ref{fig3}D--I). This illustrates a possible location-dependent amplification of the transient response; whether such recruitment occurs in physiological conditions also depends on channel identity, resting membrane voltage and kinetics.}
	\begin{table}[!htbp]
	\caption{Simulation parameters.}\label{table2}
	\begin{center}
		\scalebox{0.8}{
			\begin{tabular}{ l l l}
				\hline  Parameter & \, \, \, \, Description & Value\\
				$z$& Valence of ions &\mbox{z=1} \mbox{(for Na$^+$ and K$^+$)}\\
				$D_{Na}$&  $Na^+$ Diff.  coeff. & 1330 $\mu m^2/s$ \cite{Hille}\\
				$D_{Cl}$&  $Cl^-$ Diff.  coeff. & 2030 $\mu m^2/s$ \cite{Hille}\\
				$\lambda$ & Tortuosity & 2.5 \cite{mohapatra2016}  \\
				$D_p$&  Diff.  coeff. for $+$ charges & $D_p=D_{Na}/\lambda^2$\\
				$D_m$&  Diff.  coeff. for $-$ charges & $D_m=D_{Cl}/\lambda^2$\\
				$C_p$&  $+$ charge concentration  & $C_p=167 $mol/m$^3$ \cite{Hille} \\
				$C_m$&  $-$ charge concentration  & $C_m=167 $mol/m$^3$\cite{Hille}\\
				$C_{Na}$&  $+$ charge concentration  & {$C_{Na}=12$ mol/m$^3$}\cite{Hille} \\
				$C_{K}$&  $+$ charge concentration  & {$C_K=155$ mol/m$^3$} \cite{Hille} \\				
				$k_BT/e$&  Thermal voltage  &   {$25.26$~mV}\\
				$\eps$&  Dielectric constant  &   $\eps=80$ (water)\\
				$\eps_0$&  Abs. Dielectric constant  &   $\eps_0=8.8 \cdot10^{-12}$ F/m\\
				$F$ &Faraday's constant & $ F=96485C/mol$\\
				\hline
			\end{tabular}
		}
	\end{center}
\end{table}
\subsection{Reduced electrodiffusion model of electrical filtering in dendritic spines}
\begin{figure}[htbp!]
\centering
\includegraphics[width=\linewidth]{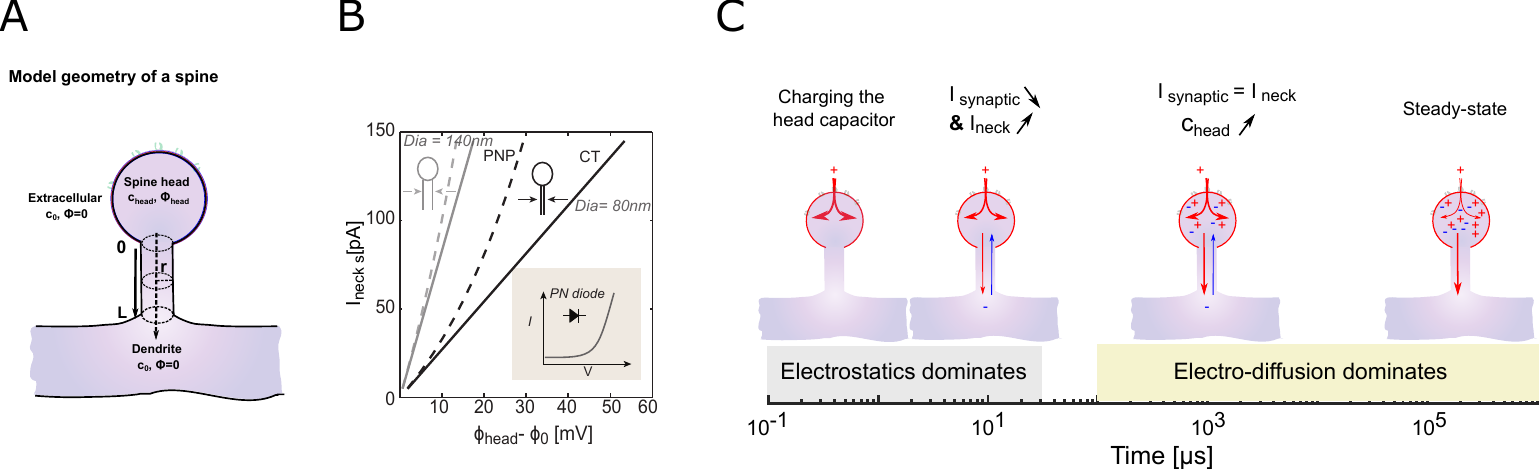}
\caption{\textbf{Reduced electrodiffusion model of dendritic
spines.}
\textbf{A.} A spherical spine head connected to the parent
dendrite through a narrow cylindrical neck.
The ionic concentration and electrical potential are
approximately uniform in the bulk of the spine head,
except within a thin Debye boundary layer adjacent to the
membrane. The neck regulates both ionic exchange and
electrical coupling between the spine head and the dendrite.
\textbf{B.} Current--voltage relations for two spine neck
diameters: 140~nm (gray,
$R_{\mathrm{neck}}(c_0)=120~\mathrm{M}\Omega$)
and 80~nm (black,
$R_{\mathrm{neck}}(c_0)=368~\mathrm{M}\Omega$).
The nonlinear electrodiffusive response (dashed lines)
deviates from Ohm's law (solid lines) when ionic
concentrations vary.
\textbf{C.} Separation of the characteristic timescales
of capacitive membrane charging and ionic redistribution
following the onset of a synaptic current.}
\label{figure1}
\end{figure}

\begin{figure}[htbp!]
\centering
\includegraphics[width=\linewidth]{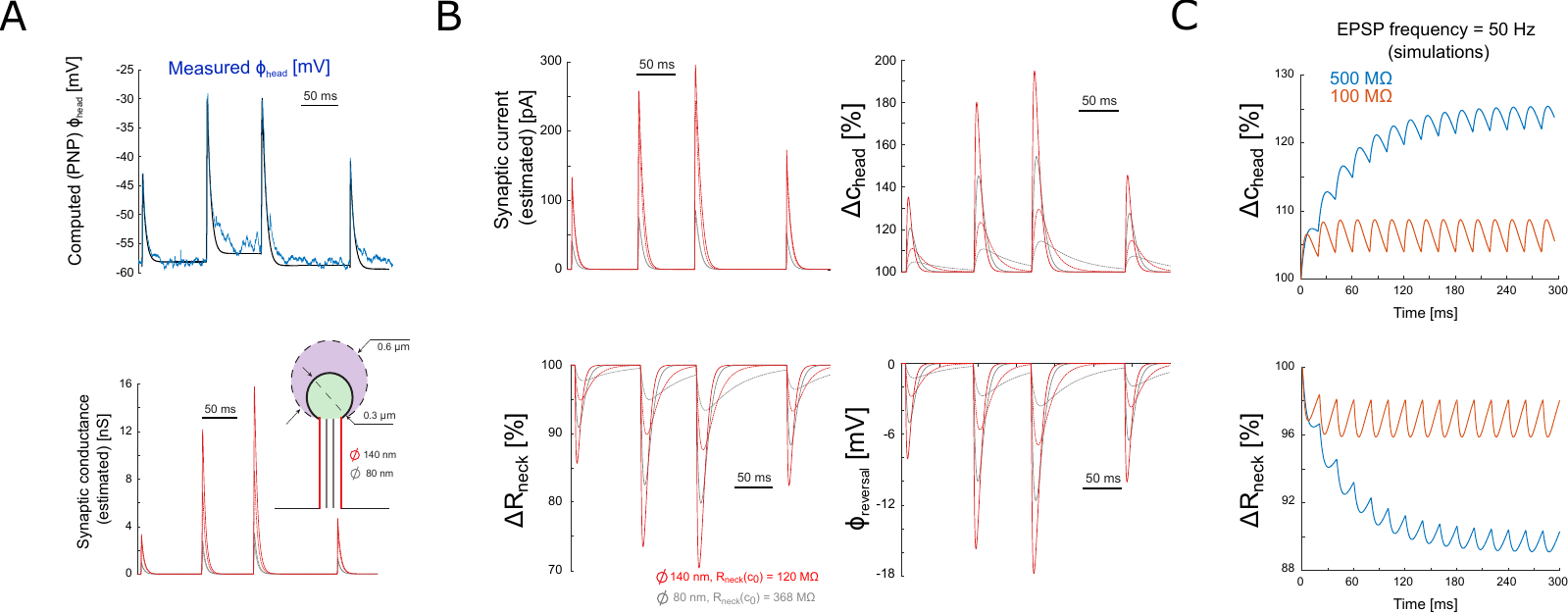}
\caption{\textbf{Fitting nanopipette voltage recordings
with a reduced electrodiffusion model.}
\textbf{A.} Estimation of synaptic conductance parameters
by minimizing the discrepancy between computed and
experimentally recorded EPSPs.
\textbf{B.} Dynamics of the synaptic current, spine head
concentration, neck resistance, and reversal potential
during spontaneous synaptic activity.
Four spine geometries are considered, combining neck
diameters of 140~nm (red) and 80~nm (gray) with head
diameters of 600~nm (dashed lines) and 300~nm
(solid lines).
\textbf{C.} Relative variations in spine head ionic
concentration and neck resistance during synaptic
stimulation at 50~Hz, for resting neck resistances
of $500~\mathrm{M}\Omega$ (blue) and
$100~\mathrm{M}\Omega$ (red).
The spine head radius is $R=300$~nm.}
\label{figure2}
\end{figure}

To characterize the transient electrical properties of dendritic spines, we present a reduced electrodiffusion model {\cite{lagache2019}}, in which a spine is represented by a spherical head of radius $R$ connected to the parent dendrite through a
cylindrical neck of length $L$ and cross-sectional area $S$. {The spine medium is modeled as an electrolyte in which positive and negative ions have identical diffusion coefficients}, $D_+=D_-=D$. The spine neck is in general much narrower than the head and
we consider here that the cross-section is constant, without pronounced constrictions
or bottlenecks {\cite{Holcman2015,Cartailler2017PNP}}. The parent dendrite is treated as an infinite ionic reservoir maintained at a fixed electrical potential $\Phi_0$ and ionic
concentration $c_0$, providing boundary conditions for both
voltage and ionic transport.\\
\textbf{Reduced electrodiffusion model.}
The membrane is modeled as a thin dielectric layer of low electrical permittivity ($\varepsilon_m\ll\varepsilon_c$), impermeable to ions except at active membrane channels
(Fig.~\ref{figure1}A). In the limit where the Debye length is much smaller than the
characteristic dimensions of the spine head, ionic concentrations
are approximately uniform and electroneutral in the bulk:
\[
c_+(\mathbf{x},t)\approx c_-(\mathbf{x},t)
\approx c_{\mathrm{head}}(t),
\qquad
\Phi(\mathbf{x},t)\approx\Phi_{\mathrm{head}}(t).
\]
Here, concentrations are expressed as ionic number densities.
The small integrated charge imbalance associated with the
membrane boundary layer determines the membrane potential.
Taking the extracellular potential as the reference, the spine
head behaves as a capacitor:
\begin{equation}
\Phi_{\mathrm{head}}(t)
=
\frac{
eV_{\mathrm{head}}
\left(\overline{c}_+(t)-\overline{c}_-(t)\right)
}{
C_m A_{\mathrm{head}}
},
\label{eq:capacitance}
\end{equation}
where $\overline{c}_+$ and $\overline{c}_-$ are the
volume-averaged ionic concentrations,
$V_{\mathrm{head}}=4\pi R^3/3$ and
$A_{\mathrm{head}}=4\pi R^2$ are the volume and membrane
area of the spine head, respectively, $C_m$ is the specific
membrane capacitance, and $e$ is the elementary charge.\\
To describe ionic exchange between the spine head and the
parent dendrite, we use the PNP equations reduced to a
one-dimensional description along the spine neck.
{The outward particle fluxes of positive and negative ions, $J^+(t)$ and $J^-(t)$, are multiplied by the elementary charge}, so that both quantities have units of electrical current.
Their sum defines the charge-equivalent salt flux
$J_{\mathrm{neck}}(t)$, whereas their difference defines
the electrical current $I_{\mathrm{neck}}(t)$ (see appendix \ref{appendixA} for a general derivation of these fluxes):
\begin{equation}
J^{\pm}(t)
=
\frac{1}{2}
\left(J_{\mathrm{neck}}(t)
\pm I_{\mathrm{neck}}(t)\right).
\end{equation}
Under the quasi-steady and electroneutral approximations
in the neck, these fluxes are given by
\cite{lagache2019}
\begin{align}
J_{\mathrm{neck}}(t)
&=
\frac{2DSe}{L}
\left(c_{\mathrm{head}}(t)-c_0\right),
\\[2mm]
I_{\mathrm{neck}}(t)
&=
R_{\mathrm{neck}}^{-1}
\left(c_{\mathrm{head}}(t)\right)
\left(\Phi_{\mathrm{head}}(t)-\Phi_0\right),
\end{align}
where the concentration-dependent neck resistance is
\begin{equation}
R_{\mathrm{neck}}(c)
=
\frac{L}{2\gamma DSe}
\frac{\ln(c/c_0)}{c-c_0},
\label{eq:Rneck}
\end{equation}
with $\gamma=e/(k_BT)$ denoting the inverse thermal voltage.
In the limit $c\rightarrow c_0$, the neck resistance
reduces to the classical Ohmic expression
\begin{equation}
R_{\mathrm{neck}}(c_0)
=
\frac{L}{2\gamma DSe c_0}.
\end{equation}
However, when synaptic activity modifies the ionic concentration
inside the spine head, the effective neck resistance becomes
time-dependent. In particular, an increase in ionic concentration
reduces the neck resistance (Fig.~\ref{figure1}B).\\
Approximating the synaptic influx as a current carried by
monovalent cations, conservation of ionic particles and
electrical charge yields the reduced dynamical system
\begin{align}
eV_{\mathrm{head}}
\frac{dc_{\mathrm{head}}}{dt}
&=
\frac{1}{2}
\left(I_{\mathrm{syn}}(t)-J_{\mathrm{neck}}(t)\right),
\label{c_head}
\\[2mm]
C_m A_{\mathrm{head}}
\frac{d\Phi_{\mathrm{head}}}{dt}
&=
I_{\mathrm{syn}}(t)-I_{\mathrm{neck}}(t).
\label{v_head}
\end{align}
Here, the synaptic current $I_{\mathrm{syn}}(t)$ is
defined as positive for an inward current, whereas
$I_{\mathrm{neck}}(t)$ is positive for an outward current
from the spine head toward the dendrite.\\
To close the system, we use a synaptic current (input) composed by AMPA receptors 
approximated by a conductance-based current associated with a single effective monovalent cation species:
\begin{equation}
I_{\mathrm{syn}}(t)
=
g^+(t)
\left(E_{\mathrm{syn}}(t)
-\Phi_{\mathrm{head}}(t)\right),
\end{equation}
where $g^+(t)$ is a time-dependent conductance describing
the activation and deactivation of synaptic receptors.
To account for the activation and deactivation kinetics of AMPA receptors,
\cite{lagache2019}, {we model the conductance as}
\begin{equation}
g^+(t)=
\frac{g_0\exp\left(-t/\tau_2\right)}
{1+\exp\left(-(t-\mu)/\tau_1\right)},
\label{eq:synaptic_conductance}
\end{equation}
where $g_0$ is a conductance amplitude parameter,
$\mu$ characterizes the midpoint of receptor activation,
and $\tau_1$ and $\tau_2$ determine the characteristic
timescales of receptor activation and deactivation,
respectively. The four parameters
$(g_0,\mu,\tau_1,\tau_2)$ are estimated by minimizing
the discrepancy between the computed and experimentally
recorded EPSPs. Representative values are
$g_0=5$~nS, $\mu=0.52$~ms, $\tau_1=0.11$~ms,
and $\tau_2=3.95$~ms \cite{lagache2019}. We recall that the effective reversal potential is
\begin{equation}
E_{\mathrm{syn}}(t)
=
\gamma^{-1}
\ln\left(\frac{c_0}{c_{\mathrm{head}}(t)}\right).
\end{equation}
Thus, variations in ionic concentration simultaneously
modify the synaptic driving force and the electrical
resistance of the spine neck.\\
\textbf{Separation of electrical and concentration timescales.}
Equations~(\ref{c_head}) and~(\ref{v_head}) describe the
coupled concentration and voltage dynamics underlying the
generation of excitatory postsynaptic potentials (EPSPs)
in dendritic spines.
An important feature of this system is the separation
between the characteristic timescales of ionic redistribution
and membrane charging (Fig.~\ref{figure1}C). In the absence of synaptic influx, the characteristic relaxation time of the ionic concentration is
\begin{equation}
\tau_c
=
\frac{V_{\mathrm{head}}L}{SD}.
\end{equation}
In contrast, for fixed ionic concentration and synaptic
conductance, the voltage relaxation time is
\begin{equation}
\tau_\Phi
=
\frac{C_m A_{\mathrm{head}}}
{g^+(t)+R_{\mathrm{neck}}^{-1}(c_{\mathrm{head}})}.
\end{equation}
After synaptic channel closure, this expression reduces to
the classical capacitive relaxation time
$\tau_\Phi=C_m A_{\mathrm{head}}R_{\mathrm{neck}}$.\\
For representative spine geometries and physiological
parameters, concentration relaxation can occur over tens
to hundreds of milliseconds, whereas capacitive voltage
relaxation can occur over tens to hundreds of microseconds.
The reduced electrodiffusion equations therefore constitute
a slow--fast dynamical system in which the rapid voltage
response is modulated by the slower evolution of ionic
concentrations.\\
\textbf{Fitting model to nanophysiological measurements.}
Direct intracellular recordings from dendritic spines
using nanopipettes have revealed spontaneous EPSPs
characterized by large amplitudes and rapid voltage
transients. To investigate the contribution of electrodiffusion
to these responses, experimentally recorded EPSPs were
combined with the model Equations~(\ref{c_head}) and~(\ref{v_head}) of synaptic conductance activation and deactivation.\\
Four representative spine geometries were considered,
combining two head diameters (300 and 600~nm) with
two neck radii (40 and 70~nm), while maintaining a fixed
neck length of $L=1~\mu\mathrm{m}$. For each geometry, the reduced dynamical system
given by Eqs.~(\ref{c_head}) and~(\ref{v_head}) was solved
numerically. The synaptic conductance parameters were estimated using
a grid-search procedure \cite{cartailler2018} that minimized the discrepancy
between the computed and experimentally recorded
spine head voltages (Fig.~\ref{figure2}A). The resulting models were used to investigate ionic concentration dynamics during experimentally recorded
trains of spontaneous EPSPs (Fig.~\ref{figure2}B).
Concentration variations were particularly pronounced
in spines with small heads, owing to their reduced volume,
and relatively wide necks, which permitted larger currents
for comparable voltage responses.\\
Because ionic concentration relaxation is substantially
slower than the duration of individual EPSPs, the head
concentration does not necessarily return to its resting
value before the arrival of subsequent synaptic inputs.
Repeated stimulation can therefore lead to progressive
ionic accumulation and a corresponding reduction in
spine neck resistance. This effect becomes particularly significant during
high-frequency synaptic stimulation
(Fig.~\ref{figure2}C). The effective electrical resistance of the spine neck
is therefore not determined exclusively by its geometry but also depends on the history of synaptic activity through the evolving ionic concentration. In the absence of compensatory transport or homeostatic mechanisms, a progressive reduction in neck resistance
can enhance electrical coupling between the spine head
and the parent dendrite. \\
To conclude, the present approach thus provides a possible mechanism for short-term activity-dependent modulation of synaptic transmission, operating without requiring structural changes in spine morphology.
\subsection{General conclusions on the modeling of dendritic spines}\label{sec:spine_conclusions}
{Under the bulk electroneutrality approximation, electrodiffusion models reveal} how ionic redistribution, spine neck geometry and local constrictions generate
nonlinear current--voltage relations in dendritic spines
\cite{yuste2010dendritic}. {Furthermore, transient simulations illustrate how voltage responses may recruit voltage-gated ion channels selectively according to their location within the spine.} These results suggest
that local geometrical and ionic changes can contribute
to the regulation of synaptic transmission and plasticity,
beyond what can be captured by a single, current-independent spine neck resistance
\cite{Rusakov3}.\\
Beyond these biophysical considerations, a fundamental question remains concerning the role of dendritic spines in information processing and memory storage in the brain.
Although dendritic spines are established structural and functional substrates of synaptic plasticity, whether an individual spine constitutes an elementary unit of memory
storage remains an open question. How much information can be encoded, stored and retrieved at the level of a single dendritic spine? Which physical variables support
this information, and over which timescales can it be
maintained?\\
Despite considerable experimental and theoretical efforts
devoted to understanding the electrical, chemical and
structural properties of dendritic spines, the relationship
between these local biophysical processes and their
functional information-storage capacity remains largely
unresolved. Bridging this gap between cellular
nanophysiology and the physical principles of memory
storage represents a major challenge for future
investigations.
\subsection{Voltage drop in 1D pearl cylinder to model voltage dynamics in an axon}
\begin{figure}[H]
\centering
\includegraphics[width=\linewidth]{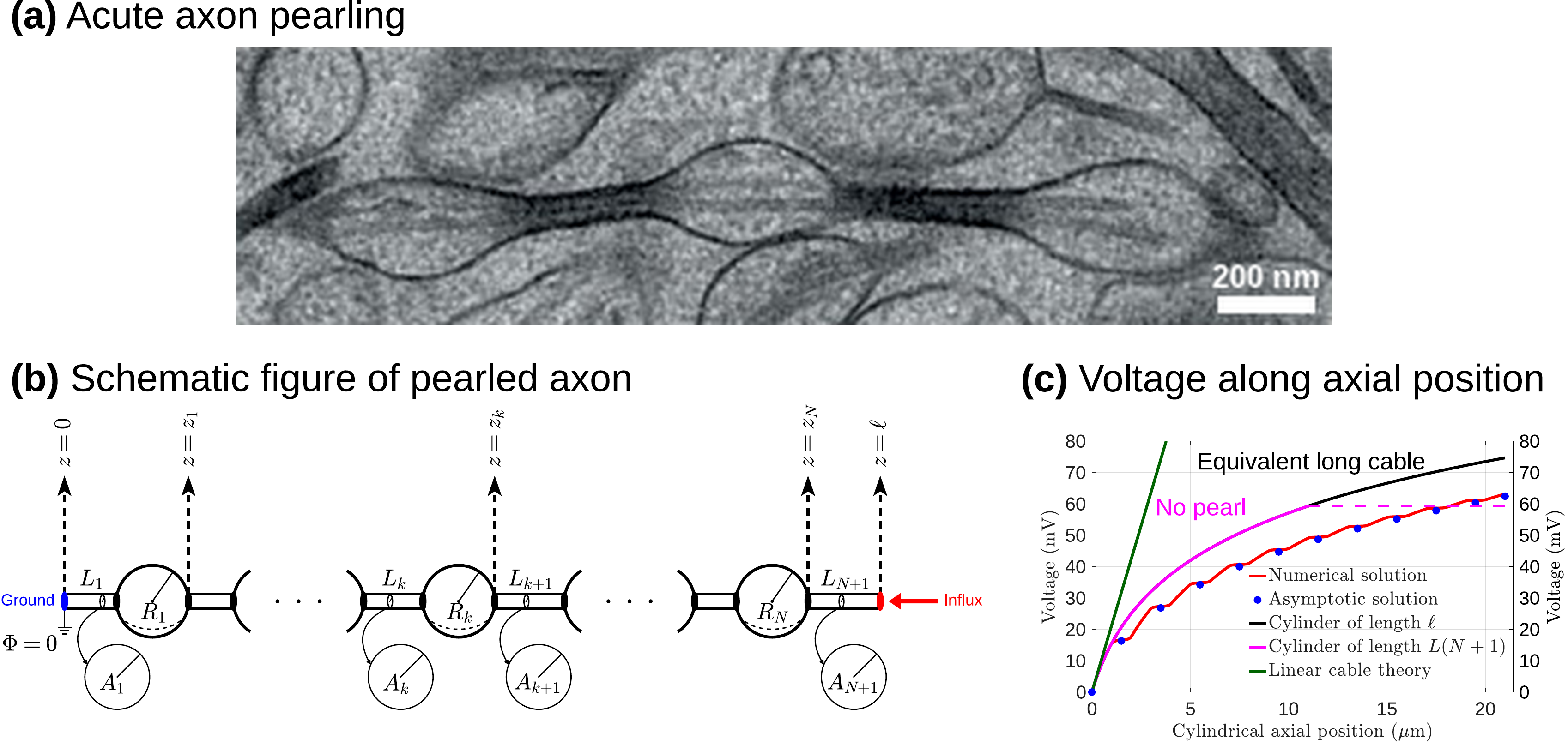}
\caption{\textbf{Effect of spatial heterogeneities on the potential drop along a cable.} (\textbf{a}) Acute axon pearling, adapted from \cite{griswold2024membrane}. (\textbf{b}) Schematic of a pearled axon: $N+1$ cylindrical segments connect $N$ spherical compartments. A positive charge current is injected at the right end, and the potential is grounded at $z=0$. (\textbf{c}) Voltage as a function of axial position for a cable with $N = 10$ identical spherical compartments. Numerical solution of the Poisson-Nernst-Planck equations (eq.~\eqref{Poisson}-\eqref{Nernst-Planck}, red curve) is compared with the asymptotic solutions in each compartment (eq.~\eqref{eq:pot_pearl_comp}) and at the tip (eq.~\eqref{eq:pot_pearl}) (blue dots). Black and magenta curves show the voltage (eq.~\eqref{eq:pot_cable}) for equivalent uniform cables of length $\ell$ and $(N+1)L$ (pearls removed), respectively. The dark green curve is the prediction of classical cable theory with infinite membrane resistance (eq.~\eqref{eq:linear_cable}). Parameters: pearl radius $R = 0.5\,\mu\mathrm{m}$, cylindrical segment length $L = 1\,\mu\mathrm{m}$ and radius $A = 0.1\,\mu\mathrm{m}$, injected current $I = 100\,\mathrm{pA}$; other parameters as in Table~\ref{table:param}.}
\label{fig:axon}
\end{figure}

We end this section by presenting the potential drop in a multi-compartment cylinder of length $\ell$, made of a collection balls $\Omega_k$ of radius $R_k$, for $k=1,\ldots,N$, connected via narrow cylindrical passages of length $L_k$ and radius $A_k$, for $k=1,\ldots,N+1$ (Fig. \ref{fig:axon}). We will compare this situation with the voltage drop along a homogeneous cylinder, the geometry underlying cable theory for axons \cite{Hille}.
Here the initial and terminal parts are cylinder compartments: to indicate their axial position as well as intermediate junction points we use the ensemble of points
\beq
z_0 = 0, \quad z_k = \sum_{j=1}^k \left(L_j + 2R_j\right), \quad k = 1, \ldots, N, \quad z_{N+1} = z_N + L_{N+1}.
\eeq
The total cable length is $\ell = z_{N+1}$. A positive charge current of magnitude $I$ is injected from the right at $z = \ell$ (see eq.~\eqref{influx}), while constant ionic concentrations with potential set to zero are imposed at the origin in $z=0$:
\beq
c_+\Big|_{z=0} = c_0, \qquad c_-\Big|_{z=0} = c_0, \qquad \Phi\Big|_{z=0} = 0\,,
\eeq
Due to the coupling between the monovalent cation and anion species (from the pointwise electroneutrality), the coupled Nernst-Planck equations reduce to the Laplace's equation (see eq.~\eqref{SSSSS}), with  boundary conditions:
\beq\label{eq:laplacePearl}
\Delta \mathcal{S}(\x) = 0, \quad \x \in \Omega, \quad \mathcal{S}\Big|_{z=0} = 0, \qquad \frac{\p\mathcal{S}}{\p z}\Bigg|_{z=\ell} = \frac{I}{F D_+ \pi A_{N+1}^2}, \qquad \frac{\p \mathcal{S}}{\p \n} = 0, \qquad \x \in \p\Omega_r\,.
\eeq
where $\mathcal{S}(\x) = c_+(\x) + c_-(\x) - 2c_0,$ with $ c_+(\x) = c_-(\x)$. Following similar steps as for the derivation as for the dendritic spine (section \ref{s:spinehole}), {the solution of Eq.~\eqref{eq:laplacePearl} within each slender cylindrical segment is approximated by its cross-sectional average away from junction layers:}
\beq
\mathcal{S}(z) &=& \frac{\mathcal{S}(z_k+L_{k+1}) (z-z_k) + \mathcal{S}(z_k)(z_k + L_{k+1} - z)}{L_{k+1}}, \quad z_k < z < z_k + L_{k+1}\,,
\eeq
for $k = 0, \ldots, N-1$ with $\mathcal{S}(z_0)=0$, while on the last segment where the influx current is injected, we instead have
\begin{subequations}\label{eq:segment}
\beq \label{slsolution}
\mathcal{S}(z) &=& \mathcal{S}(z_N) + \frac{I}{FD_+ \pi A_{N+1}^2}(z - z_N), \quad z_N < z < z_N + L_{N+1}\,.
\eeq
Integrating $\Delta\mathcal{S}(\x) = 0$ on $\Omega$ yields a condition on the flux in $z=0$,
\beq
-\pi A_1^2 \frac{\p\mathcal{S}}{\p z}\Bigg|_{z=0} + \frac{I}{FD_+} = 0\,,
\eeq
\end{subequations}
but the same total flux $\frac{I}{F{D_+}}$ crosses every cylinder-sphere junction. The flux across each junction (Weber's solution {\cite{crank1975,Holcman2015}}) gives
\beq
-\frac{\p \mathcal{S}}{\p z}\Bigg|_{z = z_{k-1}+L_k} = \frac{K_k^-}{\sqrt{A_k^2 - x^2 - y^2}}, \qquad x^2 + y^2 < A_k^2\,,
\eeq
and rightward ball junction,
\beq
\frac{\p \mathcal{S}}{\p z}\Bigg|_{z = z_k} = \frac{K_k^+}{\sqrt{A_{k+1}^2 - x^2 - y^2}}, \quad x^2 + y^2 < A_{k+1}^2\,.
\eeq
Matching these with the total cross-sectional flux gives the conditions below
\beq
K_k^- = - \frac{I}{2\pi A_k FD_+}, \qquad {K_k^+ = \frac{I}{2\pi A_{k+1} FD_+}}\,,
\eeq
and then applying Green's second identity as in eq.~\eqref{eq:Sxn} with
\beq
\overline{S_{k}} = \frac{1}{|\Omega_k|} \int_{\Omega_k} \mathcal{S}(\x) d\x
\eeq
the average ball concentration yields
\begin{subequations}\label{eq:segmentEP}
\begin{align}
\mathcal{S}(z_{k-1} + L_k) &= \overline{S_k} + K_k^-\frac{\pi}{2} + O\left(\log\left( \frac{A_k}{R_k} \right)\right) = \overline{S_k} - \frac{I}{4A_k F{D_+}} + O\left(\log\left( \frac{A_k}{R_k} \right)\right)\,, \\
\mathcal{S}(z_k) &= \overline{S_k} + K_k^+\frac{\pi}{2} + O\left(\log\left( \frac{A_{k+1}}{R_k} \right)\right) = \overline{S_k} + \frac{I}{4A_{k+1} F{D_+}} + O\left(\log\left( \frac{A_{k+1}}{R_k} \right)\right)\,.
\end{align}
\end{subequations}
Conservation of flux across each spherical compartment then yields 
\beq
- \pi A_k^2 \frac{\p \mathcal{S}}{\p z}\Bigg|_{z = z_{k-1}+L_k} + \pi A_{k+1}^2 \frac{\p \mathcal{S}}{\p z}\Bigg|_{z = z_k} &=& 0, \quad k = 1,\ldots,N
\eeq
{Since the total axial flux is $I/(FD_+)$ in each passage, the increment across cylinder $k$ is $I L_k/(FD_+\pi A_k^2)$. The access corrections on either side of a sphere follow from Eq.~\eqref{eq:segmentEP}. Summing these increments from the grounded end yields, to leading order in the small passage radii,}
\begin{equation}\label{eq:Sk}
\overline{\mathcal{S}_k} = \frac{I}{FD_+}\left\{
\frac{1}{\pi}\sum_{j=1}^{k}\frac{L_j}{A_j^2}
 + \frac{1}{4}\left[\frac{1}{A_1} + 2\sum_{j=2}^{k}\frac{1}{A_j}\right]
\right\}, \qquad k=1,\dots,N,
\end{equation}
and thus using eq. \ref{slsolution} at the rightward tip of the cylinder, we get
\begin{equation}\label{eq:Sl}
\mathcal{S}(\ell) = \frac{I}{FD_+}\left\{
\frac{1}{\pi}\sum_{j=1}^{N+1}\frac{L_j}{A_j^2}
 + \frac{1}{4}\left[\frac{1}{A_1} + \frac{1}{A_{N+1}}+2\sum_{j=2}^{N}\frac{1}{A_j}\right]
\right\}\,.
\end{equation}
{Using the logarithmic relation between potential and concentration sum, Eq.~\eqref{eq:log_pot},}
which yields for the $k$-th spherical compartment,
\beq\label{eq:pot_pearl_comp}
\overline{\Phi_k} = \frac{1}{\gamma}\log\left(1 + \frac{I}{2c_0FD_+}\left\{
\frac{1}{\pi}\sum_{j=1}^{k}\frac{L_j}{A_j^2}
 + \frac{1}{4}\left[\frac{1}{A_1}+2\sum_{j=2}^{k}\frac{1}{A_j}\right]
\right\} \right)\,,
\eeq
while from the rightward tip this is
\beq\label{eq:pot_pearl}
\Phi\Big|_{z=\ell} = \frac{1}{\gamma}\log\left(1 + \frac{I}{2c_0FD_+}\left\{
\frac{1}{\pi}\sum_{j=1}^{N+1}\frac{L_j}{A_j^2}
 + \frac{1}{4}\left[\frac{1}{A_1} + \frac{1}{A_{N+1}}+2\sum_{j=2}^{N}\frac{1}{A_j}\right]
\right\} \right) \,.
\eeq
These relations become simple for a cable composed of identical cylindrical segments (length $L$ and radius $A$) and spherical compartments (radius $R$). For each compartment $\Omega_k$ we have
\beq
\overline{\Phi_k} = \frac{1}{\gamma}\log\left(1 + \frac{I}{2c_0FD_+}\left\{
\frac{kL}{\pi A^2} + \frac{1}{2A} \left( k - \frac{1}{2} \right)
\right\} \right) \,,
\eeq
while at the tip we obtain
\beq
\Phi\Big|_{z=\ell} = \frac{1}{\gamma}\log\left(1 + \frac{I}{2c_0FD_+}\left\{\frac{L(N+1)}{\pi A^2} + \frac{N}{2A}
\right\} \right) \,.
\eeq
Finally, we compare formula eq.~\eqref{eq:pot_pearl} with the case of long and thin cylindrical domain of length $\ell$ and uniform cross-sectional area. Denoting $A$ as the cable radius we get
\beq\label{eq:pot_cable}
\Phi(z) = \frac{1}{\gamma}\log\left(1 + \frac{Iz}{2c_0FD_+\pi A^2} \right), \quad \text{with} \quad 0 \leq z \leq \ell = \sum_{j=1}^N \left( L_j + 2R_j \right) + L_{N+1}\,.
\eeq

\paragraph{Linear cable theory.} We compare these results with the prediction of linear cable theory for a thin cable of length $\ell$ and radius $A$, with uniform specific membrane resistance $R_m$ (in units of $\Omega\,\mu\mathrm{m}^2$). We consider two monovalent species with uniform concentration $c_0$ and equal diffusion coefficients, $D_-=D_+$. In this case, the Ohmic conductivity $\sigma=F\gamma c_0(D_++D_-)$ coincides with the effective steady-state conductivity $2F\gamma c_0D_+$. For a fully impermeable membrane ($R_m\to\infty$), as assumed in the electrodiffusion model, the two models therefore differ only through the nonlinearity and the pearled geometry, whereas a finite $R_m$ adds a leak current across the membrane that is present only in the cable model. For $D_-\neq D_+$, the same comparison holds provided that $\sigma$ is replaced by the effective conductivity $2F\gamma c_0D_+$, since the anions carry no current at steady state. The steady-state cable potential $\Phi_{\rm cable}(z)$ satisfies \cite{Koch2004Biophysics}
\beq
\lambda^2 \frac{d^2 \Phi_{\rm cable}}{dz^2} - \Phi_{\rm cable}(z) = 0\,,
\qquad 0 \leq z \leq \ell\,,
\qquad
\lambda = \sqrt{R_m A \gamma F c_0 D_+}\,,
\eeq
with boundary conditions
\beq
\Phi_{\rm cable}(0) = 0\,,
\qquad
\left.\frac{d\Phi_{\rm cable}}{dz}\right|_{z=\ell} = \frac{I}{2\gamma F \pi A^2 c_0 D_+}\,.
\eeq
The solution is
\beq
\Phi_{\rm cable}(z) = \frac{I\lambda}{2\gamma F \pi A^2 c_0 D_+}\,
\frac{\sinh(z/\lambda)}{\cosh(\ell/\lambda)}\,.
\eeq
In the limit of infinite membrane resistance, the current flows only axially and the potential grows linearly with $z$:
\beq\label{eq:linear_cable}
\Phi_{\rm cable}(z) \approx \frac{I z}{2\gamma F \pi A^2 c_0 D_+}
\quad \text{as} \quad R_m \to \infty\,.
\eeq
Hence, for an impermeable membrane, linear cable theory coincides with the first-order expansion in $I$ of the electrodiffusion solution for a thin cable (eq.~\eqref{eq:pot_cable}).

\paragraph{Simulation results.} We explore how spatial heterogeneities affect the potential along a thin cable made of $N=10$ spherical compartments connected by cylindrical segments (Fig.~\ref{fig:axon}). The spherical (pearl) compartments contribute little to the voltage drop and are nearly equipotential (Fig.~\ref{fig:axon}(\textbf{c})). The potential at the tip is close to that of a shorter cable, obtained by removing the spherical compartments and joining the cylindrical segments end to end:
\beq
\Phi\Big|_{z = \sum_{j=1}^{N+1} L_j} = \frac{1}{\gamma}\log\left(1 + \frac{I}{2c_0F{D_+}\pi A^2}\sum_{j=1}^{N+1} L_j \right),
\eeq
shown as the magenta curve in Fig.~\ref{fig:axon}(\textbf{c}). Compared with a homogeneous cylinder of length $\ell$ (black curve in Fig.~\ref{fig:axon}(\textbf{c})), adding large spherical compartments can lower the voltage by nearly $10$~mV. Finally, the linear voltage profile predicted by classical cable theory (dark green curve in Fig.~\ref{fig:axon}(\textbf{c})) is accurate only near the origin.

\section{Voltage and ionic dynamics in olfactory cilia}\label{sec:olfaction}
\begin{figure}[htbp!]
\centering
\includegraphics[width=0.9 \linewidth]{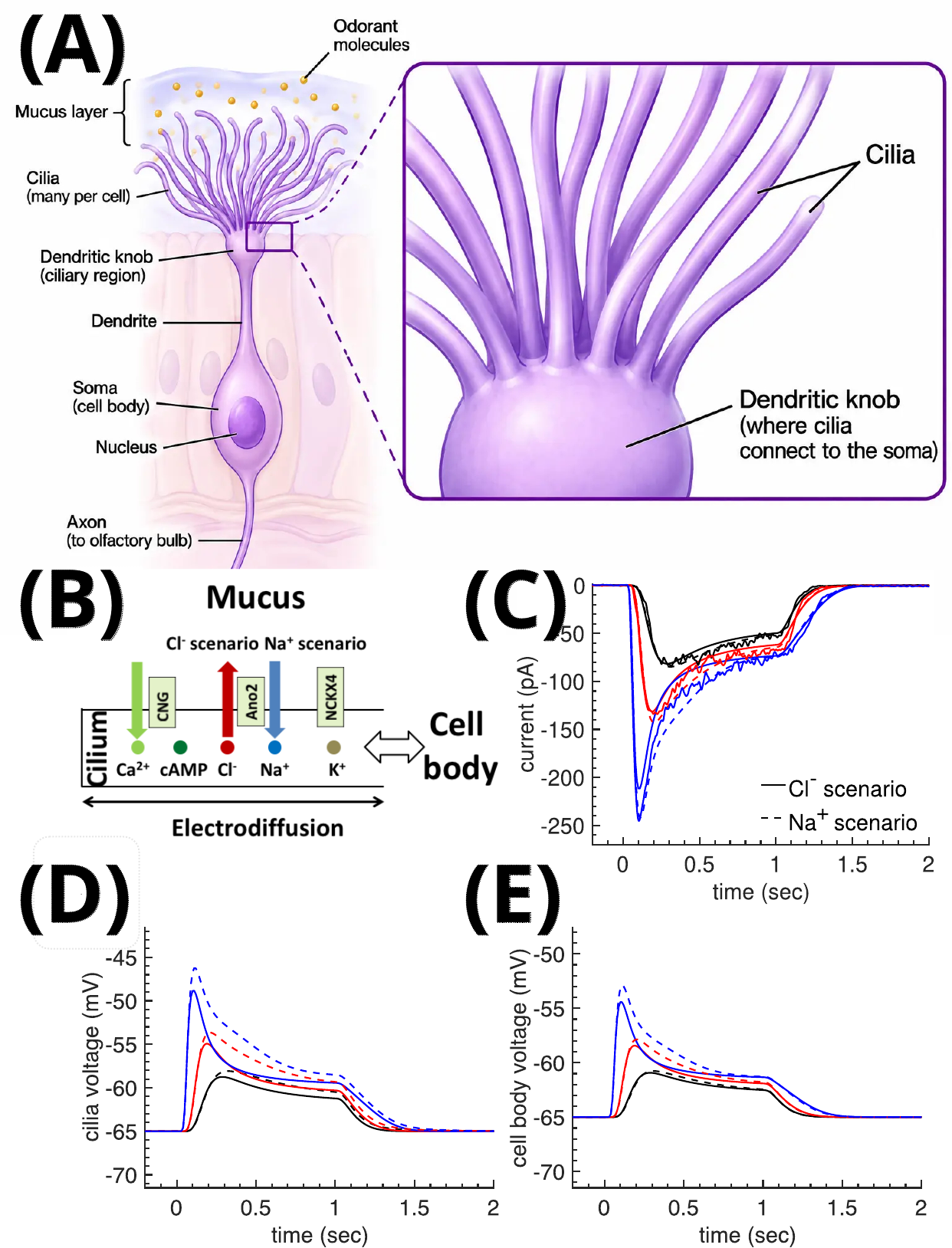}
\caption{
\textbf{Electrical responses generated by chloride efflux
and sodium influx in olfactory cilia.}
\textbf{(A)} Organization of an olfactory receptor neuron
and its ciliary sensory compartments.
\textbf{(B)} Schematic representation of the
electrodiffusion model, comparing amplification mediated
by Cl$^-$ efflux and Na$^+$ influx.
\textbf{(C)} Experimentally recorded odorant-induced
currents and numerical simulations for three odorant
concentrations (10, 30 and $100~\mu$M).
Solid and dashed curves correspond to chloride-mediated
and sodium-mediated amplification, respectively.
\textbf{(D)} Corresponding electrical potential in the cilia.
\textbf{(E)} Electrical potential in the cell body. }
\label{FigureJR_1}
\end{figure}

In the preceding section, we examined how ionic accumulation
in dendritic spines modifies their electrical resistance and
the transmission of synaptic signals. We now consider another
consequence of electrodiffusion in confined cellular geometries:
how the identity of the ionic species carrying an electrical
current determines the robustness and stability of a
physiological response. {To this end, we present} a model of olfactory receptor neurons (ORNs) that transduce chemical stimuli into electrical signals through their cilia, slender cylindrical
compartments of typical length $25~\mu\mathrm{m}$ and radius
$75~\mathrm{nm}$, where odorant receptors are located
\cite{Kleene_Review2008}.
Following odorant binding (Fig.~\ref{FigureJR_1}A),
cyclic nucleotide-gated (CNG) channels open, allowing
$\mathrm{Na}^+$ and $\mathrm{Ca}^{2+}$ influx.
The resulting increase in intracellular calcium activates
calcium-dependent chloride channels (ANO2), which provide
the main amplification of the sensory response
\cite{fain2019sensory,alberts2013essential}.
A remarkable property of olfactory transduction is that
depolarization is predominantly mediated by $\mathrm{Cl}^-$
efflux rather than by $\mathrm{Na}^+$ influx.

As in dendritic spines, the small volume of olfactory cilia
implies that even modest ionic currents can generate
substantial variations in intracellular concentrations.
For example, a monovalent ionic current $I=1~\mathrm{pA}$
entering a compartment of volume $V=1~\mu\mathrm{m}^3$
produces a concentration variation at the rate
\begin{equation}
\frac{dc}{dt}=\frac{I}{FV}
\approx 10^4~\mu\mathrm{M}\,\mathrm{s}^{-1},
\end{equation}
where $F$ is the Faraday constant.
Throughout this section, concentrations are expressed as
molar concentrations, rather than ionic number densities
as in the preceding section. The two conventions are
equivalent through the relation $F=N_Ae$, where $N_A$
is Avogadro's constant.

The capacitive relation introduced in the preceding
section also provides an estimate of the voltage change
associated with uncompensated ionic accumulation:
\begin{equation}
\Delta\Phi=\frac{FV}{C_m A}\Delta c,
\end{equation}
where $A$ is the membrane surface area and $C_m$ is the
specific membrane capacitance.
For a compartment with $V=1~\mu\mathrm{m}^3$,
$A\approx5~\mu\mathrm{m}^2$, and
$C_m=1~\mu\mathrm{F}/\mathrm{cm}^2$, an uncompensated
increase in monovalent ionic concentration of
$\Delta c=1~\mu\mathrm{M}$ would generate a voltage
change of approximately $2~\mathrm{mV}$.
In the absence of compensating currents, an inward
current of $1~\mathrm{pA}$ would therefore produce
a depolarization rate of approximately
$2\times10^4~\mathrm{mV}\,\mathrm{s}^{-1}$.
In physiological conditions, however, charge accumulation
modifies the membrane potential and thereby activates
or modulates compensating ionic currents.

\begin{figure}[htbp!]
\centering
\includegraphics[width=0.8\linewidth]{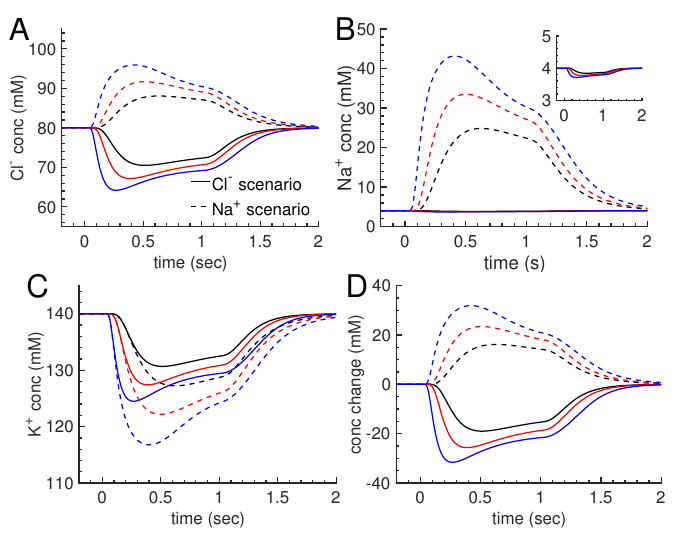}
\caption{\textbf{Ionic concentration dynamics and osmotic
changes in olfactory cilia.}
Solid and dashed lines correspond to amplification mediated
by chloride efflux and sodium influx, respectively.
\textbf{A--C.} Dynamics of spatially averaged ciliary
$\mathrm{Cl}^-$, $\mathrm{Na}^+$ and $\mathrm{K}^+$
concentrations associated with the odorant responses
shown in Fig.~\ref{FigureJR_1}.
The inset in B shows the sodium concentration on an
expanded scale for the chloride scenario.
\textbf{D.} Associated changes in osmotic concentration.}
\label{FigureJR_2}
\end{figure}

Electrodiffusion modeling reveals that the choice of
the ionic species carrying the transduction current,
$\mathrm{Cl}^-$ efflux or $\mathrm{Na}^+$ influx,
critically determines the resulting concentration dynamics {\cite{ReisertReingruber2019}}.
Although both scenarios can generate similar electrical
responses (Fig.~\ref{FigureJR_1}B--D), their effects on
intracellular ionic concentrations differ substantially
(Fig.~\ref{FigureJR_2}A--C).

When amplification is mediated by chloride efflux,
ciliary chloride and potassium concentrations decrease,
whereas the sodium concentration remains approximately
constant. In contrast, amplification mediated by sodium
influx leads to substantial sodium accumulation,
accompanied by an increase in chloride concentration
and a decrease in potassium concentration.
The resulting sodium accumulation can compromise calcium
extrusion through the NCKX4 exchanger, potentially
generating bistable responses.
Furthermore, the associated changes in osmotic concentration
could compromise the structural stability of the cilium
(Fig.~\ref{FigureJR_2}D). Thus, the identity of the ionic species carrying the
amplification current has important consequences that cannot be inferred from voltage recordings alone.
\subsection{Spatial electrodiffusion model of olfactory cilia}
The initial steps of olfactory signal transduction occur
within the cilia \cite{Reisert_Review2005,Kleene_Review2008,
SchildRestrepo_Review_1998}. Activation of odorant receptors initiates a G protein-coupled
signaling cascade that increases the concentration of cyclic adenosine monophosphate (cAMP), leading to the opening
of CNG channels. Calcium influx through these channels subsequently activates ANO2 channels, thereby amplifying the
electrical response. During response termination, cAMP is degraded by
phosphodiesterases, whereas calcium is extruded by
$\mathrm{Na}^+/\mathrm{K}^+/\mathrm{Ca}^{2+}$ exchangers
(NCKX4)
\cite{StephanReisertetal_NCKX4_NatNeurosc2011}.
These processes lead to the progressive closure of
CNG and ANO2 channels.\\
\textbf{Geometry and ionic transport.}
A cilium is modeled as a cylinder of length
$L_{\mathrm{ci}}$, radius $R_{\mathrm{ci}}$,
cross-sectional area $S_{\mathrm{ci}}=\pi R_{\mathrm{ci}}^2$,
lateral membrane area
$A_{\mathrm{ci}}=2\pi R_{\mathrm{ci}}L_{\mathrm{ci}}$,
and volume
$V_{\mathrm{ci}}=S_{\mathrm{ci}}L_{\mathrm{ci}}$.
Because the cilium is slender
($R_{\mathrm{ci}}\ll L_{\mathrm{ci}}$), the ionic concentrations and electrical potential are approximately uniform across each
cross-section. The spatial dependence is therefore reduced to the
dimensionless longitudinal coordinate
\begin{equation}
\xi=\frac{x}{L_{\mathrm{ci}}}\in[0,1],
\end{equation}
where $\xi=0$ corresponds to the ciliary tip and
$\xi=1$ to the base connecting the cilium to the
dendritic knob. As in the preceding section, we use {the dimensional
electrical potential $\Phi$} and introduce the dimensionless one
\begin{equation}
\phi=\gamma\Phi,
\qquad
\gamma=\frac{e}{k_BT}=\frac{F}{RT},
\end{equation}
where $\gamma^{-1}$ is the thermal voltage
(approximately $25~\mathrm{mV}$ at $T=293~\mathrm{K}$).
Here, $R$ is the molar gas constant.
There are four mobile ionic species,
$s\in\{\mathrm{Na},\mathrm{K},\mathrm{Ca},\mathrm{Cl}\}$,
with valences $z_s$, diffusion coefficients $D_s$,
and ciliary concentrations $c_{s,\mathrm{ci}}(\xi,t)$.
Negatively charged organic anions are immobile and therefore do not contribute to ionic transport. The longitudinal
molar flux density $J_{s,\mathrm{ci}}$ is positive from the ciliary tip
toward the base, and $J_{s,\mathrm{ci},\mathrm{mu}}$ is the transmembrane molar flux density, positive from the cilium toward the surrounding mucus. Both quantities have units of amount of substance per unit area and time.
To express ionic transport directly in terms of concentration variations, we introduce the
volume-normalized fluxes
\begin{align}
j_{s,\mathrm{ci},\mathrm{mu}}
&=
\frac{2}{R_{\mathrm{ci}}}
J_{s,\mathrm{ci},\mathrm{mu}},
\\[2mm]
j_{s,\mathrm{ci}}
&=
\frac{J_{s,\mathrm{ci}}}{L_{\mathrm{ci}}}
= -\nu_{s,\mathrm{ci}}
\left(
\partial_\xi c_{s,\mathrm{ci}}
+z_s c_{s,\mathrm{ci}}\partial_\xi\phi_{\mathrm{ci}}
\right), \label{redefinedFluxesp}
\end{align}
where $ \nu_{s,\mathrm{ci}}=\frac{D_s}{L_{\mathrm{ci}}^2}$ is the characteristic longitudinal diffusion rate. Both normalized fluxes have units of concentration per unit time.
The first relation in Eq.~(\ref{redefinedFluxesp})
accounts for the surface-to-volume ratio of the cilium, whereas the second follows directly from the one-dimensional Nernst--Planck equation.\\
The associated longitudinal electrical current and membrane current per unit dimensionless coordinate are, respectively,
\begin{align}
I_{s,\mathrm{ci}}
&=
z_s F V_{\mathrm{ci}}j_{s,\mathrm{ci}},
\\
I_{s,\mathrm{ci},\mathrm{mu}}
&=
z_s F V_{\mathrm{ci}}
j_{s,\mathrm{ci},\mathrm{mu}}.
\end{align}
The total membrane current carried by species $s$
is obtained by integrating $I_{s,\mathrm{ci},\mathrm{mu}}$ over $\xi\in[0,1]$. For a ciliary volume of approximately
$0.5~\mu\mathrm{m}^3$, we have $FV_{\mathrm{ci}}\approx
0.05~\mathrm{pA}\,\mathrm{s}/\mathrm{mM}$.
Thus, a monovalent current of $1~\mathrm{pA}$
corresponds to a volume-averaged concentration
variation of approximately $20~\mathrm{mM}/\mathrm{s}$.
A current of $100~\mathrm{pA}$ sustained for
$1~\mathrm{ms}$ can therefore modify the
concentration by approximately $2~\mathrm{mM}$. Conservation of each ionic species yields
\cite{BookJackNobleTsien}
\begin{equation}
\partial_t c_{s,\mathrm{ci}}
=
-\partial_\xi j_{s,\mathrm{ci}}
-j_{s,\mathrm{ci},\mathrm{mu}}.
\label{eqForConcCi}
\end{equation}
Slow calcium buffering is neglected in this model.
The mucus is treated as a large extracellular
reservoir, whose ionic concentrations
$c_{s,\mathrm{mu}}$ remain constant during an
individual odorant response.
Its electrical potential is taken as the reference,
$\Phi_{\mathrm{mu}}=0$, so that
$\phi_{\mathrm{ci}}$ represents the dimensionless
ciliary membrane potential \cite{ReisertReingruber2019}.\\
\textbf{Reduction of the Poisson equation to a
capacitive description.}
In principle, the electrical potential is determined
self-consistently by the Poisson equation.
However, as in the reduced model of dendritic spines,
the small membrane capacitance and the separation
between charge relaxation and ionic redistribution
timescales motivate a capacitive approximation.\\
This approximation is particularly appropriate for
slender compartments when the Debye length is small
relative to the ciliary radius and the dynamics of
interest are slow compared with charge relaxation
{\cite{QianSejnowski_DendriteModel_1989,Morietal_EpahapticConductionElectrodiffusion_PNAS2008,Halnes2013,GardnerEtal_2015,Podsetal_PNP_BJ2013,Sejnowskietal_NodeRanvier_BJ2008}}.
Using the total ciliary membrane capacitance  $C_{\mathrm{ci}}=C_m A_{\mathrm{ci}}$  with
$C_m=10^{-5}~\mathrm{nF}/\mu\mathrm{m}^2$, 
{charge conservation gives}
\begin{align}
\partial_t\phi_{\mathrm{ci}} =
\frac{\gamma}{C_{\mathrm{ci}}}
\sum_s
\left(
-\partial_\xi I_{s,\mathrm{ci}}
-I_{s,\mathrm{ci},\mathrm{mu}}
\right)=
\frac{\gamma F V_{\mathrm{ci}}}{C_{\mathrm{ci}}}
\sum_s z_s\partial_t c_{s,\mathrm{ci}}.
\label{eqForPotentialCiliaFlux}
\end{align}
The initial concentrations and membrane potential
must satisfy the capacitive charge relation, including
the contribution of immobile intracellular charges. Unlike the classical cable equation
\cite{BookKeenerSneyd}, Eq.~(\ref{eqForPotentialCiliaFlux})
retains the coupling between ionic concentrations
and electrical potential. In particular, longitudinal electrical currents contain contributions from both ionic concentration gradients and electromigration.\\
\textbf{Electrical coupling to the cell body.}
The cell body is modeled as a well-mixed electrical
compartment connected to $N_{\mathrm{ci}}$ identical
cilia.
Neglecting action potential generation in the cell body,
its dimensionless membrane potential
$\phi_{\mathrm{cb}}(t)$ satisfies
\begin{equation}
\partial_t\phi_{\mathrm{cb}}
=
\frac{\gamma N_{\mathrm{ci}}}{C_{\mathrm{cb}}}
\sum_s I_{s,\mathrm{ci},\mathrm{cb}}
-
\frac{g_{\mathrm{cb}}^{\mathrm{leak}}}
{C_{\mathrm{cb}}}
\left(
\phi_{\mathrm{cb}}-\phi_{\mathrm{cb}}^{\mathrm{leak}}
\right),
\label{eqCellBodyPotLeak}
\end{equation}
where $C_{\mathrm{cb}}$ is the total cell body
capacitance, $g_{\mathrm{cb}}^{\mathrm{leak}}$ is
the leak conductance, and
$\phi_{\mathrm{cb}}^{\mathrm{leak}}$ is the
dimensionless leak reversal potential.
 The current carried by ionic species $s$ from
one cilium toward the cell body is
\begin{equation}
I_{s,\mathrm{ci},\mathrm{cb}}(t)
=
I_{s,\mathrm{ci}}(1,t)
=
z_sFV_{\mathrm{ci}}j_{s,\mathrm{ci}}(1,t).
\end{equation}
The corresponding ionic fluxes at the ciliary base
are specified below.
\subsubsection{Membrane transport: channels and exchangers}
Ionic exchange between the cilium and the mucus is
mediated by CNG channels, ANO2 channels and NCKX4
exchangers. The total volume-normalized membrane flux of ionic
species $s$ is decomposed as
\begin{equation}
j_{s,\mathrm{ci},\mathrm{mu}}
=
j_{s,\mathrm{ci},\mathrm{mu}}^{\mathrm{CNG}}
+
j_{s,\mathrm{ci},\mathrm{mu}}^{\mathrm{ANO2}}
+
\zeta_{s,\mathrm{NCKX}}
j_{\mathrm{ci},\mathrm{mu}}^{\mathrm{NCKX}},
\end{equation}
where $\zeta_{s,\mathrm{NCKX}}$ denotes the
stoichiometric coefficient of species $s$ in the
exchanger cycle.

\medskip
\noindent
\textbf{Channel-mediated ionic fluxes.}
To describe ionic transport through membrane channels,
we use a constant-field approximation of the
Nernst--Planck equation
\cite{BookKeenerSneyd,Lindemann_BJ2001,
Doughertyetal_PNAS2005}.
For a channel type $\mathrm{ch}$, the corresponding
Goldman--Hodgkin--Katz (GHK) flux can be expressed
in the symmetric form
\begin{align}
j_{s,\mathrm{ci},\mathrm{mu}}^{\mathrm{ch}}
&=
p_{\mathrm{ch}}\nu_{s,\mathrm{ch}}
\mathcal{G}(z_s\phi_{\mathrm{ci}})
\nonumber\\
&\quad\times
\left(
c_{s,\mathrm{ci}}e^{z_s\phi_{\mathrm{ci}}/2}
-
c_{s,\mathrm{mu}}e^{-z_s\phi_{\mathrm{ci}}/2}
\right),
\label{GHKcurrent}
\end{align}
where $p_{\mathrm{ch}}(\xi,t)$ is the channel open
probability, $\nu_{s,\mathrm{ch}}$ is an effective
transport rate, and
\begin{equation}
\mathcal{G}(a)=\frac{a}{2\sinh(a/2)},
\qquad
\mathcal{G}(0)=1.
\end{equation}
The approximation used in the present model is
$\mathcal{G}(a)\approx
\exp\left(-\frac{a^2}{24}\right),$
which follows from the expansion of the GHK
prefactor around $a=0$.
The effective transport rate $\nu_{s,\mathrm{ch}}$
depends on channel density, single-channel permeability
and the ciliary surface-to-volume ratio.
For a fixed channel density, it therefore scales
as $R_{\mathrm{ci}}^{-1}$. Factoring out the extracellular concentration in
Eq.~(\ref{GHKcurrent}) yields
\begin{align}
j_{s,\mathrm{ci},\mathrm{mu}}^{\mathrm{ch}}
&=
-p_{\mathrm{ch}}\nu_{s,\mathrm{ch}}
\mathcal{G}(z_s\phi_{\mathrm{ci}})
c_{s,\mathrm{mu}}e^{-z_s\phi_{\mathrm{ci}}/2}
\nonumber\\
&\quad\times
\left(
1-\frac{c_{s,\mathrm{ci}}}{c_{s,\mathrm{mu}}}
e^{z_s\phi_{\mathrm{ci}}}
\right).
\label{GHKcurrentNernst2}
\end{align}
This expression highlights an important difference
between sodium and chloride-mediated amplification.
When
\[
\frac{c_{\mathrm{Na},\mathrm{ci}}}
{c_{\mathrm{Na},\mathrm{mu}}}
e^{\phi_{\mathrm{ci}}}\ll1,
\]
sodium influx is approximately proportional to the
mucosal sodium concentration.
Consequently, variations in extracellular sodium
concentration can directly affect the amplitude
of the sensory response.\\
\textbf{Calcium-activated chloride channels.}
The open probability of ANO2 channels is modeled
by a Hill function of the ciliary calcium concentration
\cite{KleeneeGestland_ChlorideConductanceFrog_JNsc1991,
Reisertetal_ClCurrent_JGenPhys2003}:
\begin{equation}
p_{\mathrm{ANO2}}
=
\frac{c_{\mathrm{Ca},\mathrm{ci}}^{h_{\mathrm{ANO2}}}}
{c_{\mathrm{Ca},\mathrm{ci}}^{h_{\mathrm{ANO2}}}
+K_{\mathrm{ANO2}}^{h_{\mathrm{ANO2}}}},
\label{eqAno2Prob}
\end{equation}
where $K_{\mathrm{ANO2}}\approx1.8~\mu\mathrm{M}$
is the half-activation concentration and
$h_{\mathrm{ANO2}}\approx2.3$ is the Hill coefficient
\cite{Reisertetal_ClCurrent_JGenPhys2003}.

\medskip
\noindent
\textbf{Cyclic nucleotide-gated channels.}
The open probability of CNG channels depends on
the local cAMP concentration
$c_{\mathrm{cAMP},\mathrm{ci}}(\xi,t)$
\cite{NakamuraGold_CNG_Nature1987,
FiresteinZufallShepherd_CNG_JNsc1991}:
\begin{equation}
p_{\mathrm{CNG}}
=
\frac{c_{\mathrm{cAMP},\mathrm{ci}}^{h_{\mathrm{CNG}}}}
{c_{\mathrm{cAMP},\mathrm{ci}}^{h_{\mathrm{CNG}}}
+K_{\mathrm{CNG}}^{h_{\mathrm{CNG}}}}.
\end{equation}
CNG channels are desensitized by calcium-dependent
feedback mediated by calmodulin
\cite{ChenYau_CNG_Nature1994,
BradleyEtal_CNG_Science2001}.
This feedback is incorporated through a
calcium-dependent half-activation concentration:
\begin{equation}
K_{\mathrm{CNG}}
=
K_{\mathrm{CNG}}^{\min}
\left(
1+
f_{\mathrm{CNG}}^{\mathrm{Ca}}
\frac{c_{\mathrm{Ca},\mathrm{ci}}}
{c_{\mathrm{Ca},\mathrm{ci}}
+K_{\mathrm{CNG}}^{\mathrm{Ca}}}
\right),
\end{equation}
where $K_{\mathrm{CNG}}^{\min}$ is the
half-activation concentration in the absence
of calcium-dependent feedback,
$f_{\mathrm{CNG}}^{\mathrm{Ca}}$ determines
the maximum relative increase in this concentration,
and $K_{\mathrm{CNG}}^{\mathrm{Ca}}$ characterizes
the calcium sensitivity of the feedback.\\
\textbf{Electrogenic calcium extrusion through NCKX4.}
The NCKX4 exchanger transports four sodium ions
into the cilium in exchange for one potassium
ion and one calcium ion.
With the outward flux convention, its stoichiometric
coefficients are
\begin{equation}
\zeta_{\mathrm{Na},\mathrm{NCKX}}=-4,
\qquad
\zeta_{\mathrm{Ca},\mathrm{NCKX}}=1,
\qquad
\zeta_{\mathrm{K},\mathrm{NCKX}}=1,
\qquad
\zeta_{\mathrm{Cl},\mathrm{NCKX}}=0.
\end{equation}
The net outward charge transferred per forward
exchange cycle, in units of the elementary charge, is
\begin{equation}
r=\sum_s z_s\zeta_{s,\mathrm{NCKX}}=-1.
\end{equation}
Following generalized models of sodium--calcium
exchange
\cite{Lindemann_BJ2001,DiFrancescoNoble_1985,
Mullins_NaCaTransport_1977},
the exchanger cycle flux is modeled as
\begin{equation}
j_{\mathrm{ci},\mathrm{mu}}^{\mathrm{NCKX}}
=
\nu_{\mathrm{NCKX}}
\frac{
c_{\mathrm{Ca},\mathrm{ci}}
c_{\mathrm{Na},\mathrm{mu}}^4
c_{\mathrm{K},\mathrm{ci}}
e^{r\phi_{\mathrm{ci}}/2}
-
c_{\mathrm{Ca},\mathrm{mu}}
c_{\mathrm{Na},\mathrm{ci}}^4
c_{\mathrm{K},\mathrm{mu}}
e^{-r\phi_{\mathrm{ci}}/2}
}{
(c_{\mathrm{Ca},\mathrm{ci}}+K_{\mathrm{NCKX}})
c_{\mathrm{Na},\mathrm{mu}}^4
c_{\mathrm{K},\mathrm{ci}}
+
(c_{\mathrm{Ca},\mathrm{mu}}+K_{\mathrm{NCKX}})
c_{\mathrm{Na},\mathrm{ci}}^4
c_{\mathrm{K},\mathrm{mu}}
},
\label{exchangerFlux}
\end{equation}
where $\nu_{\mathrm{NCKX}}$ is a characteristic
volume-normalized exchange rate, with units of
concentration per unit time, and
$K_{\mathrm{NCKX}}$ is a calcium concentration
parameter controlling exchanger saturation.
The associated electrical current is
\begin{align}
I_{\mathrm{ci},\mathrm{mu}}^{\mathrm{NCKX}}
&=
FV_{\mathrm{ci}}
\sum_s z_s\zeta_{s,\mathrm{NCKX}}
j_{\mathrm{ci},\mathrm{mu}}^{\mathrm{NCKX}}
\nonumber\\
&=
rFV_{\mathrm{ci}}
j_{\mathrm{ci},\mathrm{mu}}^{\mathrm{NCKX}}.
\end{align}
Thus, forward calcium extrusion generates an
inward electrical current.
To characterize the thermodynamic equilibrium
of the exchanger, we introduce the dimensionless
Nernst potential of ionic species $s$,
\begin{equation}
\phi_s^{\mathrm{N}}
=
\frac{1}{z_s}
\ln\left(
\frac{c_{s,\mathrm{mu}}}{c_{s,\mathrm{ci}}}
\right).
\end{equation}
The free energy change associated with a forward
exchange cycle is
\begin{equation}
\Delta G_{\mathrm{NCKX}}
=
RT\sum_s z_s\zeta_{s,\mathrm{NCKX}}
\left(
\phi_s^{\mathrm{N}}-\phi_{\mathrm{ci}}
\right).
\end{equation}
At equilibrium, $\Delta G_{\mathrm{NCKX}}=0$,
and the exchanger flux vanishes.
The corresponding calcium concentration ratio is
\begin{equation}
\frac{c_{\mathrm{Ca},\mathrm{ci}}}
{c_{\mathrm{Ca},\mathrm{mu}}}
=
\left(
\frac{c_{\mathrm{Na},\mathrm{ci}}}
{c_{\mathrm{Na},\mathrm{mu}}}
\right)^4
\frac{c_{\mathrm{K},\mathrm{mu}}}
{c_{\mathrm{K},\mathrm{ci}}}
e^{-r\phi_{\mathrm{ci}}}.
\label{exchangerCaReduction}
\end{equation}
For representative resting concentrations
$c_{\mathrm{Na},\mathrm{mu}}=140~\mathrm{mM}$,
$c_{\mathrm{Na},\mathrm{ci}}=4~\mathrm{mM}$,
$c_{\mathrm{K},\mathrm{mu}}=5~\mathrm{mM}$,
$c_{\mathrm{K},\mathrm{ci}}=140~\mathrm{mM}$,
and $\phi_{\mathrm{ci}}=-2.4$, the equilibrium
calcium concentration ratio is of order $10^{-9}$.
For an extracellular calcium concentration of
$2~\mathrm{mM}$, this corresponds to an exchanger
equilibrium concentration far below the nanomolar
range. This value represents a thermodynamic limit rather
than the physiological resting calcium concentration,
which also depends on calcium influx, buffering
and other transport mechanisms.
When the exchanger operates sufficiently far from
its reversal condition and the reverse exchange
term is negligible, Eq.~(\ref{exchangerFlux})
reduces to a Michaelis--Menten-type expression:
\begin{equation}
j_{\mathrm{ci},\mathrm{mu}}^{\mathrm{NCKX}}
\approx
\nu_{\mathrm{NCKX}}
e^{r\phi_{\mathrm{ci}}/2}
\frac{c_{\mathrm{Ca},\mathrm{ci}}}
{K_{\mathrm{NCKX}}+c_{\mathrm{Ca},\mathrm{ci}}}.
\end{equation}
An important consequence of
Eq.~(\ref{exchangerCaReduction}) is the strong
dependence of calcium extrusion on intracellular
sodium concentration.
Sodium accumulation can substantially modify the
thermodynamic driving force of the exchanger and
thereby compromise calcium removal and sensory
response termination.
\subsubsection{Coupling electrodiffusion to the biochemical
transduction cascade}
The electrodiffusion equations are coupled to a
reduced biochemical model describing odorant
receptor activation, G protein signaling,
adenylyl cyclase activation, cAMP production,
and calcium-dependent feedback
\cite{DePaloetal_BJ2012,Reidletal_CaOsc_BJ2006,
Doughertyetal_PNAS2005}. We model here the local
odorant concentration $c_{\mathrm{od}}(\xi,t)$,  the activated fractions of odorant receptors, G proteins and adenylyl cyclase,  $q_{\mathrm{OR}}$, $q_{\mathrm{G}}$, and $q_{\mathrm{AC}}$ respectively: because odorant receptor activation occurs on submillisecond timescales
\cite{BhandawatReisertYau_Science2005},
the activated receptor fraction is approximated
by a quasi-steady Hill function:
\begin{equation}
q_{\mathrm{OR}}
=
\frac{c_{\mathrm{od}}^{h_{\mathrm{od}}}}
{c_{\mathrm{od}}^{h_{\mathrm{od}}}
+K_{\mathrm{od}}^{h_{\mathrm{od}}}},
\end{equation}
where $K_{\mathrm{od}}$ and $h_{\mathrm{od}}$
are the half-activation concentration and Hill
coefficient, respectively. The activated fractions of G proteins and adenylyl cyclase evolve according to
\begin{align}
\partial_t q_{\mathrm{G}}
&=
\beta_{\mathrm{G}}
\left[
(1-q_{\mathrm{G}})
\frac{q_{\mathrm{OR}}}{K_{\mathrm{OR}}}
-q_{\mathrm{G}}
\right],
\\[2mm]
\partial_t q_{\mathrm{AC}}
&=
\beta_{\mathrm{AC}}
\left[
(1-q_{\mathrm{AC}})
\frac{q_{\mathrm{G}}}{K_{\mathrm{G}}}
-q_{\mathrm{AC}}
\right],
\end{align}
where $\beta_{\mathrm{G}}$ and $\beta_{\mathrm{AC}}$
are characteristic kinetic rates, whereas
$K_{\mathrm{OR}}$ and $K_{\mathrm{G}}$ are
dimensionless activation parameters.
For fixed upstream activation, the corresponding
steady-state fractions are
\begin{equation}
q_{\mathrm{G}}^{\mathrm{ss}}
=
\frac{q_{\mathrm{OR}}}{q_{\mathrm{OR}}+K_{\mathrm{OR}}},
\qquad
q_{\mathrm{AC}}^{\mathrm{ss}}
=
\frac{q_{\mathrm{G}}}{q_{\mathrm{G}}+K_{\mathrm{G}}}.
\end{equation}
Activated adenylyl cyclase drives cAMP production,
which is modulated by intracellular calcium through
calcium/calmodulin-dependent kinase (CaMK) feedback.
The cAMP concentration satisfies the
reaction--diffusion equation
\begin{align}
d c_{\mathrm{cAMP},\mathrm{ci}}/dt
&=
-\partial_\xi j_{\mathrm{cAMP},\mathrm{ci}}
+
q_{\mathrm{AC}}
\frac{\alpha_{\mathrm{cAMP}}^{\max}}
{1+f_{\mathrm{CaMK}}}
-\beta_{\mathrm{cAMP}}
c_{\mathrm{cAMP},\mathrm{ci}},
\label{eqcAMP}
\end{align}
where $\alpha_{\mathrm{cAMP}}^{\max}$ is the
maximum cAMP production rate,
$\beta_{\mathrm{cAMP}}$ is its degradation rate,
and $f_{\mathrm{CaMK}}$ is a dimensionless
inhibitory feedback variable.
The longitudinal cAMP flux is modeled as purely
diffusive:
\begin{equation}
j_{\mathrm{cAMP},\mathrm{ci}}
=
-\nu_{\mathrm{cAMP},\mathrm{ci}}
\partial_\xi c_{\mathrm{cAMP},\mathrm{ci}},
\qquad
\nu_{\mathrm{cAMP},\mathrm{ci}}
=
\frac{D_{\mathrm{cAMP}}}{L_{\mathrm{ci}}^2}.
\end{equation}
The calcium-dependent inhibitory feedback evolves
according to
\begin{equation}
df_{\mathrm{CaMK}}/dt
=
\beta_{\mathrm{CaMK}}
\left[
\frac{f_{\mathrm{CaMK}}^{\max}}
{1+
\left(
\frac{K_{\mathrm{CaMK}}}
{c_{\mathrm{Ca},\mathrm{ci}}}
\right)^{h_{\mathrm{CaMK}}}}
-f_{\mathrm{CaMK}}
\right],
\end{equation}
where $\beta_{\mathrm{CaMK}}$ is the characteristic
feedback rate, $f_{\mathrm{CaMK}}^{\max}$ is the
maximum feedback amplitude, $K_{\mathrm{CaMK}}$
is the half-activation calcium concentration,
and $h_{\mathrm{CaMK}}$ is the Hill coefficient.
The biochemical cascade thus controls membrane
ionic fluxes through the activation of CNG and
ANO2 channels, whereas electrodiffusion regulates
the local calcium concentration and therefore
the biochemical feedback mechanisms.
This bidirectional coupling is essential for
describing the amplification, adaptation and
termination of the sensory response.
\subsubsection{Boundary conditions and coupling to the
dendritic compartment}
The ciliary tip at $\xi=0$ is sealed, imposing
reflecting boundary conditions for all mobile
ionic species:
\begin{equation}
j_{s,\mathrm{ci}}(0,t)=0.
\end{equation}
At the ciliary base ($\xi=1$), ions are exchanged
with the dendritic knob and ultimately with the
cell body. Rather than resolving electrodiffusion explicitly
within these compartments, we impose effective
flux boundary conditions:
\begin{equation}
j_{s,\mathrm{ci}}(1,t)
=
j_{s,\mathrm{ci},\mathrm{cb}}(t),
\end{equation}
where the exchange flux depends on the
concentration and electrical potential differences
between the ciliary base and the cell body.
Approximating the connecting dendrite as a
cylinder with radially uniform concentrations
and a linear longitudinal voltage profile,
the exchange flux is described by a
GHK-type expression \cite{BookKeenerSneyd}:
\begin{align}
j_{s,\mathrm{ci},\mathrm{cb}}=
\alpha_{\mathrm{ci},\mathrm{cb}}
\nu_{s,\mathrm{ci}}
\mathcal{G}(z_s\Delta\phi_{\mathrm{ci},\mathrm{cb}})
\left[
c_{s,\mathrm{ci}}(1,t)
e^{z_s\Delta\phi_{\mathrm{ci},\mathrm{cb}}/2}
-
c_{s,\mathrm{cb}}
e^{-z_s\Delta\phi_{\mathrm{ci},\mathrm{cb}}/2}
\right],
\label{GHKfluxCiCb}
\end{align}
where
$\Delta\phi_{\mathrm{ci},\mathrm{cb}}
= \phi_{\mathrm{ci}}(1,t)-\phi_{\mathrm{cb}}(t)$
is the dimensionless axial potential difference
between the ciliary base and the cell body,
and $c_{s,\mathrm{cb}}$ is the corresponding
cell body ionic concentration. As for the membrane channel fluxes, the function $\mathcal{G}$ is approximated by
$\mathcal{G}(a)\approx\exp(-a^2/24)$ in the
present model. The associated charge flux, expressed in units
of dimensionless voltage per unit time, is
\begin{equation}
j_{\mathrm{ci},\mathrm{cb}}^\phi
=
\frac{\gamma FV_{\mathrm{ci}}}{C_{\mathrm{ci}}}
\sum_s z_s j_{s,\mathrm{ci},\mathrm{cb}}.
\end{equation}
The dimensionless parameter
$\alpha_{\mathrm{ci},\mathrm{cb}}$ accounts for
the geometric constraints on ionic exchange
between the cilia and the cell body.
Interestingly, by equating the
longitudinal transport capacity of the dendrite
to that of the $N_{\mathrm{ci}}$ cilia
{\cite{ReisertReingruber2019}}, we obtain the relation
\begin{equation}
\alpha_{\mathrm{ci},\mathrm{cb}}
=
\frac{1}{N_{\mathrm{ci}}}
\left(
\frac{R_{\mathrm{dend}}}{R_{\mathrm{ci}}}
\right)^2
\frac{L_{\mathrm{ci}}}{L_{\mathrm{dend}}},
\label{eqForAlphaCiCb}
\end{equation}
where $R_{\mathrm{dend}}$ and $L_{\mathrm{dend}}$
are the radius and length of the connecting
dendritic compartment.
As in the preceding model of dendritic spines,
ionic exchange is enhanced by a large
cross-sectional area and restricted by a long
or narrow connecting passage.
For representative parameters
$N_{\mathrm{ci}}\sim15$,
$R_{\mathrm{dend}}/R_{\mathrm{ci}}\sim10$,
and $L_{\mathrm{ci}}/L_{\mathrm{dend}}\sim1$,
we obtain $\alpha_{\mathrm{ci},\mathrm{cb}}\sim7$
\cite{MorrisonConstanzo_Review1992}.
\subsection{Physiological consequences of electrodiffusion
in olfactory cilia}
The coupled electrodiffusion and biochemical model
reveals that similar electrical responses can emerge
from fundamentally different ionic dynamics.
In particular, amplification mediated by chloride
efflux avoids the substantial sodium accumulation
associated with amplification mediated by sodium
influx. This difference has consequences for
calcium extrusion through NCKX4 exchangers,
osmotic regulation, and the termination of the
sensory response. The physiological advantage of chloride-mediated
amplification therefore extends beyond the
generation of a depolarizing current: it also
contributes to maintaining the ionic conditions
required for reliable sensory transduction.\\
The olfactory cilium and the dendritic spine
illustrate two complementary consequences of
electrodiffusion in confined cellular compartments.
In dendritic spines, ionic accumulation modifies
the electrical resistance of the connection
to the parent dendrite, generating an
activity-dependent electrical filter.
In olfactory cilia, the identity of the ionic
species carrying the amplification current
determines the evolution of ionic concentrations
and thereby the stability of the transduction
cascade. In both systems, local geometry, ionic transport,
and electrical potential cannot be treated as
independent variables. Their dynamical coupling is an essential component
of the physiological function of cellular nanodomains.

\section{Ionic and voltage regulation between neuronal and astrocytic nanodomains}
In the previous section, we presented model of flux regulation inside a cell, here we shall introduce a coarse-grained model to study concentration nanodomain regulated between 2 cells astrocyte and neurons. We recall that astrocytic cell are surrounding neurons and are actively participating in neural processing through their fine-scale processes involved in regulating ionic dynamics (Fig. \ref{fig:astrocyte_nanodomains}) \cite{rouach2018dynamics,tyurikova2025astrocyte,breslin2018potassium,Rusakov3,savchenko2018astrocytes,VerkhratskyNedergaard2018}. Astrocytes exhibit spatially restricted calcium fluctuations, particularly within their fine peripheral processes \cite{armbruster2022neuronal}. However the local voltage and concentration dynamics in a local domain that account for extracellular space-astrocyte and neurons has started to   addressed using biophysical models. These voltage nanodomains are mostly shaped by ion transporter activity in restricted compartment such as synapses that are delimited by both neurons and astrocytes. In this section, we present astrocyte-neuron local nanodomains, the mean field electrodiffusion equation to compute the current exchanges between astrocytes, neurons and the extracellular space (ECS), as illustrated in Fig. \ref{fig:astrocyte_nanodomains} (see nanodomain 1 and 2).
\subsection{{Neuron--glia interactions in confined extracellular and astrocytic domains}} \label{sec:neuroglial_full}
{Voltage dynamics in astrocytes are regulated by several ions, in particular potassium \cite{rouach2018dynamics}. Tri-compartment models account for exchange between neurons, the extracellular space and astrocytes, clarifying how astrocytic Kir4.1 channels contribute to extracellular potassium clearance and neuronal excitability \cite{sibille2015neuroglial,kalia2021ion,tyurikova2025astrocyte} (Fig.~\ref{fig:astrocyte_potassium_cycle}).}
\begin{figure}[H]
\centering
\includegraphics[width=0.85\textwidth]{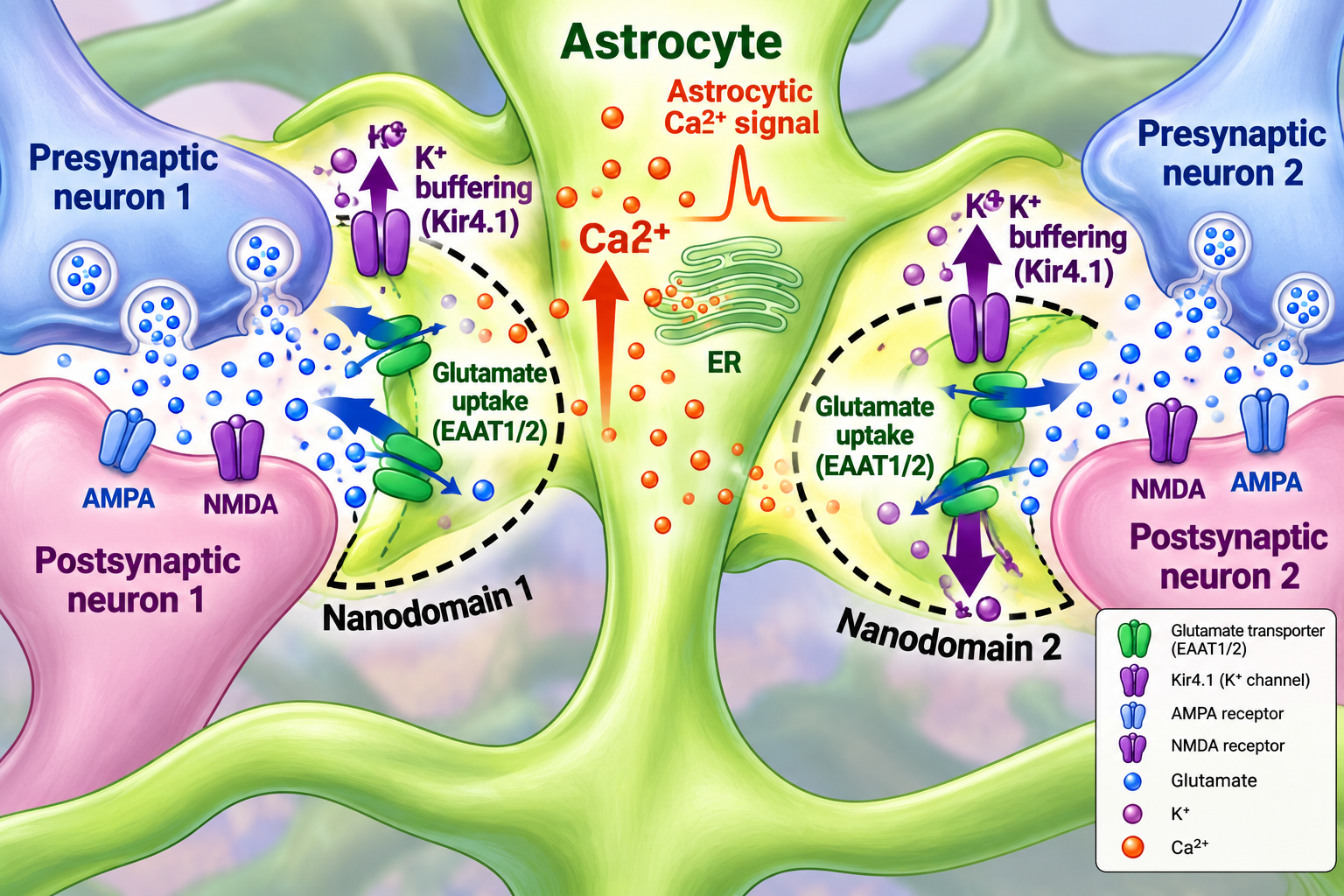}
\caption{ \textbf{Astrocytic nanodomains regulating synaptic ionic fluxes and local electrical signaling.} Schematic representation of two neuronal synapses (left and right) surrounded by fine perisynaptic astrocytic processes (green). Each synapse consists of a presynaptic terminal (blue), releasing glutamate into the synaptic cleft, and a postsynaptic compartment
(pink), containing AMPA and NMDA receptors. The dashed black contours delineate two distinct
astrocyte--synapse interaction domains (nanodomains 1 and 2), where local ionic fluxes,
neurotransmitter clearance, and intracellular signaling are spatially coupled.\\
Following neuronal activation, extracellular potassium ions ($\mathrm{K}^+$, purple) can be taken
up by astrocytic Kir4.1 channels and redistributed through astrocytic processes, contributing to
extracellular potassium homeostasis. Glutamate molecules (blue dots) released from
presynaptic vesicles are removed from the extracellular space by astrocytic glutamate transporters EAAT1/2 (green). Local astrocytic calcium elevations
($\mathrm{Ca}^{2+}$, orange-red) may involve release from endoplasmic reticulum (ER) stores
and contribute to intracellular signaling. The two nanodomains illustrate how neighboring
synapses can generate distinct local ionic microenvironments within the processes of a
single astrocyte. Due to the small compartment volumes, restricted extracellular spaces, and
complex membrane geometry, ionic concentration gradients and transmembrane currents can generate
spatially heterogeneous electrical potentials. These coupling ionic concentrations, membrane
transporters, and voltage dynamics regulate the local neuronal excitability by
astrocytic protrusions.}
\label{fig:astrocyte_nanodomains}
\end{figure}

Perisynaptic astrocytic processes (PAPs) envelop synaptic contacts and exchange ions and neurotransmitters with a restricted extracellular space (ECS). During neuronal activity, potassium released by neurons accumulates transiently in the ECS before being taken up by astrocytic (Kir4.1) channels and Na$^+$/K$^+$-ATPases (NKA), while glutamate clearance by excitatory amino-acid transporters (EAAT) brings sodium into the astrocyte. These fluxes redistribute Na$^+$, K$^+$, Cl$^-$ and Ca$^{2+}$ between three domains and change the membrane voltages, which in turn modify the driving forces of transport. {The spatial extent of the coupled ionic responses remains unclear. Kir4.1 distribution and activity are important determinants of K$^+$ transport \cite{tyurikova2025astrocyte}, but the boundaries of putative local voltage domains have not been established.}\\
This coupling between ionic fluxes can be expressed through the electrodiffusion model and thus the Poisson--Nernst--Planck equations \cite{breslin2018potassium,kalia2021ion}. We  explain here how they can be reduced to a compartmental description that applies to any nanodomain, including the neuron--ECS--astrocyte potassium cycle \cite{sibille2015neuroglial,rouach2018dynamics}, forming ionic nanodomains (Figs.~\ref{fig:astrocyte_nanodomains} and \ref{fig:astrocyte_potassium_cycle}).
\subsubsection{General Poisson--Nernst--Planck equations in the three domains}
\label{sec:ng_pnp}
We define the nanodomain between the neuronal $\Omega_N$ intracellular, extracellular $\Omega_E$ and astrocytic $\Omega_A$  intracellular domains, contains ionic species $s\in\{\mathrm{Na},\mathrm{K},\mathrm{Cl},\mathrm{Ca}\}$ with valence $z_s$, concentration $c_s^\alpha(\mathbf{x},t)$, diffusion coefficient $D_s^\alpha$, and the domain carries an electric potential $\phi_\alpha(\mathbf{x},t)$. For a dilute solution, the electrochemical potential of species $s$ is
\begin{equation}
\mu_s^\alpha=\mu_s^0+RT\ln\!\left(c_s^\alpha/c^0\right)+z_sF\phi_\alpha ,
\label{eq:ng_mu}
\end{equation}
where $R$ is the gas constant, $T$ the absolute temperature and $F$ the Faraday constant. The molar flux $\mathbf{J}_s^\alpha=-(D_s^\alpha c_s^\alpha/RT)\nabla\mu_s^\alpha$ is the Nernst flux
\begin{equation}
\mathbf{J}_s^\alpha=-D_s^\alpha\left[\nabla c_s^\alpha+\frac{z_sF}{RT}\,c_s^\alpha\nabla\phi_\alpha\right],
\label{eq:ng_np}
\end{equation}
which is the sum of the diffusion (concentration gradient) and electromigration in the local field. Mass conservation in each domain reads
\begin{equation}
\frac{\partial c_s^\alpha}{\partial t}+\nabla\cdot\mathbf{J}_s^\alpha=R_s^\alpha,
\qquad \mathbf{x}\in\Omega_\alpha ,
\label{eq:ng_conservation}
\end{equation}
where $R_s^\alpha$ collects volume reactions only (buffering, release from internal stores). Transmembrane transport enters exclusively through the boundary conditions below. The system closes with the Poisson equation
\begin{equation}
-\nabla\cdot\left(\varepsilon_\alpha\nabla\phi_\alpha\right)=F\sum_s z_sc_s^\alpha+\rho_{\mathrm{f}}^\alpha ,
\label{eq:ng_poisson}
\end{equation}
where $\varepsilon_\alpha$ is the permittivity and $\rho_{\mathrm{f}}^\alpha$ the density of immobile charges (protein molecules).
\subsubsection{Membrane interface conditions} 
Neuronal and astrocytic membranes $\partial\Omega_N$ and $\partial\Omega_A$ separate each cell from the ECS. To continue the reduction of a nanodomain into a 3 compartment, we need to also reduce the fluxes. The molar flux density $j_s^{\alpha}$  of species $s$ across its membrane, counted positive from the cell toward the ECS can be written using the continuity condition
\begin{equation}
\mathbf{J}_s^\alpha\cdot\mathbf{n}_\alpha\big|_{\partial\Omega_\alpha}=j_s^{\alpha},
\qquad
\mathbf{J}_s^E\cdot\mathbf{n}_\alpha\big|_{\partial\Omega_\alpha}=j_s^{\alpha},
\qquad \alpha=N,A ,
\label{eq:ng_interface}
\end{equation}
where (N=neurons, A=astrocytes) $\mathbf{n}_\alpha$ is the normal pointing out of cell $\alpha\in\{N,A\}$ and every ion leaving a cell enters the ECS. The membrane voltage and the outward ionic current density are
\begin{equation}
V_\alpha=\phi_\alpha-\phi_E\big|_{\partial\Omega_\alpha},
\qquad
i_{\mathrm{ion}}^{\alpha}=F\sum_s z_s\,j_s^{\alpha}.
\label{eq:ng_vm}
\end{equation}
{The membrane is  modeled as} a thin capacitor of specific capacitance $C_m$ and the jump of the normal displacement across it is fixed by $C_mV_\alpha$, and the total membrane current density is $C_m\,\partial_tV_\alpha+i_{\mathrm{ion}}^\alpha$. The individual fluxes $j_s^\alpha$ are sums over channels, pumps and transporters, $j_s^\alpha=\sum_\kappa j_{s,\kappa}^\alpha$, as specified in Sec.~\ref{sec:ng_transport}.
\subsubsection{Electroneutral limit} 
At physiological ionic concentration, the Debye length is $\lambda_D\approx 0.7$--$1$~nm and the charge-relaxation time $\tau_c=\varepsilon/\sigma$ is below a nanosecond. On length scales $\gg\lambda_D$ and time scales $\gg\tau_c$, {the bulk can  be considered electroneutral, including in the presence of ionic fluxes, provided charge separation remains confined to thin layers}
\begin{equation}
F\sum_s z_sc_s^\alpha+\rho_{\mathrm{f}}^\alpha\simeq0 ,
\label{eq:ng_en}
\end{equation}
and the net charge resides in Debye layers on both sides of the membranes. Poisson's equation can then be replaced by current conservation, $\nabla\cdot\big(F\sum_sz_s\mathbf{J}_s^\alpha\big)=0$ in the bulk, together with the capacitive membrane condition. {For charge-conserving bulk reactions, this Kirchhoff--Nernst--Planck (electroneutral) formulation} {\cite{QianSejnowski_DendriteModel_1989,Halnes2013}} does not imply that $\nabla\phi_\alpha=0$: an electroneutral electrolyte can sustain potential gradients and electrodiffusive currents. Its validity must, however, be reassessed in structures whose smallest dimension approaches a few Debye lengths, {for example in the thinnest extracellular or intracellular passages. Where these scale-separation assumptions fail, the full PNP system (Sec.~\ref{sec:ed_model}) may be needed.}
\begin{figure*}[htbp!]
\centering
\includegraphics[width=0.90\textwidth]{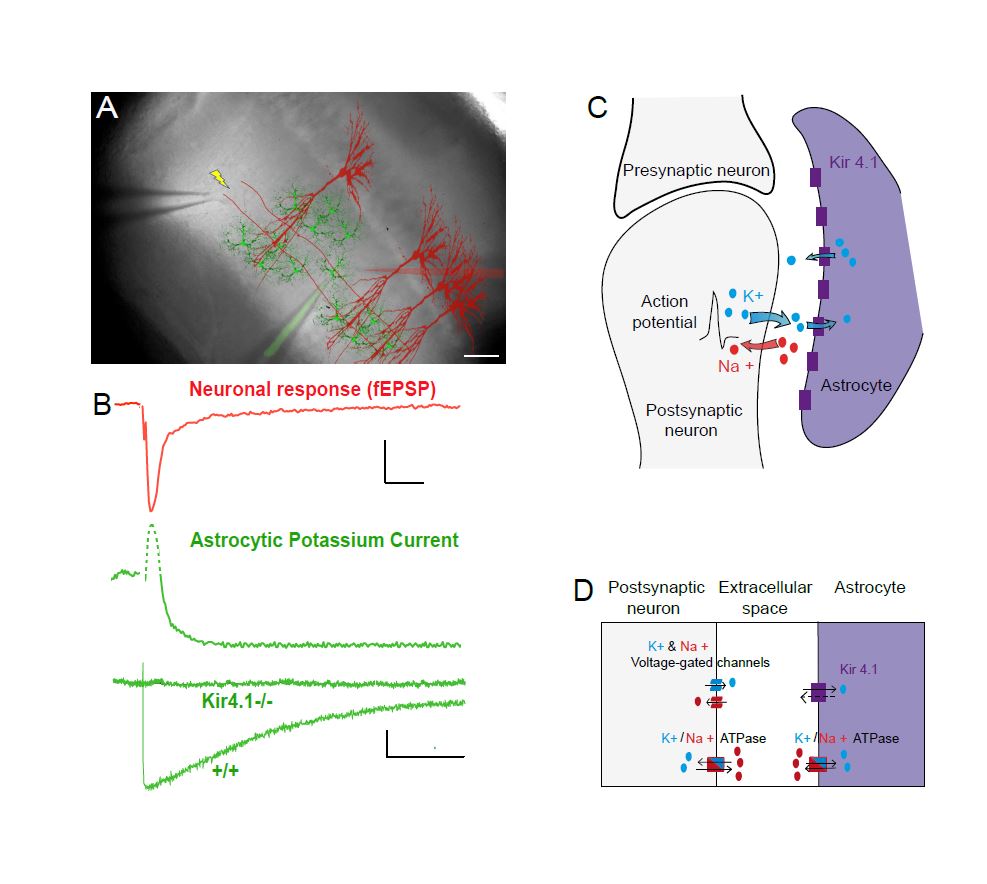}
\caption{
\textbf{Synaptically evoked potassium currents in astrocytes
and a tri-compartment model of potassium cycling between
neurons, extracellular space, and astrocytes.}
\textbf{(A)} Experimental configuration in the hippocampal
CA1 region showing the stimulating electrode (left),
used to activate Schaffer collaterals (SC, red lines;
yellow lightning symbol), the astrocytic patch-clamp
electrode (green) used to record currents from astrocytes
(green), and the extracellular recording electrode (red)
used to measure field excitatory postsynaptic potentials
(fEPSPs) generated by CA1 pyramidal neurons (red).
Scale bar: $50\,\mu\mathrm{m}$.
\textbf{(B)} Upper traces: simultaneous recordings of
neuronal fEPSPs (red) and pharmacologically isolated
astrocytic whole-cell $\mathrm{K}^+$ currents (green)
evoked by SC stimulation. Astrocytic potassium currents
were isolated by subtracting the component insensitive
to kynurenic acid ($5\,\mathrm{mM}$) from the total
current recorded in the presence of picrotoxin
($100\,\mu\mathrm{M}$).
The initial fast outward component (dashed green line)
reflects the fEPSP, whereas the subsequent slow inward
component (solid green line) corresponds to astrocytic
$\mathrm{K}^+$ uptake.
Scale bars: $0.1\,\mathrm{mV}$ for fEPSPs,
$15\,\mathrm{pA}$ for astrocytic currents, and
$25\,\mathrm{ms}$.
Lower traces: pharmacologically isolated astrocytic
$\mathrm{K}^+$ currents recorded in wild-type
($+/+$) and astrocyte-specific conditional
Kir4.1 knockout ($-/-$) mice.
The disappearance of the isolated current in
Kir4.1-deficient astrocytes demonstrates the
essential contribution of Kir4.1 channels to
synaptically evoked astrocytic potassium uptake.
Scale bars: $15\,\mathrm{pA}$ and $2\,\mathrm{s}$.
\textbf{(C)} Schematic representation of the
tri-compartment model describing potassium cycling
between neurons, extracellular space, and astrocytes.
Neuronal electrical activity induces extracellular
$\mathrm{K}^+$ accumulation, followed by potassium
uptake through astrocytic Kir4.1 channels. \textbf{(D)} Reduced representation of ionic exchanges
between a postsynaptic neuron, the restricted
extracellular space, and a neighboring perisynaptic
astrocytic process. The model incorporates neuronal voltage-gated $\mathrm{Na}^+$ and $\mathrm{K}^+$ channels, astrocytic Kir4.1 channels, and
$\mathrm{Na}^+/\mathrm{K}^+$-ATPase pumps in
neuronal and astrocytic membranes. These transport mechanisms regulate local ionic
concentrations and contribute to the maintenance of neuronal excitability and extracellular potassium homeostasis.
}
\label{fig:astrocyte_potassium_cycle}
\end{figure*}
\subsubsection{\texorpdfstring{Membrane transport: Kir4.1, Na$^+$/K$^+$-ATPase and glutamate transporters}{Membrane transport: Kir4.1, Na+/K+-ATPase and glutamate transporters}}
\label{sec:ng_transport}
We summarize here the ionic currents involved in these nanodomains adjacent to astrocyte, neuron and ECS. Currents are counted positive outward and fluxes positive from the cell toward the ECS. For a passive pathway, the Nernst potential of species $s$ across membrane $\alpha$ is
\begin{equation}
E_s^\alpha=\frac{RT}{z_sF}\ln\!\left(\frac{c_s^E}{c_s^\alpha}\right),
\qquad\text{in particular}\qquad
E_K^A=\frac{RT}{F}\ln\!\left(\frac{[\mathrm K]_E}{[\mathrm K]_A}\right).
\label{eq:ng_nernst}
\end{equation}
With $[\mathrm K]_E=2.5$--$3$~mM and $[\mathrm K]_A\approx135$~mM, $E_K^A\approx-102$ to $-106$~mV at $36^\circ$C. Any rise of $[\mathrm K]_E$ shifts $E_K^A$ to less negative values and changes the driving force of all K$^+$ pathways.
\paragraph{Inwardly rectifying Kir4.1 channels.}
Kir4.1 is the dominant K$^+$ conductance of astrocytes and mediates the K$^+$ current, which is abolished in glial conditional Kir4.1 knockout mice \cite{Djukic2007,sibille2015neuroglial}. Its whole-cell current depends on the astrocytic voltage $V_A$, on $E_K^A$, and on the extracellular K$^+$ concentration. Following \cite{sibille2015neuroglial,rouach2018dynamics}, it is written as the product of a driving force, a $\sqrt{[\mathrm K]_E}$ conductance and a Boltzman factor as
\begin{equation}
{\;
I_{\mathrm{Kir}}(V_A,[\mathrm K]_E,[\mathrm K]_A)
=G_{\mathrm{Kir}}\sqrt{\frac{[\mathrm K]_E}{c_0}}\;
\frac{V_A-E_K^A-V_{A1}}
{1+\exp\!\left(\dfrac{V_A-E_K^A-V_{A2}}{V_{A3}}\right)}\;}
\label{eq:ng_kir}
\end{equation}
with $c_0=1$~mM. The three factors have a direct physical meaning:
\begin{enumerate}
\item The \emph{square-root law} $g\propto\sqrt{[\mathrm K]_E}$ is  a specific  dependence of inward rectifier conductance on external K$^+$ \cite{Ransom,Kurachi,Kofuji} obtained by fitting.
\item The \emph{Boltzmann factor} describes the voltage-dependent block of the pore by intracellular  Mg$^{2+}$, which closes the channel when $V_A-E_K^A$ becomes positive \cite{SiegenbeekVanHeukelom1994}.  The gating variable is $V_A-E_K^A$ so that the rectification curve follows $E_K^A$ as $[\mathrm K]_E$ changes.
\item The \emph{driving force} $V_A-E_K^A-V_{A1}$ contains a phenomenological offset $V_{A1}$, obtained, together with $V_{A2}$ and $V_{A3}$, by fitting the measured whole-cell current--voltage relation of astrocytes {\cite{Ransom,sibille2015neuroglial}}.
\end{enumerate}
{Selected parameters reported in the 2015 model are listed in Table~\ref{tab:ng_params}. The phenomenological driving-force offset should be calibrated consistently with the sign convention in Eq.~\eqref{eq:ng_kir}. In particular, if the fitted zero-current voltage is $V_{\mathrm{rev}}^{\mathrm{fit}}$ at a reference K$^+$ concentration, then $V_{A1}=V_{\mathrm{rev}}^{\mathrm{fit}}-E_K^A$ at that concentration. The effective whole-membrane conductance scale also requires calibration; a single-channel conductance cannot be substituted directly.} A small leak current $I_{l,A}=g_{l,A}(V_A-V_{l,A})$ is added so that the resting potential is $V_A\simeq-80$~mV. The K$^+$ flux carried by the channel follows from $j_{K,\mathrm{Kir}}^{A}=I_{\mathrm{Kir}}/(FS_A)$ per unit area, or $I_{\mathrm{Kir}}/F$ in moles per second for the whole membrane.\\
{Linearizing the astrocytic membrane equation around a stable resting state at fixed ionic concentrations gives the local electrical relaxation time
\begin{equation}\label{eq:ng_tauA}
\tau_A=\frac{C_A}{\left.\partial_{V_A} I_{\mathrm{Kir}}\right|_{\mathrm{rest}}+g_{l,A}} .
\end{equation}
The 2015 model reported a resting time constant of approximately $0.6$~s \cite{sibille2015neuroglial}; the relaxation after stronger stimulation additionally involves the slower dynamics of the ionic concentrations.}
\paragraph{Na$^+$/K$^+$-ATPase.}
NKA exports three Na$^+$ and imports two K$^+$ per ATP. The K$^+$ and Na$^+$ fluxes and the electrogenic current can be written 
\begin{equation}
Q_{\mathrm{Na}}^{\alpha,\mathrm{NKA}}=3P_\alpha,\qquad
Q_{\mathrm K}^{\alpha,\mathrm{NKA}}=-2P_\alpha,\qquad
I_{\mathrm{NKA}}^\alpha=FP_\alpha ,
\label{eq:ng_nka}
\end{equation}
where the factor 2 reflects the pump stoichiometry \cite{CoxHelman1986},  and $P_\alpha\geq0$ is  the pump cycle rate of cell $\alpha$ (mol\,s$^{-1}$). The cycle rate depends on external K$^+$ and internal Na$^+$ through the phenomenological law \cite{Reichenbach}
\begin{equation}
P_\alpha=P_{\max,\alpha}\left(1+\frac{K_K}{[\mathrm K]_E}\right)^{-2}\left(1+\frac{K_{\mathrm{Na}}}{[\mathrm{Na}]_\alpha}\right)^{-3},
\qquad \alpha=N,A,
\label{eq:ng_pump}
\end{equation}
with $K_K=7.3$~mM and $K_{\mathrm{Na}}=10$~mM in the parameterization of \cite{sibille2015neuroglial}. NKA is an active pump, distinct from the passive Kir4.1 pathway: it consumes ATP to restore the gradients that passive transport dissipates.
\paragraph{Glutamate transporters.}
In the EAAT1/2 cycle, one glutamate, three Na$^+$ and one H$^+$ enter the astrocyte while one K$^+$ leaves, so that two positive charges are imported per cycle \cite{Zerangue1996flux}. With an uptake rate $q\geq0$,
\begin{equation}
Q_{\mathrm{Na}}^{A,\mathrm{EAAT}}=-3q,\quad
Q_{\mathrm H}^{A,\mathrm{EAAT}}=-q,\quad
Q_{\mathrm{Glu}}^{A,\mathrm{EAAT}}=-q,\quad
Q_{\mathrm K}^{A,\mathrm{EAAT}}=q,\quad
I_{\mathrm{EAAT}}=-2Fq .
\label{eq:ng_eaat}
\end{equation}
Forward transport is thermodynamically favored when
\begin{equation}
\Delta G_{\mathrm{EAAT}}=RT\ln\!\left[\frac{[\mathrm{Na}]_A^3[\mathrm H]_A[\mathrm{Glu}]_A[\mathrm K]_E}{[\mathrm{Na}]_E^3[\mathrm H]_E[\mathrm{Glu}]_E[\mathrm K]_A}\right]+2FV_A<0 ,
\label{eq:ng_eaat_energy}
\end{equation}
which constrains the direction but not the rate of transport; saturation and transporter-state kinetics must be calibrated separately. Through Eq.~\eqref{eq:ng_eaat}, glutamate clearance loads the astrocyte with Na$^+$, which activates NKA through Eq.~\eqref{eq:ng_pump} and couples synaptic glutamate release to astrocytic K$^+$ handling and voltage. Additional pathways (NKCC1, K2P channels, Na$^+$/Ca$^{2+}$ exchange, connexin hemichannels) enter as further terms of the same form.
\subsection{A generic compartmental model for voltage nanodomains}
\label{sec:neuroglial_reduced}
While electrodiffusion model could be used to account for the full geometry of the cleft, the ECS and the processes, it is costly and its parameters are rarely all known. When concentrations and voltage equilibrate across a compartment faster than they are exchanged with the rest of the cell, each compartment can be described by a few spatially averaged variables. We present the reduction in a generic form that applies equally to a dendritic spine head, an olfactory cilium, a PAP, or a whole cell.
\subsubsection{Reduction of the PNP equations to compartments}
In a compartment $k$ of volume $\mathcal V_k$, membrane area $S_k$ facing the ECS, connected to a parent compartment $p$ (e.g.\ a PAP connected to an astrocytic branch, or a spine head connected to its dendrite) through a narrow passage of cross-section $A_{kp}$ and length $L_{kp}$. Integrating Eq.~\eqref{eq:ng_conservation} over $\Omega_k$ and using the interface conditions~\eqref{eq:ng_interface} gives
\begin{equation}
\mathcal V_k\frac{dc_s^k}{dt}
=-\underbrace{S_k\,j_s^k}_{\text{membrane}}
-\underbrace{\frac{D_sA_{kp}}{L_{kp}}\left[c_s^k-c_s^p+\frac{z_sF}{RT}\,\bar c_s\,(\phi_k-\phi_p)\right]}_{\text{electrodiffusion through the neck}}
+\mathcal V_kR_s^k ,
\label{eq:ng_comp_mass}
\end{equation}
where $\bar c_s$ is the mean concentration in the passage. Integrating the charge balance gives the membrane voltage equation
\begin{equation}
\begin{split}
C_m S_k\,\frac{dV_k}{dt}
&=-S_k\,i_{\mathrm{ion}}^k
-{F\frac{A_{kp}}{L_{kp}}\sum_s z_sD_s(c_s^k-c_s^p)}
-G_{kp}\,(V_k-V_p),\\
G_{kp}&=\frac{F^2}{RT}\frac{A_{kp}}{L_{kp}}\sum_s z_s^2D_s\bar c_s .
\end{split}
\label{eq:ng_comp_voltage}
\end{equation}
{where $G_{kp}$ is the electrodiffusive conductance of the passage and the extracellular potential is taken locally uniform. The axial concentration-gradient term vanishes only when the charge-weighted diffusive fluxes cancel (e.g., a symmetric binary electrolyte with equal diffusion coefficients under electroneutrality).} Equations~\eqref{eq:ng_comp_mass}--\eqref{eq:ng_comp_voltage} make the two geometric control parameters explicit. The surface-to-volume ratio $S_k/\mathcal V_k$ (equal to $2/a$ for a cylinder of radius $a$) sets how fast membrane fluxes change concentrations, and the neck conductance $G_{kp}$ sets how strongly the compartment voltage is clamped by its parent. {Local voltage compartmentalization is favored when $S_k g_m\gtrsim G_{kp}$, where $g_m$ is the local membrane conductance per unit area, provided local membrane currents or differences in reversal potentials are present. This conductance comparison is a heuristic criterion, not a sufficient definition of a voltage nanodomain.} The same reduction applied along the axis of a thin process gives an electrodiffusive cable equation, in which the axial current contains both concentration-gradient and electromigration terms and the membrane currents depend on the evolving concentrations {\cite{QianSejnowski_DendriteModel_1989,Halnes2013}}.
\subsubsection{The tri-compartment neuron--ECS--astrocyte potassium cycle}
The tri-compartment model of \cite{sibille2015neuroglial} is the special case in which the neuron, the ECS and the astrocyte are each well mixed and the ECS is a closed volume ($Q_{\mathrm{bath}}=0$). Converting each current $I$ into a molar rate $I/F$, the potassium balances read
\begin{align}
\mathcal V_E\frac{d[\mathrm K]_E}{dt}&=\frac{I_K^N}{F}+\frac{I_{\mathrm{Kir}}}{F}-2P_N-2P_A+Q_{\mathrm{bath}},\label{eq:ng_KE}\\
\mathcal V_N\frac{d[\mathrm K]_N}{dt}&=-\frac{I_K^N}{F}+2P_N,\label{eq:ng_KN}\\
\mathcal V_A\frac{d[\mathrm K]_A}{dt}&=-\frac{I_{\mathrm{Kir}}}{F}+2P_A,\label{eq:ng_KA}
\end{align}
and the sodium balances
\begin{align}
\mathcal V_E\frac{d[\mathrm{Na}]_E}{dt}&=\frac{I_{\mathrm{Na}}^N}{F}+3P_N+3P_A-L_{\mathrm{Na}}^N-L_{\mathrm{Na}}^A,\label{eq:ng_NaE}\\
\mathcal V_N\frac{d[\mathrm{Na}]_N}{dt}&=-\frac{I_{\mathrm{Na}}^N}{F}-3P_N+L_{\mathrm{Na}}^N,\label{eq:ng_NaN}\\
\mathcal V_A\frac{d[\mathrm{Na}]_A}{dt}&=-3P_A+L_{\mathrm{Na}}^A,\label{eq:ng_NaA}
\end{align}
where $L_{\mathrm{Na}}^{N,A}$ are constant Na$^+$ leak influxes that set the resting Na$^+$ concentrations \cite{sibille2015neuroglial}. With outward currents positive, $I_K^N>0$ and $I_{\mathrm{Na}}^N<0$ during an action potential. {When $Q_{\mathrm{bath}}=0$, the total amounts $\sum_\alpha\mathcal V_\alpha[\mathrm K]_\alpha$ and $\sum_\alpha\mathcal V_\alpha[\mathrm{Na}]_\alpha$ are conserved, including the leak fluxes, which transfer ions between the cells and ECS. This identity should be checked in numerical implementations to avoid double counting.} When EAAT transport is included, the terms of Eq.~\eqref{eq:ng_eaat} are added to Eqs.~\eqref{eq:ng_KE}, \eqref{eq:ng_KA}, \eqref{eq:ng_NaE} and \eqref{eq:ng_NaA}.\\
{The voltages close the system. The neuron follows Hodgkin--Huxley dynamics with reversal potentials that depend on the ionic concentrations,}
\begin{equation}
C_N\frac{dV_N}{dt}=-\Big[g_{\mathrm{Na}}m^3h\,(V_N-E_{\mathrm{Na}}^N)+g_Kn^4\,(V_N-E_K^N)+g_{l,N}(V_N-V_{l,N})+I_{\mathrm{syn}}(t)\Big],
\label{eq:ng_HH}
\end{equation}
with $E_K^N=(RT/F)\ln([\mathrm K]_E/[\mathrm K]_N)$ and $E_{\mathrm{Na}}^N=(RT/F)\ln([\mathrm{Na}]_E/[\mathrm{Na}]_N)$, where $I_{\mathrm{syn}}$ is a synaptic drive (e.g.\ generated by a facilitation--depression model of Schaffer-collateral input). {In the original reduced model, the astrocytic voltage obeys a Kir4.1 and leak-current balance,}
\begin{equation}
C_A\frac{dV_A}{dt}=-\big[I_{\mathrm{Kir}}(V_A,[\mathrm K]_E,[\mathrm K]_A)+I_{l,A}\big],
\label{eq:ng_astro_voltage}
\end{equation}
to which the electrogenic currents $I_{\mathrm{NKA}}^A$ and $I_{\mathrm{EAAT}}$ can be added in extended versions. The model thus has a closed feedback loop: neuronal firing raises $[\mathrm K]_E$; this shifts $E_K^A$ and increases $G_{\mathrm{Kir}}\sqrt{[\mathrm K]_E}$; the resulting Kir4.1 uptake depolarizes the astrocyte and, together with NKA, lowers $[\mathrm K]_E$, which restores $E_K^N$ and neuronal excitability.
\begin{table}[h]
\centering
\caption{{Selected parameters reported for the tri-compartment potassium-cycle model \cite{sibille2015neuroglial}. Kir4.1 calibration requires a consistent set of fitting parameters and the chosen sign convention; the table is not a complete simulation parameter set.}}
\label{tab:ng_params}
\begin{tabular}{lll}
\hline\hline
Parameter & Value & Meaning \\
\hline
$G_{\mathrm{Kir}}$ & {fitted} & {effective whole-cell conductance scale} \\
$V_{A1}$ & {fitted} & offset of the Kir4.1 driving force \\
$V_{A2}$ & 34 mV & shift of the Boltzmann factor \\
$V_{A3}$ & 19.23 mV & slope of the Boltzmann factor \\
$C_A$ & 15 pF & astrocytic membrane capacitance \\
$g_{l,A}$, $V_{l,A}$ & 0.1 nS, $-74$ mV & astrocytic leak \\
$K_K$, $K_{\mathrm{Na}}$ & 7.3 mM, 10 mM & NKA half-activation constants \\
$i_{\max,A}$, $i_{\max,N}$ & 0.3 mM/ms, 0.9 $\mu$M/ms & maximal pump rates \\
$C_N$ & 136 pF & neuronal membrane capacitance \\
$g_{\mathrm{Na}}$, $g_K$, $g_{l,N}$ & 15, 4, 0.07 nS & neuronal conductances \\
$\mathcal V_E/\mathcal V_N$, $\mathcal V_E/\mathcal V_A$ & 0.5, 0.5 & volume ratios (20\%:40\%:40\%) \\
$[\mathrm K]_E$ at rest & 2.5 mM & extracellular K$^+$ \\
\hline\hline
\end{tabular}
\end{table}
\subsubsection{Model results and  predictions}
{The published simulations reproduced synaptically evoked astrocytic depolarizations recorded in hippocampal CA1 slices} \cite{sibille2015neuroglial}. These are $\approx1.3$~mV for a single Schaffer-collateral stimulation (model: 1.35~mV), $\approx5$~mV lasting $\approx6$~s for a tetanus (100~Hz, 1~s), and $\approx12$~mV for repetitive stimulation (10~Hz, 30~s). The corresponding rises of $[\mathrm K]_E$ are $\approx0.9$~mM at 300~ms after a single stimulus, $\approx1.9$~mM at 1.3~s after a tetanus, and several mM during repetitive stimulation. Astrocytes take up more than 80\% of the released K$^+$ within 6--9~s in all regimes, whereas neurons recover only 5--10\%. Inhibiting Kir4.1 in the model does not abolish clearance but slows it: the rise time of $[\mathrm K]_E$ increases from 136 to 232~ms after a single stimulus and from 6.8 to 20.2~s during repetitive stimulation, and the decay time after a tetanus increases from 4 to 6~s. Peak $[\mathrm K]_E$ also rises during tetanic and repetitive stimulation.\\
The consequences for neuronal excitability are selective. Kir4.1 inhibition barely changes firing during single or tetanic stimulation. During repetitive stimulation, it depolarizes the neuron and suppresses firing after $\approx14$~s. For sub-threshold rhythmic input combined with membrane noise, Kir4.1 controls the firing probability at 3 and 5~Hz, has only a transient effect at 10~Hz, and none at 0.1, 1 or 50~Hz \cite{sibille2015neuroglial}. {In this model and for the stimulation protocols considered, astrocytic K$^+$ handling modulates neuronal output at selected frequencies in the theta range.} Finally, $[\mathrm K]_E$ transients and astrocytic depolarizations scale inversely with the ECS volume fraction \cite{rouach2018dynamics}, so that the geometry of the extracellular compartment is itself a control parameter of the potassium cycle.\\
Another result of the model is the prediction that the direction of the K$^+$ flux depends on the phase of activity (consequence of Equation~\eqref{eq:ng_kir}): at rest ($V_A\approx-80$~mV, $[\mathrm K]_E=2.5$~mM) the Kir4.1 current is close to zero, and it would be outward for a depolarization at fixed $[\mathrm K]_E$ (see fig. 2 of \cite{rouach2018dynamics}). When neuronal activity raises $[\mathrm K]_E$ to 5--10~mM, $E_K^A$ moves above $V_A$ and the flux becomes inward: astrocytes take up K$^+$ and depolarize. Once $[\mathrm K]_E$ has returned below its resting value, the flux inverts again and astrocytes slowly release K$^+$ back to the ECS, from where neurons recover it \cite{sibille2015neuroglial}. {Interestingly, during sustained 10~Hz stimulation, the published model attributes $\sim65\%$ of the net astroglial K$^+$ uptake to NKA and $\sim35\%$ to Kir4.1,} but Kir4.1 carries most of the fast adaptation to the rise of $[\mathrm K]_E$ \cite{rouach2018dynamics}. Acute inhibition of Kir4.1 slows, but does not abolish, K$^+$ clearance, in agreement with recordings in glial conditional knockout mice \cite{Chever2010}.\\
{Other models of the tripartite synapse under energy-deprived conditions incorporate neuronal and astrocytic Na$^+$, K$^+$, Cl$^-$ and glutamate dynamics together with membrane voltage. Simulations show how impaired Na$^+$/K$^+$-ATPase activity during metabolic stress can disrupt ionic gradients and lead to depolarization \cite{kalia2021ion}. Such models help identify conditions under which disturbed ionic homeostasis may contribute to pathological neuronal and astrocytic voltage responses.\\}
Electrodiffusion of potassium and sodium in thin astrocytic processes remains key for studying the local ionic redistribution in astrocytes. {Voltage dynamics and ionic gradients} constrained by the cell geometry can also be modeled by Nernst–Planck equation in 1D and 3D geometry \cite{breslin2018potassium}: {localized Na$^+$ influx via EAATs and K$^+$ uptake through Kir4.1 can produce ionic microdomains in models of thin astrocytic processes. Their associated voltage gradients and dissipation depend on axial coupling and geometry; their physiological magnitude and spatial extent require direct measurements.} {To concude, these models provide a framework for investigating neuronal, glial and extracellular ionic dynamics, including how impairments of Kir4.1 alter extracellular potassium homeostasis.} 
\section{Open Questions and Perspectives in Cellular Nanophysiology}\label{sec:perspectives}
{The convergence of experiments and electrodiffusion modeling reviewed here suggests that the electrical properties of cellular nanodomains can differ from predictions of cable models with fixed ionic concentrations. In neuronal, sensory and glial compartments, geometry and ionic transport may shape local electrical responses as well as signal propagation. The contribution of a single dendritic spine to memory storage and the information it can carry remains unresolved (Sec.~\ref{sec:spine_conclusions}). In mitochondria, distinct crista membrane potentials have been observed \cite{wolf2019individual}; whether voltage compartmentalization regulates ATP production locally during synaptic potentiation is an open question. The following examples illustrate the diversity of established concentration nanodomains and motivate corresponding questions about voltage compartmentalization.}
\begin{itemize}
\item \emph{Mitochondria-associated ER membranes (MAMs).} Contact sites, extending over a few hundred nanometres, where the ER lies within $\sim$10--25~nm of the outer mitochondrial membrane. {Ca$^{2+}$ released via calcium-induced calcium release from ryanodine receptors} \cite{basnayake2019fastplos} or IP$_3$ receptors \cite{paquin2026synaptic} reaches the low-affinity mitochondrial uniporter  at concentrations that the bulk cytosol never attains
  \cite{Rizzuto1998,Csordas2006}. {The domain occurs where the two
  organelles are in close apposition}: it is defined by fluxes, restricted by ER and mitochondria membrane.
\item \emph{Presynaptic active zones.} Ca$^{2+}$ entering through clusters of
  voltage-gated channels forms nano- and microdomains around release sites. The
  coupling distance to the Ca$^{2+}$ sensor sets the speed and reliability of
  transmitter release \cite{Neher1998,Augustine2003,Eggermann2012}. Stochastic
  modeling showed that release is triggered within
  the first $\sim$100~nm below the membrane, where a few Ca$^{2+}$ ions must
  reach the sensor before being buffered {\cite{guerrier2018first}}.
\item \emph{Dendritic spines.} Heads of $\sim$0.01--1~$\mu$m$^3$ connected to
  the dendrite by a thin neck that restricts the exchange of Ca$^{2+}$, Na$^+$
  and voltage. Each spine acts as a biochemical compartment for its
  synapse {\cite{yuste1995dendritic,Sabatini2002,HolcmanYuste2015}}. The neck also
  shapes the spine voltage: nanopipette recordings and electrodiffusion models
  show that the spine head can depolarize independently of the dendrite
  {\cite{jayant2017targeted,cartailler2018}}. Ca$^{2+}$ release from the spine apparatus
  produces fast spine Ca$^{2+}$ transients governed by the first ions to
  arrive {\cite{basnayake2019fastplos}}. {Spines have local ATP demands. A recent preprint combining calcium and ATP imaging with computational modeling reports activity-dependent mitochondrial ATP production and delivery to stimulated spines containing a spine apparatus \cite{paquin2026synaptic}. The extent to which this mechanism operates across different spine types and physiological conditions remains to be established.}
\item \emph{Dendritic Ca$^{2+}$ and plasticity domains.} Segments of a few to
  ten micrometres where local dendritic spikes and Ca$^{2+}$ entry support
  branch-specific plasticity. Potentiation of one spine lowers the threshold of
  its neighbours over $\sim$10~$\mu$m \cite{Harvey2007,Losonczy2008}. Nanopipette
  recordings in dendrites reveal diverse, long-lasting local voltage patterns
  {\cite{hugh2023diversity}}. {These domains may emerge or be reorganized during neuronal plasticity and need not have an anatomical boundary.}
\item \emph{Perisynaptic astrocytic processes (PAPs) and astrocyte nanodomains.}
  {Fine astrocytic processes that envelop neuronal synapses, many of which lack mitochondria, can form calcium nanodomains:} {they can exhibit localized Ca$^{2+}$ events in response to activity, with contributions from intracellular stores and receptor-dependent pathways that depend on the preparation \cite{DiCastro2011,Arizono2020,Benoit2025}. Whether they also support spatially restricted voltage events remains an open question (Secs.~\ref{sec:ng_pnp} and \ref{sec:neuroglial_reduced}).}
\end{itemize}
\subsection{Geometry as a Determinant of Electrical Properties}
{Modeling efforts show that nanoscale geometry shapes local voltage dynamics} \cite{paquin2021modelling,paquin2024voltage,paquin2024modeling,paquin2026voltage}. Membrane curvature, compartment volume-to-surface ratios, and constriction points all influence how ionic fluxes translate into voltage changes. {In the model geometries examined in Sec.~\ref{sec:ed_model}, positive mean curvature can enhance local potential differences for a prescribed ionic influx, while negative curvature can reduce them.} In cylindrical structures like olfactory cilia or thin glial processes, small volumes amplify the impact of even modest ionic currents on concentration and voltage, even if these voltage changes dissipate toward reaching the cell soma.\\
{These geometric principles suggest that morphology can influence the electrical functions of cellular nanodomains. Whether particular geometries are optimized for these functions remains to be demonstrated.} For instance, the mushroom-like morphology of mature spines—with a bulbous head and thin neck—appears well-suited for keeping a compartmentalization with uniform voltage. Conversely, thin glial protrusions, despite lacking the voltage-gated sodium and potassium channels typical of neurons, {may exhibit local voltage responses owing to their geometry and the resulting large changes in ion concentration per unit current; this need not imply regenerative excitability.}
\subsection{When Does Electroneutrality Break Down?}
{A recurring theme in voltage modeling is the validity of the bulk electroneutrality approximation, especially during transient currents. Under physiological conditions, the Debye length and charge-relaxation time are typically small relative to the spatial and temporal scales of interest. Crucially, a voltage gradient extending over hundreds of nanometers does not by itself imply an appreciable departure from bulk electroneutrality: diffusion and electromigration can sustain potential gradients in an approximately electroneutral electrolyte.
Near membrane interfaces, narrow channel mouths, or in transient regimes where charge relaxation is not sufficiently fast, full PNP models can resolve charge separation and boundary layers. Determining the magnitude and physiological significance of such deviations, and discriminating them from electroneutral concentration-dependent voltage gradients, remain open problems. Quantitative comparisons of full PNP and electroneutral models, together with independent measurements of local ionic concentrations and voltage, are important next steps.}
\subsection{From Single Cells to Network Interactions}
\begin{figure*}[htbp!]
\centering
\includegraphics[width=0.95\textwidth]{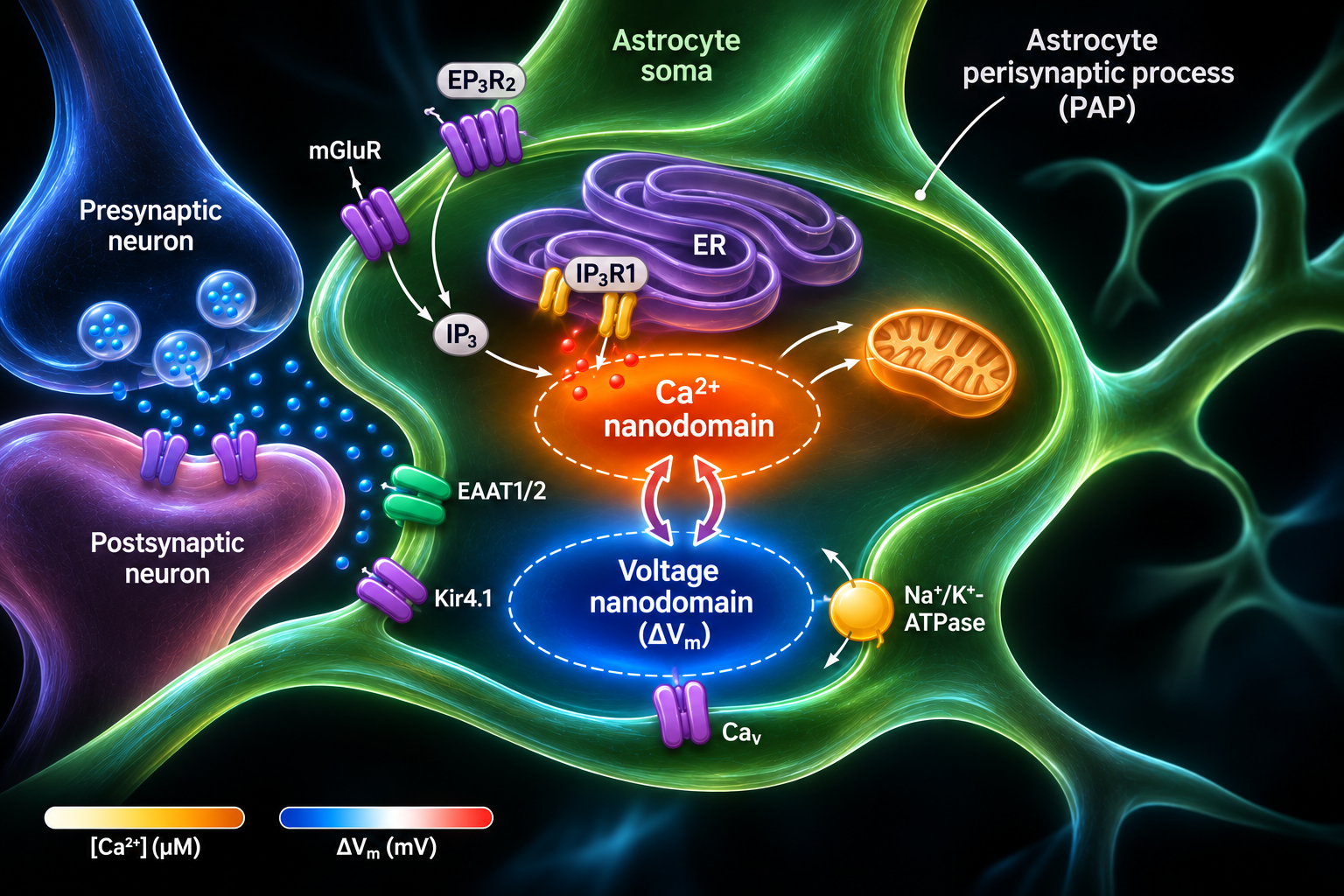}
\caption{
{\textbf{Proposed relationship between calcium and voltage nanodomains in astrocytic processes.} Conceptual schematic (not experimental evidence or a simulation result)} of an astrocyte interacting with a neuronal synapse through a perisynaptic
astrocytic process (PAP), illustrating the possible coexistence of spatially restricted calcium
($\mathrm{Ca}^{2+}$) signals and membrane voltage nanodomains. {Synaptically released glutamate may activate astrocytic metabotropic glutamate receptors (mGluRs), depending on receptor expression and physiological context, stimulating inositol trisphosphate ($\mathrm{IP}_3$) production} and trigger $\mathrm{Ca}^{2+}$ release from the endoplasmic reticulum (ER) through
$\mathrm{IP}_3$ receptors.  Local calcium signals may be further shaped by diffusion, buffering, ER calcium release and uptake {and, where mitochondria are present, mitochondrial calcium exchange, generating spatially confined calcium microdomains or nanodomains} (orange dashed region). In parallel, potassium transport through Kir4.1 channels, electrogenic glutamate uptake through
EAAT1/2 transporters, and the activity of $\mathrm{Na}^{+}/\mathrm{K}^{+}$-ATPase can modify local ionic concentrations and membrane potential. {These mechanisms may generate spatially heterogeneous voltage responses, represented here as a hypothetical voltage nanodomain (blue dashed region). The depicted voltage-gated calcium channel and bidirectional calcium--voltage coupling are candidate pathways, not established features of all PAPs. The color gradients are qualitative and do not represent measured concentrations or voltages.} The coupling between calcium and voltage nanodomains remains an open question. In particular, the relative contributions of membrane channels, transporters, intracellular organelles, reaction--diffusion processes,
and geometrical confinement to the formation and persistence of these domains remain to be determined. The illustration highlights the need to combine high-resolution voltage and calcium imaging with spatially resolved electrodiffusion models to establish whether calcium and voltage nanodomains overlap, interact, or constitute distinct functional compartments.
}
\label{fig:astrocyte_Ca_voltage_nanodomains}
\end{figure*}

{How might voltage dynamics in nanodomains contribute to interactions between cells?} Neuronal and glial protrusions do not operate in isolation—they sense and respond to the ionic and electrical environment that they create. For example, astrocytic protrusions regulate extracellular potassium levels near synapses, which in turn modulates neuronal excitability. Recent models suggest that glial membrane voltage can exhibit millivolt-scale shifts in response to potassium uptake {\cite{sibille2015neuroglial}}, raising the possibility that glial processes use voltage as a readout of local network activity.\\
{How do interacting networks of neurons, astrocytes and microglia sense one another through local ionic and electrical changes? A possible mechanism is illustrated in Fig.~\ref{fig:astrocyte_Ca_voltage_nanodomains}: we propose that perisynaptic astrocytic processes may support spatially restricted voltage responses alongside calcium nanodomains. This is a conceptual hypothesis. Simultaneous high-resolution voltage and Ca$^{2+}$ imaging, together with perturbations of membrane transport and spatially resolved electrodiffusion modeling, could test whether these signals overlap in space and time, whether one regulates the other, and how their spatial boundaries depend on the local geometry.}
\subsection{Pathophysiology and Voltage Dysregulation}
{Neurodegenerative disorders, epilepsy and metabolic disorders may involve disruptions of ionic and voltage regulation. For instance, deficient astrocytic Kir4.1 function can impair potassium buffering and modify neuronal excitability \cite{Djukic2007,Sibille2013}. \\{Whether and how such changes alter local voltage dynamics in nanodomains remains to be established. Alterations of spine microanatomy in neurological and psychiatric disease have also been reviewed \cite{Blampied}.}}
\subsection{Concluding Remarks}
The emergence of cellular nanophysiology reflects a convergence of experimental measurements, statistical inference and mathematical modeling. Together, these
approaches reveal the extent to which local electrical properties are determined by the coupling between cellular geometry, ionic transport, membrane activity
and molecular organization.\\
Despite these advances, the physiological significance of many voltage fluctuations observed or predicted within cellular nanodomains remains poorly understood.
A major challenge is now to establish how these local electrochemical signals contribute to cellular computation, communication between neighboring cells, sensory transduction, energy regulation and the encoding of information.\\
Understanding how physiological functions emerge from the physical organization of cellular nanodomains constitutes a central objective for future investigations
in cellular biophysics.
\section{Appendix}
\subsection{Appendix A: Derivation of the ionic fluxes and neck resistance} \label{appendixA}
To obtain the ionic fluxes between the spine head and the
parent dendrite, we summarize the one-dimensional reduction
of the PNP equations developed in \cite{lagache2019}.
Let $x\in[0,L]$ denote the longitudinal coordinate along
the neck, oriented from the spine head toward the dendrite.
Assuming local electroneutrality,
$c_+(x,t)\approx c_-(x,t)\approx c(x,t)$, and identical
diffusion coefficients for both ionic species, the
Nernst--Planck fluxes integrated over the neck cross-section
$S$ and multiplied by the elementary charge $e$ are
\begin{equation}
J^{\pm}
=
-DSe\left(
\frac{\partial c}{\partial x}
\pm\gamma c\frac{\partial\Phi}{\partial x}
\right),
\label{eq:neck_NP_fluxes}
\end{equation}
where $\gamma=e/(k_BT)$ is the inverse thermal voltage.
Taking the sum and difference of the two ionic fluxes
yields the salt flux and the electrical current,
respectively:
\begin{align}
J_{\mathrm{neck}}
&=J^++J^-
=-2DSe\frac{\partial c}{\partial x},
\label{eq:neck_salt_flux}
\\[2mm]
I_{\mathrm{neck}}
&=J^+-J^-
=-2\gamma DSe\,c(x,t)
\frac{\partial\Phi}{\partial x}.
\label{eq:neck_electric_current}
\end{align}
Thus, under electroneutral conditions and for identical
ionic diffusion coefficients, the concentration gradient
drives salt transport without generating a net electrical
current, whereas the electric field drives positive and
negative ions in opposite directions.

Assuming quasi-steady ionic transport along the neck,
the salt flux and electrical current are spatially
constant. Using the boundary conditions
$c(0,t)=c_{\mathrm{head}}(t)$ and $c(L,t)=c_0$,
integration of Eq.~(\ref{eq:neck_salt_flux}) yields
the linear concentration profile
\begin{equation}
c(x,t)
=
c_{\mathrm{head}}(t)
+\frac{x}{L}
\left(c_0-c_{\mathrm{head}}(t)\right).
\label{eq:neck_concentration_profile}
\end{equation}
The associated salt flux is therefore
\begin{equation}
J_{\mathrm{neck}}(t)
=
\frac{2DSe}{L}
\left(c_{\mathrm{head}}(t)-c_0\right).
\label{eq:Jneck}
\end{equation}

Similarly, integrating Eq.~(\ref{eq:neck_electric_current})
along the neck, with boundary conditions
$\Phi(0,t)=\Phi_{\mathrm{head}}(t)$ and
$\Phi(L,t)=\Phi_0$, gives
\begin{equation}
\Phi_{\mathrm{head}}(t)-\Phi_0
=
\frac{I_{\mathrm{neck}}(t)}{2\gamma DSe}
\int_0^L\frac{dx}{c(x,t)}.
\label{eq:neck_voltage_integral}
\end{equation}
Substituting the concentration profile
(\ref{eq:neck_concentration_profile}) into
Eq.~(\ref{eq:neck_voltage_integral}) and evaluating
the integral, we obtain
\begin{equation}
I_{\mathrm{neck}}(t)
=
R_{\mathrm{neck}}^{-1}
\left(c_{\mathrm{head}}(t)\right)
\left(\Phi_{\mathrm{head}}(t)-\Phi_0\right),
\label{eq:Ineck}
\end{equation}
where the concentration-dependent neck resistance is
\begin{equation}
R_{\mathrm{neck}}(c)
=
\frac{L}{2\gamma DSe}
\frac{\ln(c/c_0)}{c-c_0}.
\label{eq:Rneck_appendix}
\end{equation}

This expression has a direct physical interpretation.
The local electrical conductivity of the electrolyte
inside the neck is
$\sigma(x,t)=2\gamma De\,c(x,t)$.
The effective neck resistance can therefore be written as
\begin{equation}
R_{\mathrm{neck}}(t)
=
\frac{1}{S}\int_0^L\frac{dx}{\sigma(x,t)}.
\end{equation}
The resistance is thus determined not only by the neck
geometry but also by the spatial distribution of ionic
concentrations. {As discussed in the reduced spine model, this expression approaches the Ohmic resistance $L/(2\gamma DSe c_0)$ when $c\to c_0$. It is linear in the instantaneous voltage difference at fixed concentration, but the coupled concentration and voltage dynamics can generate a nonlinear current--voltage relation.}

\bibliographystyle{ieeetr}
\bibliography{voltage_dynamics_dec2026_deduplicated}
\end{document}